\documentclass[journal]{IEEEtran}
\usepackage[T1]{fontenc}
\usepackage{amsmath,amssymb,mathtools}
\usepackage{array,booktabs}
\usepackage{graphicx}
\usepackage{cite}
\usepackage{tikz}
\usetikzlibrary{arrows.meta,positioning,calc,fit}
\usepackage[hidelinks]{hyperref}
\hypersetup{pdftitle={Common Access in Quantum Gray-Wyner Coding},pdfauthor={Anthony M. Polloreno and Graeme Smith}}
\newtheorem{theorem}{Theorem}
\newtheorem{lemma}{Lemma}
\newtheorem{proposition}{Proposition}

\definecolor{commonink}{HTML}{085D70}
\definecolor{rateink}{HTML}{AE261F}
\newcommand{\ratechange}[1]{{\color{rateink}#1}}
\definecolor{commonwash}{HTML}{EDF6F7}
\definecolor{choiceink}{HTML}{006338}
\definecolor{auxwash}{HTML}{E6F7EB}
\newcommand{\auxvar}[1]{{\color{choiceink}#1}}
\definecolor{choicewash}{HTML}{FFF6E2}

\definecolor{rateblue}{HTML}{105990}
\newcommand{\base}[1]{{\color{rateblue}#1}}

\begin{document}

\title{Common Access in Quantum Gray--Wyner Coding}
\author{Anthony~M.~Polloreno and Graeme~Smith%
\thanks{The authors are with the Department of Applied Mathematics and the Institute for Quantum Computing, University of Waterloo, Waterloo, ON N2L 3G1, Canada. \emph{Corresponding author: Anthony M. Polloreno} (e-mail: ampolloreno@gmail.com).}}
\markboth{Common Access in Quantum Gray--Wyner Coding}{Polloreno and Smith}
\maketitle

\begin{abstract}
How much private communication can one extra qubit of common
communication save? We study lossless Gray--Wyner coding for a
quantum source with an inaccessible reference. When one receiver
forwards a register to the other and we charge the wider hop once,
the saving is at most three private qubits. Three Bell pairs attain
the bound. When the sender encodes before learning which receiver
will request an output, the saving per common qubit is unbounded
even for three-qubit sources. The two networks impose different
reconstruction requirements. We characterize their rate regions and
compare the auxiliaries that replace the classical common description.
Serial access admits a stationary generator and observer, each finite
in any trial. Delayed choice admits a finite stationary formula with
announced omissions and a countable-memory formula for complete
words. We show why restricting the latter generator to finite
dimension changes its answer. For coherent records we determine
the entire minimum-total face under both error criteria. We also
give the region for a copied classical message with independent
entanglement assistance and prove strong additivity of the
entanglement of purification for a doubly symmetric binary source.
\end{abstract}
\begin{IEEEkeywords}
Common information, Gray--Wyner network, quantum memory, quantum source coding, quantum state redistribution.
\end{IEEEkeywords}

\section{Introduction}
\IEEEPARstart{A}{lice} wants one part of a source and Bob wants
the other. What can the sender describe once to save communication
on both private links? For classical letters $A,B$, Gray and
Wyner~\cite{graywyner} choose one conditional law $p(w|a,b)$.
The common and private prices in bits per draw are
\begin{equation}\label{eq:gw-opening}
  I(AB:W),\qquad H(A|W),\qquad H(B|W).
\end{equation}
Both receivers can read the same codeword. The common description
saves $I(A:W)$ bits for Alice and $I(B:W)$ for Bob. For identical
letters the saving can reach two private bits per common bit.

With a quantum source, the sender must also decide who can act
on the common register. An unknown quantum state cannot be
copied~\cite{noclone,nobroadcast}. We compare forwarding the
register through both receivers with storing it for one receiver
chosen later. A sender holds $AB$ of a pure state $\psi_{ABR}$.
The reference $R$ remains inaccessible. Let $c,p_A,p_B$ be the
common and private rates in qubits per copy. Both networks operate without shared entanglement or feedback.
For each access rule let
\begin{equation}\label{eq:saving}
 P(c)=\min\{p_A+p_B:(c,p_A,p_B)\text{ is achievable}\}
\end{equation}
be the least total private rate. We allow arbitrarily long codes
and require vanishing trace error.

\begin{theorem}[Private saving from common access]\label{thm:saving}
In serial access, both outputs must coexist with $R$ in their
original joint state. Charge the larger of the widths into and out
of the first receiver once. In either fixed order, for $c_1<c_2$,
\[
 0\le P(c_1)-P(c_2)\le 3(c_2-c_1).
\]
The Bell triangle in~\eqref{eq:tri} attains equality in the upper
bound throughout $[0,1]$.

In delayed choice the encoder acts before the request. One encoding must let either
selected reader recover its whole word while preserving its
joint state with $R^n$. For the three-qubit source
\begin{equation}\label{eq:saving-source}
 |\psi_\lambda\rangle
 =\sqrt{1-\lambda}\,|\Phi^+\rangle_{AB}|0\rangle_R
  +\sqrt{\lambda}\,|\Phi^-\rangle_{AB}|1\rangle_R ,
\end{equation}
where $|\Phi^\pm\rangle=(|00\rangle\pm|11\rangle)/\sqrt2$ and
$0<\lambda\le1/2$, we have
\[
 P(0)=2,\qquad \min\{c:P(c)=0\}=h_2(\lambda).
\]
The endpoints also hold with a vanishing fraction of announced
omissions. Thus no uniform constant bounds the saving per common
qubit in delayed choice.
\end{theorem}

Here $h_2$ denotes binary entropy. The delayed comparison is
between endpoints at each fixed $\lambda$. The ratio
$2/h_2(\lambda)$ diverges as $\lambda\rightarrow0$. We do not determine the intervening boundary in general.
Section~\ref{sec:steep-delay} proves the theorem, including the
converse when a zero common rate permits $o(n)$ common qubits.

\subsection{Where the Three Qubits Go}
In the Bell triangle, each pair among Alice, Bob and the reference
shares a Bell pair. Separate transmission uses two private
qubits for each receiver. One incoming common qubit replaces
Alice's private transmission of her reference partner. Alice can
also make the Alice--Bob pair locally and forward Bob's half on
the outgoing hop. This saves a further qubit on each private link.
The two hops share a single width budget.

At $c=1$ the order matters even on this symmetric source.
Alice first gives the least private pair $(0,1)$, and Bob
first gives $(1,0)$. Separate codes on equal halves give
$(1/2,1/2)$. One public coin choosing the order for the entire
block requires $(1,1)$ if both link widths are fixed before the
toss. In delayed choice any division of a single private qubit
between the two readers works (Fig.~\ref{fig:private-slice}).
The selected reader can supply its half of the Alice--Bob pair
as a local mixed state. The two halves never have to coexist.

\begin{table*}[!tp]
\caption{Common and private rates per copy. Use the same \auxvar{auxiliaries} for all three inequalities}
\label{tab:rates-compact}
\centering
\begingroup
\small
\newcommand{\upd}[1]{\auxvar{\Lambda_{#1}}}
\newcommand{\dcupd}{\upd{\rm dc}}\newcommand{\wupd}{\upd{\rm w}}
\setlength{\tabcolsep}{1pt}
\renewcommand{\arraystretch}{1.32}
\begin{tabular*}{\textwidth}{@{\extracolsep{\fill}}lcccl@{}}
\toprule
\textbf{Access} & \textbf{Common $c\ge$} & \textbf{Alice $p_A\ge$} & \textbf{Bob $p_B\ge$} & \textbf{Optimization}\\
\midrule
Classical & $I(AB:\auxvar{W})$ & $H(A|\auxvar{W})$ & $H(B|\auxvar{W})$ & Conditional law\\
Assisted broadcast & $[T-p_A-p_B]_+$ & $[I(A:R)-c]_+$ & $[I(B:R)-c]_+$ & Three cuts\\
\midrule
Serial $A\to B$ & $S_{\upd{+}}(C)$ & $f_{\upd{+}}(c)$ & $\ell_{\upd{+}}$ & Stationary update\\
Serial $B\to A$ & $S_{\upd{-}}(C)$ & $\ell_{\upd{-}}$ & $f_{\upd{-}}(c)$ & Stationary update\\
Equal halves & $\tfrac12(c_++c_-)$ & $\tfrac12(f_{\upd{+}}(c_+)+\ell_{\upd{-}})$ & $\tfrac12(\ell_{\upd{+}}+f_{\upd{-}}(c_-))$ & Mean of two orders\\
Block coin & $\max_o S_{\upd{o}}(C)$ & $\max\{f_{\upd{+}}(c),\ell_{\upd{-}}\}$ & $\max\{\ell_{\upd{+}},f_{\upd{-}}(c)\}$ & Fixed limits for both\\
\midrule
Delayed, omissions & $S_{\dcupd}(C)$ & $S_{\dcupd}(P_A)$ & $S_{\dcupd}(P_B)$ & Finite, exact return\\
Delayed, full word & $S_{\wupd}(C)$ & $S_{\wupd}(P_A)$ & $S_{\wupd}(P_B)$ & Countable, moving\\
\bottomrule
\end{tabular*}
\par\smallskip
\begin{minipage}{\textwidth}
\small\setlength{\parskip}{2pt}
\textbf{First two rows (bits).} Choose $\auxvar{W}$ via $\auxvar{p(w|a,b)}$ in the first row. Set $T=S(A)+S(B)+S(R)$ and $[x]_+=\max\{x,0\}$.

\textbf{Quantum links (qubits).} $S_{\auxvar{\Lambda}}(X)$ is the entropy of register $X$ in one step of update $\auxvar{\Lambda}$. A vertical bar denotes conditioning.

\textbf{Serial access.} For each public order $o\in\{+,-\}$ choose $\auxvar{\Lambda_o=(\eta_{MK},W,\mathcal O)}$ as in Theorem~\ref{thm:dynamic}. With $X_+=A$ and $X_-=B$, write
\[
 f_{\upd{o}}(c_o)=[S_{\upd{o}}(X_o C|K)-c_o]_+,\qquad
 \ell_{\upd{o}}=S_{\upd{o}}(P),\qquad c_o\ge S_{\upd{o}}(C).
\]
Separate codes on halves use $c_+,c_-$. Set $c_o=c$ for a single order or one coin with fixed limits. Take the closed union.

\textbf{Delayed choice.} Choose one generator $V$ and both readouts $U_A,U_B$ for each $\epsilon>0$, with slack $\epsilon$ on all three rates. With omissions, $\auxvar{\Lambda_{\rm dc}}$ uses finite memories and two stationary starts $\tau_i$ subject to~\eqref{eq:test} and its dimension bound. For complete words, $\auxvar{\Lambda_{\rm w}}$ uses extensions $\Xi_i$ of a moving memory subject to Theorem~\ref{thm:move}. Its basis may be countably infinite. The former test bounds the full-word region from outside. Both agree under the support condition of Theorem~\ref{thm:delayed}.
\end{minipage}
\endgroup
\end{table*}

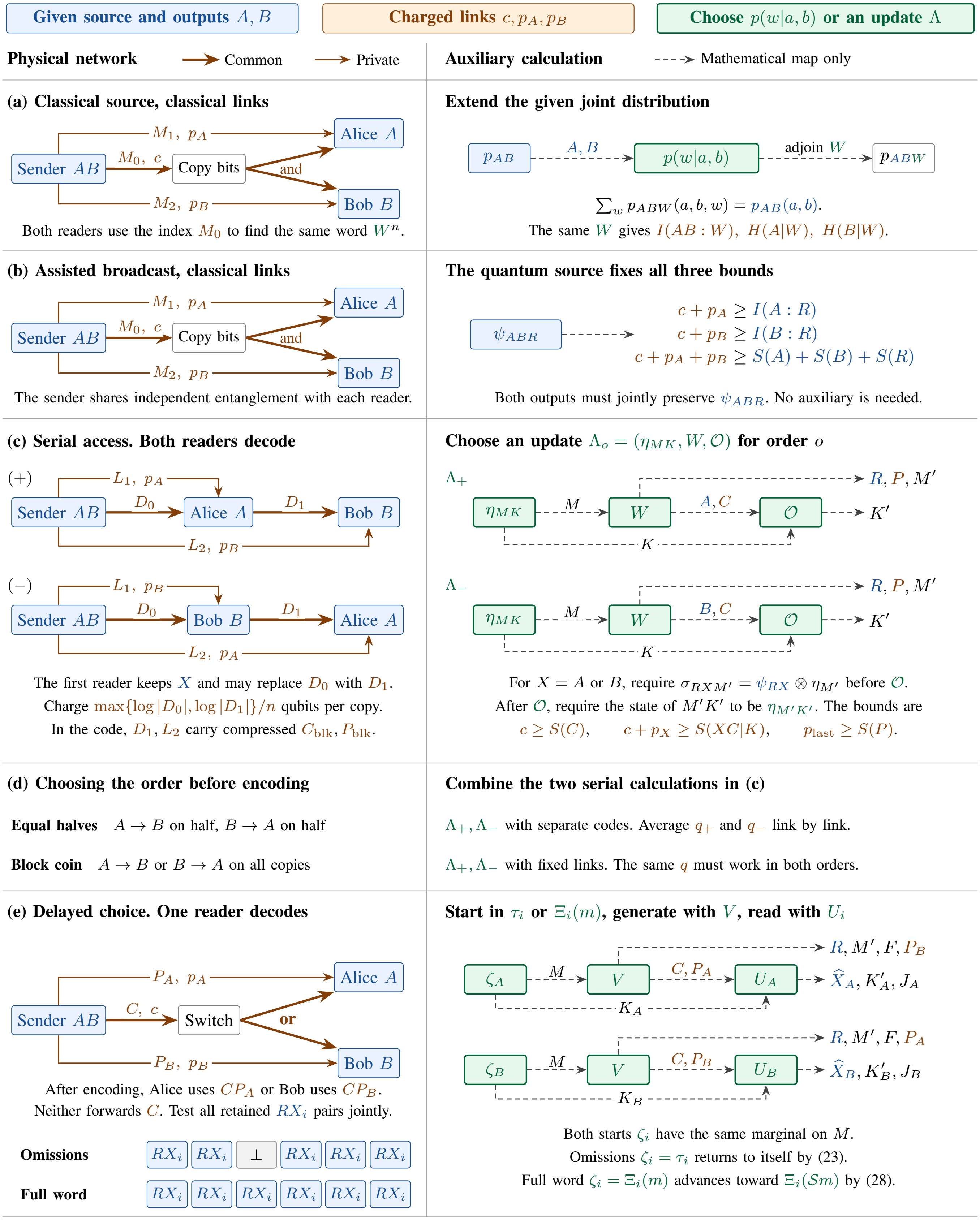
\begin{figure*}[!tp]
\centering
\begingroup
\definecolor{fixedink}{HTML}{164E96}
\definecolor{fixedbg}{HTML}{EAF2FF}
\definecolor{paidink}{HTML}{843E08}
\definecolor{paidbg}{HTML}{FFF0DC}
\newcommand{\givenreg}[1]{{\color{fixedink}#1}}
\newcommand{\paidreg}[1]{{\color{paidink}#1}}
\resizebox{.985\textwidth}{!}{%
\begin{tikzpicture}[x=1cm,y=1cm,>=Stealth,font=\small,
  block/.style={draw=black!50,rounded corners=1.5pt,fill=white,
    minimum height=.53cm,minimum width=1.12cm,inner sep=3pt,align=center},
  fixed/.style={block,draw=fixedink,fill=fixedbg,text=fixedink},
  select/.style={block,draw=choiceink,fill=auxwash,text=choiceink,line width=.7pt},
  paid/.style={block,draw=paidink,fill=paidbg,text=paidink},
  physical/.style={->,draw=paidink,line width=.60pt},
  common/.style={physical,line width=1.18pt},
  logical/.style={->,draw=black!74,dash pattern=on 2.6pt off 1.7pt,line width=.55pt},
  tag/.style={font=\footnotesize,fill=white,inner sep=1.2pt},
  bill/.style={tag,text=paidink},
  heading/.style={font=\small\bfseries,anchor=west,inner sep=0pt},
  sub/.style={font=\footnotesize,anchor=west,inner sep=0pt},
  note/.style={font=\footnotesize,align=center,inner sep=0pt},
  rule/.style={draw=black!35,thin}]
\path (0,.05) rectangle (17.7,-22.12);
\node[fixed,font=\small\bfseries,minimum width=5.30cm] at (2.72,-.26) {Given source and outputs $A,B$};
\node[paid,font=\small\bfseries,minimum width=5.65cm] at (8.64,-.26) {Charged links $c,p_A,p_B$};
\node[select,font=\small\bfseries,minimum width=5.75cm] at (14.76,-.26) {Choose $p(w|a,b)$ or an update $\Lambda$};
\node[heading] at (.08,-1.01) {Physical network};
\draw[common] (3.27,-1.01)--(3.95,-1.01);
\node[sub] at (4.03,-1.01) {Common};
\draw[physical] (5.67,-1.01)--(6.32,-1.01);
\node[sub] at (6.42,-1.01) {Private};
\node[heading] at (8.03,-1.01) {Auxiliary calculation};
\draw[logical] (11.84,-1.01)--(12.57,-1.01);
\node[sub] at (12.67,-1.01) {Mathematical map only};
\draw[rule] (7.70,-.71)--(7.70,-22.02);
\foreach \y in {-1.38,-4.47,-7.53,-13.78,-16.10,-22.02}
  \draw[rule] (0,\y)--(17.7,\y);
\foreach \offset/\titletext in {-2.99/{(a) Classical source, classical links},-6.06/{(b) Assisted broadcast, classical links}}{
\begin{scope}[yshift=\offset cm]
\node[heading] at (.08,1.2) {\titletext};
\node[fixed] (sender) at (1.02,0) {Sender $AB$};
\node[block,font=\footnotesize] (hub) at (3.75,0) {Copy bits};
\node[fixed] (alice) at (6.65,.64) {Alice $A$};
\node[fixed] (bob) at (6.65,-.64) {Bob $B$};
\draw[common] (sender)--node[bill,above] {$M_0,\ c$} (hub);
\draw[physical] (sender.north)|-node[pos=.72,bill] {$M_1,\ p_A$} (alice.west);
\draw[physical] (sender.south)|-node[pos=.72,bill] {$M_2,\ p_B$} (bob.west);
\draw[common] (hub.east)--(alice.south west);
\draw[common] (hub.east)--(bob.north west);
\node[note,text=paidink] at (5.24,0) {and};
\end{scope}}
\node[note] at (3.83,-4.13) {Both readers use the index $\paidreg{M_0}$ to find the same word $\auxvar{W}^n$.};
\node[heading] at (8.03,-1.79) {Extend the given joint distribution};
\node[fixed] (law) at (9.02,-2.80) {$p_{AB}$};
\node[select,minimum width=2.25cm] (kernel) at (12.60,-2.80) {$p(w|a,b)$};
\node[block] (joint) at (16.36,-2.80) {$p_{\givenreg{AB}\auxvar{W}}$};
\draw[logical] (law)--node[tag,above] {$\givenreg{A,B}$} (kernel);
\draw[logical] (kernel)--node[tag,above] {adjoin $\auxvar{W}$} (joint);
\node[note] at (12.82,-3.67) {$\sum_w p_{ABW}(a,b,w)=\givenreg{p_{AB}(a,b)}$.};
\node[note] at (12.82,-4.13) {The same $\auxvar{W}$ gives $\paidreg{I(AB:W),\ H(A|W),\ H(B|W)}$.};
\node[note] at (3.83,-7.17) {The sender shares independent entanglement with each reader.};
\node[heading] at (8.03,-4.86) {The quantum source fixes all three bounds};
\node[fixed,minimum width=1.65cm] (source) at (9.32,-6.00) {$\psi_{ABR}$};
\node[anchor=west,inner sep=0pt] (cuts) at (11.47,-6.00)
 {$\begin{aligned}
  \paidreg{c+p_A}&\ge \givenreg{I(A:R)}\\[-1pt]
  \paidreg{c+p_B}&\ge \givenreg{I(B:R)}\\[-1pt]
  \paidreg{c+p_A+p_B}&\ge \givenreg{S(A)+S(B)+S(R)}
 \end{aligned}$};
\draw[logical] (source)--(cuts.west);
\node[note] at (12.82,-7.17) {Both outputs must jointly preserve $\givenreg{\psi_{ABR}}$. No auxiliary is needed.};

\node[heading] at (.08,-7.95) {(c) Serial access. Both readers decode};
\node[heading] at (8.03,-7.95) {Choose an update $\auxvar{\Lambda_o=(\eta_{MK},W,\mathcal O)}$ for order $o$};
\foreach \offset/\signmark/\first/\second/\sys/\other in
 {-9.23/+/{Alice}/{Bob}/A/B,-11.18/-/{Bob}/{Alice}/B/A}{
\begin{scope}[yshift=\offset cm]
\node[fixed] (sender) at (1.02,0) {Sender $AB$};
\node[fixed] (first) at (3.92,0) {\first\ $\sys$};
\node[fixed] (second) at (6.65,0) {\second\ $\other$};
\draw[common] (sender)--node[bill,above] {$D_0$} (first);
\draw[common] (first)--node[bill,above] {$D_1$} (second);
\draw[physical] (sender.north)--(1.02,.61)--node[bill] {$L_1,\ p_{\sys}$}(3.92,.61)--(first.north);
\draw[physical] (sender.south)--(1.02,-.61)--node[bill] {$L_2,\ p_{\other}$}(6.65,-.61)--(second.south);
\node[sub] at (.08,.61) {$(\signmark)$};
\node[sub] at (8.03,.61) {$\auxvar{\Lambda_{\signmark}}$};
\node[select] (init) at (9.11,0) {$\eta_{MK}$};
\node[select] (gen) at (11.57,0) {$W$};
\node[select] (obs) at (14.31,0) {$\mathcal O$};
\draw[logical] (init)--node[tag,above] {$M$}(gen);
\draw[logical] (gen)--node[tag,above] {$\givenreg{\sys},\paidreg{C}$}(obs);
\draw[logical] (init.south)--(9.11,-.58)--node[tag] {$K$}(14.31,-.58)--(obs.south);
\draw[logical] (gen.north)--(11.57,.61)--(15.65,.61) node[right,inner sep=2pt] {$\givenreg R,\paidreg P,M'$};
\draw[logical] (obs.east)--(15.65,0) node[right,inner sep=2pt] {$K'$};
\end{scope}}
\node[note] at (3.83,-12.77) {The first reader keeps $\givenreg X$ and may replace $\paidreg{D_0}$ with $\paidreg{D_1}$.\\[3pt]
Charge $\paidreg{\max\{\log|D_0|,\log|D_1|\}/n}$ qubits per copy.\\[3pt]
In the code, $\paidreg{D_1},\paidreg{L_2}$ carry compressed $\paidreg{C_{\rm blk}},\paidreg{P_{\rm blk}}$.};
\node[note] at (12.82,-12.77) {For $X=A$ or $B$, require $\sigma_{RXM'}=\givenreg{\psi_{RX}}\otimes\eta_{M'}$ before $\auxvar{\mathcal O}$.\\[3pt]
After $\auxvar{\mathcal O}$, require the state of $M' K'$ to be $\auxvar{\eta_{M' K'}}$. The bounds are\\[3pt]
$\paidreg{c\ge S(C)},\qquad \paidreg{c+p_X\ge S(XC|K)},\qquad \paidreg{p_{\rm last}\ge S(P)}$.};
\node[heading] at (.08,-14.17) {(d) Choosing the order before encoding};
\node[heading] at (8.03,-14.17) {Combine the two serial calculations in (c)};
\node[sub] at (.15,-14.93) {\textbf{Equal halves}\quad $A\to B$ on half, $B\to A$ on half};
\node[sub] at (.15,-15.65) {\textbf{Block coin}\quad $A\to B$ or $B\to A$ on all copies};
\node[sub] at (8.03,-14.93) {$\auxvar{\Lambda_+,\Lambda_-}$ with separate codes. Average $\paidreg{q_+}$ and $\paidreg{q_-}$ link by link.};
\node[sub] at (8.03,-15.65) {$\auxvar{\Lambda_+,\Lambda_-}$ with fixed links. The same $\paidreg{q}$ must work in both orders.};

\node[heading] at (.08,-16.50) {(e) Delayed choice. One reader decodes};
\node[heading] at (8.03,-16.50) {Start in $\auxvar{\tau_i}$ or $\auxvar{\Xi_i(m)}$, generate with $\auxvar V$, read with $\auxvar{U_i}$};
\begin{scope}[yshift=-18.45cm]
\node[fixed] (sender) at (1.02,0) {Sender $AB$};
\node[block] (hub) at (3.75,0) {Switch};
\node[fixed] (alice) at (6.65,.78) {Alice $A$};
\node[fixed] (bob) at (6.65,-.78) {Bob $B$};
\draw[common] (sender)--node[bill,above] {$C,\ c$} (hub);
\draw[physical] (sender.north)|-node[pos=.72,bill] {$P_A,\ p_A$} (alice.west);
\draw[physical] (sender.south)|-node[pos=.72,bill] {$P_B,\ p_B$} (bob.west);
\draw[common] (hub.east)--(alice.south west);
\draw[common] (hub.east)--(bob.north west);
\node[font=\small\bfseries,text=paidink] at (5.18,0) {or};
\end{scope}
\node[note] at (3.83,-19.92) {After encoding, Alice uses $\paidreg{CP_A}$ or Bob uses $\paidreg{CP_B}$.\\[2pt]
Neither forwards $\paidreg C$. Test all retained $\givenreg{RX_i}$ pairs jointly.};
\foreach \yy/\titletext in {-20.89/{Omissions},-21.61/{Full word}}{
  \node[sub,font=\footnotesize\bfseries] at (.32,\yy) {\titletext};
  \foreach \pos in {1,2,3,4,5,6} {
    \node[fixed,inner sep=.7pt,minimum height=.49cm,minimum width=.73cm,font=\footnotesize]
       at ({2.18+.81*\pos},\yy) {$RX_i$};
  }}
\node[block,fill=black!5,draw=black!40,inner sep=.7pt,minimum height=.49cm,minimum width=.73cm,font=\footnotesize] at (4.61,-20.89) {$\perp$};
\foreach \offset/\i/\j in {-17.71/A/B,-19.35/B/A}{
\begin{scope}[yshift=\offset cm]
\node[select] (start) at (8.95,0) {$\zeta_{\i}$};
\node[select] (gen) at (11.18,0) {$V$};
\node[select] (reader) at (13.86,0) {$U_{\i}$};
\draw[logical] (start)--node[tag,above] {$M$}(gen);
\draw[logical] (gen)--node[tag,above] {$\paidreg{C,P_{\i}}$}(reader);
\draw[logical] (start.south)--(8.95,-.53)--node[tag] {$K_{\i}$}(13.86,-.53)--(reader.south);
\draw[logical] (gen.north)--(11.18,.58)--(14.93,.58) node[right,inner sep=2pt] {$\givenreg{R},M',F,\paidreg{P_{\j}}$};
\draw[logical] (reader.east)--(14.93,0) node[right,inner sep=2pt] {$\givenreg{\widehat X_{\i}},K'_{\i},J_{\i}$};
\end{scope}}
\node[note] at (12.82,-20.96) {Both starts $\auxvar{\zeta_i}$ have the same marginal on $M$.\\[3pt]
Omissions $\auxvar{\zeta_i=\tau_i}$ returns to itself by~\eqref{eq:test}.\\[3pt]
Full word $\auxvar{\zeta_i=\Xi_i(m)}$ advances toward $\auxvar{\Xi_i(\mathcal S m)}$ by~\eqref{eq:move-relative}.};
\end{tikzpicture}}
\endgroup
\caption{Rates $q=(c,p_A,p_B)$ count classical bits per copy in (a) and (b), qubits per copy in (c)--(e). Charge $M_0$ once. The sender's share of the pure source $\psi_{ABR}$ is $AB$. The reference $R$ is inaccessible. In (b)--(d) both outputs must jointly preserve $\psi_{ABR}$. In (c) the generator $W$ and observer $\mathcal O$ obey~\eqref{eq:dyn-renew}--\eqref{eq:dyn-stat}. The stationary construction compresses $C_{\rm blk}=C^n Z M_n$ and $P_{\rm blk}=P^n$, including the initial purifier $Z$ and final memory $M_n$. In (e) $\zeta_i$ initializes $MK_i$. The unused outputs are $F,J_i$ and the other private share. A blank $\perp$ marks a reported omission. Both delayed models price the same three registers. Theorems~\ref{thm:delayed} and~\ref{thm:move} specify different admissible updates.}
\label{fig:paired-diagrams}
\end{figure*}

\subsection{What Replaces the Classical Auxiliary?}
Figure~\ref{fig:paired-diagrams} separates the communication links
from the optimization. Table~\ref{tab:rates-compact} gives the
three prices together. Table~\ref{tab:results-guide} compares
the savings with~\eqref{eq:gw-opening}.

\emph{Copy.} If the common message is classical and the sender
shares entanglement independently with each receiver, three
entropy cuts give the region. Independence is used in the
total-rate converse (Theorem~\ref{thm:assisted-broadcast}).

\emph{Forward.} The classical choice of a codeword becomes a
quantum split of the second output. We first optimize over
blocks, then over a stationary generator and an observer of its
past (Theorems~\ref{thm:word} and~\ref{thm:dynamic}). Each
emitted share needs at most the rank of the second marginal.
A finite window suffices to approximate the best observer at a
fixed generator (Proposition~\ref{prop:observer-window}). The
generator dimension needed at prescribed accuracy remains open.

\emph{Choose later.} One preparation must support two alternative
readouts. Allowing announced omissions gives a finite stationary
test with exact memory return, a support constraint and approximate
product output (Theorem~\ref{thm:delayed}). It bounds the complete-word
region from outside. For complete words, Theorem~\ref{thm:move}
controls error by the distance the memory moves, for every
allowed mixture. One countable update can encode an unbounded
sequence of block codes. The criterion therefore gives no finite
search bound. Restricting this update to finite generator memory
forces zero error at a fixed point. On a noisy binary record this
restriction increases a private price from approximately $0.7345$ to $1$
qubit per copy (Proposition~\ref{prop:finite-record}).

For coherent records we find the entire minimum-total face under
both delayed criteria (Theorem~\ref{thm:endpoint}). We also compare
a switch with an active relay. The relay analysis gives a strong
additivity theorem for a doubly symmetric binary source paired
with an arbitrary finite bipartite state
(Proposition~\ref{prop:dsbs-additivity}).

\subsection{Conventions}

All source spaces and physical codes are finite. Section~\ref{sec:move} permits auxiliary memories on separable Hilbert spaces. We restrict inputs, including $R$, to their occupied supports. Write $X_A=A$, $X_B=B$ and $\theta_i=\psi_{RX_i}$. Use base-two logarithms for entropies, $H$ for Shannon entropy, $S$ for von Neumann entropy, $I$ for mutual information and $[x]_+=\max\{x,0\}$. A rate triple $(c,p_A,p_B)$ bounds the common and private log dimensions per copy. We take the closed upward region achievable at all sufficiently large lengths. Quantum errors vanish in trace norm, equivalently in half trace norm. The unassisted networks have no preshared entanglement, shared randomness or feedback to the sender.

\section{Why a quantum extension alone can overprice communication}\label{sec:physics}
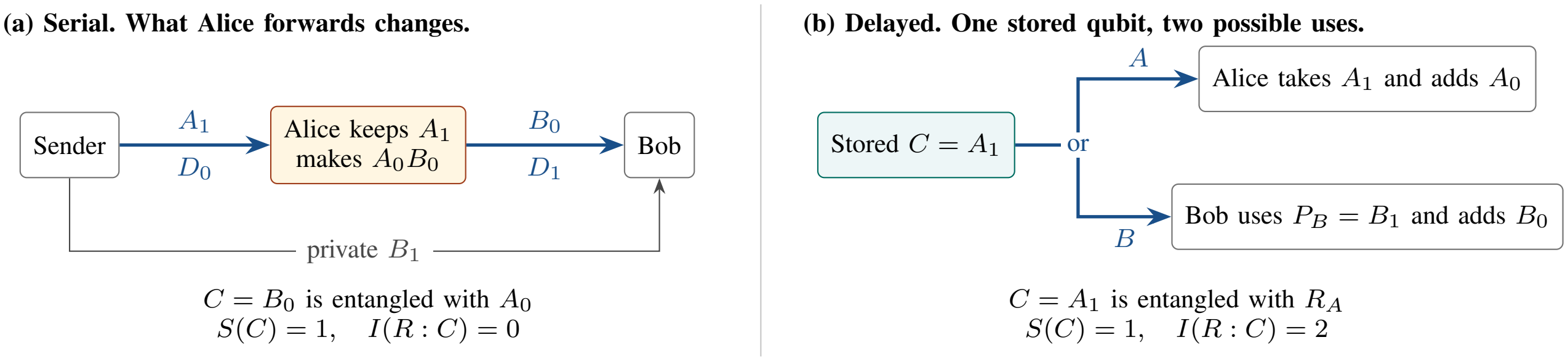
\begin{figure*}[!tp]
\centering
\centering
\begingroup
\definecolor{deepblue}{HTML}{194F89}
\definecolor{warm}{HTML}{A03F1D}
\definecolor{fresh}{HTML}{006D61}
\begin{tikzpicture}[x=1cm,y=1cm,>=Stealth,font=\footnotesize,
 phys/.style={draw=black!55,rounded corners=2pt,minimum height=7mm,fill=white,align=center,inner sep=4pt},
 trace/.style={draw=deepblue,line width=1pt,->}, leg/.style={anchor=west,inner sep=0pt}]
\node[leg] at (0,3.5) {\textbf{(a) Serial. What Alice forwards changes.}};
\node[leg] at (8.6,3.5) {\textbf{(b) Delayed. One stored qubit, two possible uses.}};
\draw[black!22] (8.15,-.06)--(8.15,3.72);
\node[phys] (s) at (.72,2.21) {Sender};
\node[phys,fill=choicewash,draw=warm] (a) at (3.93,2.21) {Alice keeps $A_1$\\makes $A_0B_0$};
\node[phys] (b) at (7.06,2.21) {Bob};
\draw[trace] (s)--node[above,deepblue] {$A_1$}node[below,deepblue] {$D_0$} (a);
\draw[trace] (a)--node[above,deepblue] {$B_0$}node[below,deepblue] {$D_1$} (b);
\draw[->,black!72] (s.south)--(.72,1.07)--node[fill=white] {private $B_1$} (7.06,1.07)--(b.south);
\node[phys,draw=fresh,fill=commonwash] (c) at (9.82,2.21) {Stored $C=A_1$};
\node[phys] (alice) at (14.67,2.92) {Alice takes $A_1$ and adds $A_0$};
\node[phys] (bob) at (14.67,1.44) {Bob uses $P_B=B_1$ and adds $B_0$};
\draw[trace] (c.east) -- (11.56,2.21) |- node[near end,above,deepblue] {$A$} (alice.west);
\draw[trace] (11.56,2.21) |- node[near end,below,deepblue] {$B$} (bob.west);
\node[fill=white,text=deepblue,inner sep=1.9pt] at (11.56,2.21) {or};
\node[align=center] at (3.93,.37) {$C=B_0$ is entangled with $A_0$\\$S(C)=1,\quad I(R:C)=0$};
\node[align=center] at (12.62,.37) {$C=A_1$ is entangled with $R_A$\\$S(C)=1,\quad I(R:C)=2$};
\end{tikzpicture}
\endgroup
\par\smallskip
\caption{Two realizations of $(c,p_A,p_B)=(1,0,1)$. Thick blue arrows show common access. In (a) the outgoing system $C$ of the auxiliary describes $D_1$ and differs from the incoming $D_0$. In (b) the sender prepares a single bank. The selected reader adds a locally mixed qubit. Bob can ignore $C$ in the phase drawn. To attain $(1,\tfrac12,\tfrac12)$ in (a), use separate codes in opposite orders on equal halves. At fixed order $A\to B$, $p_B\ge 2-c$. In (b) the sender can balance the rates by changing only the storage allocation.}
\label{fig:single-use}
\end{figure*}

Consider a source consisting of three independent Bell pairs,
\begin{equation}\label{eq:tri}
 |\Phi\rangle_{A_0 B_0}|\Phi\rangle_{A_1 R_A}|\Phi\rangle_{B_1 R_B},
 \qquad |\Phi\rangle=\frac{|00\rangle+|11\rangle}{\sqrt2}.
\end{equation}
Here $A=A_0A_1$, $B=B_0B_1$, and $R=R_AR_B$. At $c=1$ both unassisted networks can attain $(c,p_A,p_B)=(1,0,1)$, as shown in Fig.~\ref{fig:single-use}. The serial encoder sends $A_1$ to Alice and $B_1$ privately to Bob. Alice keeps $A_1$, prepares the known $A_0B_0$ pair and forwards $B_0$. With delayed choice the sender stores $A_1$ in common and $B_1$ on Bob's private link. The selected reader generates the missing local half of the $A_0B_0$ pair as a maximally mixed qubit. These operations preserve precisely the correlations required in each network.

\subsection{The Direct Substitution}
For a classical auxiliary $W$ both receivers can use the same description. A tempting quantum prescription is to choose any state $\rho_{ABW}$ extending the physical input $\rho_{AB}$ and ask for
\begin{equation*}
 c\ge I(AB:W),\qquad p_i\ge S(X_i|W),\quad i=A,B.
\end{equation*}
For any dimension of $W$, this overcharges both networks in Fig.~\ref{fig:single-use}. Other ways of pricing $W$ remain possible.

Indeed, $A_0 B_0$ is pure and hence factors from every extension. The remaining two input qubits $A_1,B_1$ are independent. Thus
\begin{align*}
 S(A|W)+S(B|W)
 &=4-I(A_1:W)-I(B_1:W)\\
 &\ge 4-I(A_1B_1:W)\ge 4-c .
\end{align*}
The first inequality is strong subadditivity~\cite{ssa}, $I(A_1:B_1|W)\ge0$. At $c=1$ this rule asks for at least three private qubits in total. The two protocols use just one. In fact the best equal private price under this rule is $2-c/2$ for $0\le c\le 4$. With probability $c/4$ give $W$ a purification of $A_1B_1$, and otherwise give it an empty symbol, using an independent flag to distinguish the cases. This attains the bound.

\emph{The source of the discrepancy.}
Conditioning on $W$ asks how uncertain each input still is given that system. It counts one qubit for each half of $A_0B_0$ because neither can be correlated with an outside register. Yet the sender need never transmit either of those input qubits. The pair is pure and independent of the reference. Alice can prepare a new pair and send half in the serial protocol. In delayed choice each reader needs only the local marginal of that pair.

\subsection{What a Quantum Auxiliary Has to Specify}
In serial access choose how to split Bob's information across a forwarded share $C$ and a private share $P$. The first decoder must leave Alice with $A$ and produce $C$. This explains the joint price of $AC$. On the triangle take the split $C=B_0$, $P=B_1$. The state $A_0C$ is pure, so
\[
 S(AC)=S(A_1)=1,\qquad S(C)=S(P)=1.
\]
There is no need for a history in this example. In general a candidate stationary update $\Lambda_+$ uses a memory $M$ to generate successive splits and an observer $K$ to retain what earlier $AC$ outputs predict about the next one. That replaces $S(AC)$ by $S(AC|K)$ in the price of Alice's two inputs. The observer is part of the entropy calculation. The network supplies no free memory shared with Alice.

In delayed choice choose one preparation of $C,P_A,P_B$ together with two ways to read it. In Fig.~\ref{fig:single-use}(b), $P_A$ is empty. The receiver's choice determines which operation acts on $C$. Optimizing a separate common state for each choice would give information about the request to the encoder. The stationary auxiliary $\Lambda_{\rm dc}$ therefore has one generator and two alternative reader updates. Their starts agree on the generator memory. Theorem~\ref{thm:delayed} handles announced omissions. Theorem~\ref{thm:move} handles complete words. In this example Section~\ref{sec:matched} gives the region directly.

\section{Lossless classical Gray--Wyner coding}
\label{sec:classical}

A classical encoder sees $n$ i.i.d.\ pairs $(A,B)$ and sends
$M_0$ to both readers, $M_1$ to Alice and $M_2$ to Bob. The
three rates bound $n^{-1}\log|\mathcal M_i|$ in bits per draw.
The probability that either word is decoded incorrectly must vanish.

\begin{theorem}[Classical Gray--Wyner region {\cite{graywyner}}]
\label{thm:classical-gw}
The achievable rates are exactly the nonnegative triples for which some
joint law $p(a,b)p(w|a,b)$ satisfies
\begin{equation}
\begin{aligned}
 c&\ge I(AB:W),\\
 p_A&\ge H(A|W),\qquad p_B\ge H(B|W).
\end{aligned}
\label{eq:classical-gw-region}
\end{equation}
One may take $|\mathcal W|\le m+2$, where
$m=|\operatorname{supp}p_{AB}|$.
\end{theorem}

\begin{IEEEproof}
At common rate strictly above $I(AB:W)$, an independent
$p_W^{\otimes n}$ codebook contains a jointly typical match with
probability tending to one. Indeed each trial succeeds on a typical
pair with probability $2^{-n(I(AB:W)+o(1))}$ as the tolerance
vanishes sufficiently slowly. Send its index, then the two
conditional typical-set indices. Their log sizes are at most
$nH(A|W)+o(n)$ and $nH(B|W)+o(n)$. Averaging fixes the codebook.

Conversely put $V_i=(M_0,A^{i-1},B^{i-1})$. Independence,
the chain rule and Fano's inequality give
\begin{align*}
 \log|\mathcal M_0|&\ge I(A^n B^n:M_0)=\sum_i I(A_i B_i:V_i),\\
 \log|\mathcal M_1|&\ge H(A^n|M_0)-o(n)\\
 &\ge \sum_i H(A_i|V_i)-o(n).
\end{align*}
Exchange $A,B$ for the other private link. At an independent
uniform time $T$, take $W=(T,V_T)$. Preserve the mean of $m-1$
posterior coordinates and the three posterior entropies of
$AB,A,B$. The support lemma~\cite[Lemma~15.4]{support} on the
connected posterior simplex gives $m+2$ points, using only
occupied pairs in the bound of~\cite[Prop.~1]{watanabe}.
Compactness gives~\eqref{eq:classical-gw-region}.
\end{IEEEproof}

On the \emph{Pangloss plane} the total rate equals the joint entropy,
the cost of sending the pair to a single decoder. Indeed,
\begin{align*}
 &I(AB:W)+H(A|W)+H(B|W)\\
 &\hspace{3em}=H(A,B)+I(A;B|W).
\end{align*}
Equality requires the three rate bounds to be tight and
$A,B$ to be conditionally independent given $W$. Conversely each such
$W$ gives a point on the plane. The least common rate there is
$\min_{\,A-W-B}I(AB:W)$, Wyner's common information~\cite{wyner}.

We can instead fix the two individual costs at $c+p_A=H(A)$ and $c+p_B=H(B)$. Adding the common and each private inequality separately yields $I(B:W|A)=I(A:W|B)=0$. Hence $p(w|a,b)$ agrees with both $p(w|a)$ and $p(w|b)$ on every occupied pair. It is constant on each connected component $Z$ of the bipartite support graph. The largest common rate on this face is therefore $H(Z)$, attained by $W=Z$. This is the G\'acs--K\"orner common information~\cite{gacsKorner}. A different operational use of common information is to synthesize a prescribed state locally from a shared seed~\cite{george}. In the networks below the input already exists and its reference correlations must survive. Section~\ref{subsec:delayed-common-information} compares the classical corner $W=A$ with the price of preserving a coherent record.

\section{Entanglement-assisted classical broadcast}
\label{sec:assisted}

\emph{Which assisted problem?} Beigi and Gohari~\cite[Sec.~3.1, preprint v4]{beigigohari} describe a result of Winter for classical source letters with arbitrary multipartite entanglement. Their Eq.~(3) assigns a quantum register to each reader. Their single-register Eq.~(4) relaxes that constraint. Here the source itself is quantum. We require joint reconstruction with the reference and allow only independent entanglement between the sender and each reader.

The direction of communication matters. Distributed
compression~\cite{distributedcompression} sends several inputs to
one receiver. Here one sender supplies two receivers. With only
private links this is the fixed-source form of broadcast
simulation~\cite{qrs,distributed}. We extend the private-link
benchmark of multipartite state splitting~\cite{distributed} by
charging a copied classical message once.

Write $A_1=A$ and $A_2=B$. The source is a finite-dimensional pure state
$|\psi\rangle_{A_1A_2R}$. The encoder holds both $A_1^n$ and $A_2^n$,
and the reference $R^n$ is inaccessible. A mixed source on $A_1A_2$
is included by choosing its purification. Receiver $i$ shares an
arbitrary finite pure entangled state with the encoder, independently
of the source and of the other pair. Let $T_i$ denote the receiver's
share. The encoder sends a copied classical string $M_0$ and private
classical strings $M_1,M_2$. Each decoder acts on $(T_i,M_0,M_i)$.
There is no feedback or communication between the receivers. Their
joint output on $\widehat A_1\widehat A_2R^n$ must approach
$\psi^{\otimes n}$ in half trace norm. Rates $c,p_A,p_B$ are
classical bits per source copy, with arbitrary local operations.

\begin{theorem}[Assisted broadcast region]
\label{thm:assisted-broadcast}
Put $a_i=I(A_i:R)_\psi$ and
$a_{12}=S(A_1)+S(A_2)+S(R)$. The exact region consists of the
nonnegative triples satisfying
\begin{equation}
\begin{aligned}
 c+p_A&\ge a_1,\qquad c+p_B\ge a_2,\\
 c+p_A+p_B&\ge a_{12}.
\end{aligned}
\label{eq:assisted-broadcast-region}
\end{equation}
\end{theorem}

\begin{IEEEproof}
First use private links only. For a pure state on $A_1A_2R$,
entanglement-assisted state splitting transfers $A_1$ while retaining
$A_2$ at the sender, at rate $\tfrac12 I(A_1:R)$ qubits and
$\tfrac12 I(A_1:A_2)$ shared ebits per copy~\cite{splitting,qrs}.
Teleporting the quantum message gives $a_1$ forward classical bits per
copy and consumes one additional ebit per teleported qubit
\cite{teleport}. The retained $A_2^n$ can then be Schumacher
compressed and teleported to receiver 2 at classical rate $2S(A_2)$,
preserving its correlations with the first receiver and $R^n$
\cite{schumacher,teleport}. The two errors add by trace-distance
contractivity. The two protocols use separate encoder--receiver
entanglement. The first receiver's decoding may be deferred until all
messages have been produced, since it acts on different systems from
the encoder's second operation.

The two orders of transmission give the private corners
$(a_1,2S(A_2))$ and $(2S(A_1),a_2)$. Both corners sum to $a_{12}$
by purity, and $2S(A_i)-a_i=I(A_1:A_2)\ge0$. Time sharing and rate
enlargement therefore give all private rates $r_i\ge a_i$,
$r_1+r_2\ge a_{12}$, as in fixed-source distributed state splitting
\cite{distributed}. For a triple in \eqref{eq:assisted-broadcast-region},
allocate $\tau$ common bits per copy to the first private string and
$c-\tau$ to the second. One can choose
\[
 \max\{0,a_1-p_A\}\le\tau\le\min\{c,c+p_B-a_2\}
\]
because of the three cuts and $a_{12}\ge a_1+a_2$. The enlarged
private capacities have sufficient sum as well. Sending the allocated
portions together on the common link lets each receiver recover its own
string. Integer rounding vanishes on dividing by $n$.

For the converse let $M=(M_0,M_1,M_2)$ and $L_i=(M_0,M_i)$.
Discarding the encoder's outcomes leaves the independent marginal
$\psi_R^{\otimes n}\otimes\rho_{T_1}\otimes\rho_{T_2}$ by no
signalling. Data processing and classicality of $L_i$ yield
\begin{align*}
 I(\widehat A_i:R^n)&\le I(T_iL_i:R^n)
    = I(L_i:R^n|T_i)\\
 &\le H(L_i)\le\log|\mathcal M_0|+\log|\mathcal M_i|.
\end{align*}
Continuity on the physical output and reference spaces gives
$I(\widehat A_i:R^n)=na_i+o(n)$, proving the individual cuts.

To count the common message once, use total correlation
$J(X:Y:Z)=S(X)+S(Y)+S(Z)-S(XYZ)$. Conditional on a classical
transcript, $J$ denotes the average of this quantity. For
$(X,Y,Z)=(T_1,T_2,R^n)$ the unconditioned $J$ vanishes, so
\begin{align*}
 J(X:Y:Z|M)
 &=I(XYZ:M)-I(X:M)\\
 &\quad-I(Y:M)-I(Z:M)\ \le H(M).
\end{align*}
At fixed transcript the two decoders act locally. Relative-entropy
data processing for $J$ therefore bounds
$J(\widehat A_1:\widehat A_2:R^n|M)$ by this same $H(M)$.
For the pure target $|\Psi\rangle=|\psi\rangle^{\otimes n}$ and conditional outputs
$\rho_m$, half trace error $\epsilon_n$ of their mean implies
$\sum_m p_m\langle\Psi|\rho_m|\Psi\rangle\ge1-\epsilon_n$.
The mean conditional half trace distance to $\Psi$ is then at most
$\sqrt{\epsilon_n}$. Entropy continuity on the physical systems,
whose log dimensions grow only linearly in $n$, gives
\[
 na_{12}-o(n)\le J(\widehat A_1:\widehat A_2:R^n|M)
 \le H(M)\le\sum_{i=0}^{2}\log|\mathcal M_i|.
\]
This establishes the sum cut for assistance of arbitrary dimension.
\end{IEEEproof}

For a pure entangled source on $A_1A_2$ with trivial $R$ and
$S(A_1)=E$, the individual reference cuts vanish. The sum cut still
requires $2E$ bits per copy. It measures the communication needed
to establish the desired correlations between receivers whose initial
resources were independent.
\section{The unassisted serial rate region}\label{sec:serial}
Classical cascade networks allow an intermediate terminal to process an incoming description before forwarding a message~\cite{yamamoto,cuff}. Here both receivers also have private links. We charge the larger common hop and require the two outputs to retain their joint quantum state.

Fix a finite-dimensional pure state $\psi_{ABR}$. The sender holds $A^nB^n$ of $\psi^{\otimes n}$, and $R^n$ is an inaccessible reference. Alice has to recover $A^n$ and can forward a quantum message to Bob, who has to recover $B^n$. More precisely, a code consists of three channels
\begin{align*}
 A^n B^n &\longrightarrow L_1 D_0 L_2,\\
 L_1 D_0 &\longrightarrow \widehat A D_1,\\
 L_2 D_1 &\longrightarrow \widehat B .
\end{align*}
Here $\widehat A$ and $\widehat B$ are copies of $A^n$ and $B^n$. Independent local ancillas, local randomness and discarding are allowed. There is no preshared entanglement or shared randomness. The common link has cost $\max\{\log|D_0|,\log|D_1|\}$, since Alice may replace the incoming register before forwarding it. The two private costs are $\log |L_1|$ and $\log |L_2|$. A nonnegative triple $(c,p_A,p_B)$ is achievable if codes for every sufficiently large $n$ have normalized costs with respective limit superiors at most $c,p_A,p_B$ and
\[
 \tfrac12\left\|\rho_{\widehat A\widehat B R^n}
                   -\psi_{ABR}^{\otimes n}\right\|_1\longrightarrow0 .
\]
We write $S$ for the von Neumann entropy.

Write $\theta=\psi_{AR}$, $H=S(B)=S(\theta)$ and $r=\operatorname{rank}\theta$. A split of $k$ copies is an isometry from the support of $\psi_B^{\otimes k}$ into arbitrary finite registers $C,P$. Acting on the original purification, it produces a pure state on $A^kR^kCP$. Minimizing $S(A^k C)$ over unrestricted splits alone gives the entanglement of purification of $A^k:R^k$~\cite{terhal}. This is the environment split for simulating a partial trace~\cite[Thm.~3(b),(c)]{qrs}. The network also prices $C$ and $P$ separately, so a split must supply all three entropies together.

\begin{theorem}[Block-split region]\label{thm:word}
The closed achievable region is the closure of the union over $k\geq1$ and all splits of the nonnegative triples satisfying
\begin{equation}\label{eq:word}
\begin{split}
 kc&\geq S(C),\qquad kp_B\geq S(P),\\
 k(c+p_A)&\geq S(A^kC).
\end{split}
\end{equation}
The same closed union is obtained with $|C|,|P|\leq r^k$.
\end{theorem}

\begin{IEEEproof}
For achievability, repeat a fixed split on $m$ independent blocks. The sender compresses $(A^kC)^m$ into the combined $D_0L_1$ links and $P^m$ into $L_2$. Alice decompresses the first register, retains $A^{km}$, compresses $C^m$ and forwards it as $D_1$. Bob decompresses both inputs and inverts the split on its image. Schumacher compression at any rate above the marginal entropy preserves a purification in trace distance, hence preserves every extension of the compressed marginal~\cite{schumacher}. Indeed, a typical projection of success probability $1-\delta$ contributes $(1-\delta)^2$ to entanglement fidelity, giving trace norm error at most $2\sqrt{2\delta}$. Contractivity and a telescoping replacement by the three ideal compression--decompression maps bound the joint error by the sum of their vanishing errors. Equation~\eqref{eq:word} with arbitrarily small rate slack accommodates all message sizes. At lengths $n=km+j$, $0\leq j<k$, the remaining copies can be sent on the private links at constant additional cost. A diagonal choice of slack and block lengths gives the closure for all sufficiently large $n$.

For the converse, dilate each channel of a code to an isometry~\cite{dilation}, retaining an encoder environment $F$ and decoder environments $J_1,J_2$. At bounded rates the input and output dimensions of each channel are exponential in $O(n)$, so minimal dilations have $\log |F|,\log |J_1|,\log |J_2|=O(n)$. The joint output is pure. By Uhlmann's theorem~\cite{uhlmann}, it is $o(1)$ in trace distance from $\psi^{\otimes n}\otimes\chi_{FJ_1J_2}$ for a pure $\chi$. Choose an isometry
\[
 U:\widehat B J_2\longrightarrow D_1 L_2 E
\]
which inverts the second decoder on its image, appending a fixed pure $E$ there. Enlarge $E$ just enough to extend this inverse on the orthogonal complement, so $\log|E|=O(n)$. Apply $U$ both to the actual output and to the nearby product. For the latter state set $C=D_1$, $P=L_2 E$. The three bounds are
\begin{align*}
 S(C)&\leq \log|D_1|+o(n),\\
 S(P)&\leq \log|L_2|+o(n),\\
 S(A^n C J_1)&\leq \log(|D_0||L_1|)+o(n).
\end{align*}
Indeed, in the actual inverted state $E$ is pure. Alice's isometry gives $S(\widehat A D_1J_1)=S(L_1D_0)$, regardless of correlations with the encoder or the reference. Transfer these entropies to the inverted product using the entropy continuity bound $\epsilon\log d+h_2(\epsilon)$ at trace distance $\epsilon$ in dimension $d$, with $h_2$ the binary entropy. All relevant logarithmic dimensions are $O(n)$.

Trace out $F$ and decompose $\chi_{J_1J_2}$ into pure states.
The same $U$ applies to every branch. By concavity each of
the three bounds controls its branch average. On each pure
branch, \emph{before} discarding $J_1$, use
\[
 S(A^n CJ_1)=S(R^n P).
\]
Write the branch's initial auxiliary state in Schmidt form
$\sum_z\sqrt{p_z}|z\rangle_{J_1}|v_z\rangle_{J_2}$. Holding
the second input of $U$ fixed at $|v_z\rangle$ gives a split
of $B^n$ into $CP$. Tracing $J_1$ produces precisely a mixture
of these splits on $C$, $P$ and $R^nP$. Apply concavity to
those three marginals. On each split $S(R^nP)=S(A^nC)$, so
one ensemble controls the three costs simultaneously. Approximate
its weights by the same rational frequencies on all links and
tensor the corresponding splits. Additivity on this product
gives the required bounds up to $o(1)$ per copy. No operation
on $R^n$ is required.

For entanglement of purification, Terhal et al.~\cite[Lemma~1]{terhal}
use extremality to bound the auxiliary dimensions. Ibinson, Linden and
Winter~\cite[Cor.~3]{ilw} bound both by the rank of the state.
We adapt this argument to control all three costs on average. Let $T$ denote the $D=r^k$ dimensional support of $\theta^{\otimes k}$ inside $A^kR^k$. Decompose the state on $TC$ into extreme states with fixed marginal $\theta^{\otimes k}$. Each extreme has rank at most $D$: if its support had dimension $d>D$, the map from Hermitian perturbations on that support to their partial traces on $T$ would have a nonzero kernel, since $d^2>D^2$. Small perturbations of both signs would give a nontrivial decomposition. The three costs are concave in the state on $TC$, because they are $S(C),S(A^kC),S(TC)$ there. Purify each extreme using $|P|\leq D$. Now decompose its state on $TP$ with fixed $T$ marginal, keeping this output space $P$. The costs in this second description are $S(TP),S(R^kP),S(P)$, again concave. Each new extreme has rank at most $D$ and can be purified with $|C|\leq D$. Uniqueness of purification realizes every resulting pure state as a split. Their average costs are bounded by the original costs. Tensoring rational frequencies as above preserves both exponential dimension bounds at the new block length.
\end{IEEEproof}

\section{The serial region from one stationary update}
\label{sec:dynamic}

Salek and Smith~\cite[Thm.~1 and Cor.~1]{saleksmith} use a stationary law and two backward recursions for a classical broadcast channel. Their entropy-rate upper bound~\cite[Thm.~2]{saleksmith} reduces to $H(AC|K)$ when a classical observer updates from $K,AC$ alone. We use a quantum observer with this restriction for serial access. Stationary quantum memories also occur in finitely correlated states~\cite{fnw}, and randomizing the origin of a repeated block occurs in ergodic channel coding~\cite{stationarycq}.

Theorem~\ref{thm:word} gives three entropy costs for each block
split. We recover these costs one letter at a time by optimizing
a generator together with a forward observer. The generator
emits the source letters and the two shares of Bob's description.
The observer processes the letters Alice keeps and the share she
forwards. Its memory records correlations that can
reduce the bound on the total rate into Alice.

Take Alice first and Bob second. For the pure source \(\psi_{ABR}\),
write \(V=AR\), \(\theta=\psi_{AR}\) and
\(r=\operatorname{rank}\theta=\operatorname{rank}\psi_B\).
A stationary update \(\Lambda_+=(\eta_{MK},W,\mathcal O)\) specifies the joint
state of the two memories, a generating isometry and an observer channel,
respectively. In one step,
\[
 W:M\longrightarrow VCPM', \qquad
 \mathcal O:KAC\longrightarrow K'.
\]
The primed registers are copies of the corresponding memory spaces.
Write \(\nu=\eta_M\) and
\(\sigma=(W\otimes I_K)\eta(W^\dagger\otimes I_K)\).
We require
\begin{align}
 \operatorname{Tr}_{CP}(W\nu W^\dagger)
    &=\theta_V\otimes\nu_{M'}, \label{eq:dyn-renew}\\
 (\operatorname{id}_{M'}\otimes\mathcal O)(\sigma_{M'KAC})
    &=\eta_{M'K'}. \label{eq:dyn-stat}
\end{align}
By \eqref{eq:dyn-renew}, discarding \(C,P\) leaves the source letter
in state \(\theta\), independent of the returning generator memory.
Iteration therefore gives independent and identically distributed (i.i.d.) source letters. By \eqref{eq:dyn-stat},
the observer restores the joint memory state using only \(K,A,C\).
It sends no feedback to the generator. All three entropies below use
the state just before the observer acts. For instance,
\(S_{\Lambda_+}(AC|K)\) in Table~\ref{tab:rates-compact} means
\(S(AC|K)_\sigma\).

\begin{theorem}[Stationary serial rate region]
\label{thm:dynamic}
For Alice first, the unassisted serial region is the closure of the
union over stationary updates satisfying \eqref{eq:dyn-renew} and
\eqref{eq:dyn-stat} of the nonnegative triples with
\begin{equation}
\begin{aligned}
 c&\ge S(C)_\sigma, & p_B&\ge S(P)_\sigma,\\[-2pt]
 c+p_A&\ge S(AC\mid K)_\sigma .
\end{aligned}
\label{eq:dyn-region}
\end{equation}
The two share alphabets may be restricted to
\(\dim C,\dim P\le r\). The internal memories \(M,K\) range over
arbitrary finite dimensions.
\end{theorem}

The sender compresses Alice's output together with the share she
must forward. The private message \(L_1\) and the common input \(D_0\)
carry that description jointly. Alice keeps her output and sends
the compressed forwarding share on \(D_1\). Bob combines it with
his private message \(L_2\). The larger of the two common widths
determines \(c\). This explains why \eqref{eq:dyn-region} uses
a joint bound for Alice and a separate share \(P\) for Bob.

For a fixed trial \(\Lambda_+\) and \(c\ge S(C)_\sigma\), the least private rates
certified by \eqref{eq:dyn-region} are
\([S(AC|K)_\sigma-c]_+\) and \(S(P)_\sigma\).
Only the bound on Alice's total input uses the observer, through
\(S(AC|K)=S(AC)-I(AC:K)\). The physical split below depends on
\(W,\nu\) alone and can have smaller block costs. Exactness applies
to the closed union over trials.

\begin{IEEEproof}
By Theorem~\ref{thm:word}, a split of the occupied \(B^k\) gives
a pure state on \(V^k C_{\rm blk}P_{\rm blk}\). The three costs
corresponding to \eqref{eq:dyn-region} are
\[
 \frac{1}{k}\bigl(S(C_{\rm blk}),S(P_{\rm blk}),S(A^k C_{\rm blk})\bigr).
\]
We first bound these costs using any stationary trial. We then
construct trials that recover the costs of any split with
\(\dim C_{\rm blk},\dim P_{\rm blk}\le r^k\), which suffices by the
same theorem.

\emph{From a trial to a physical split.}
Purify \(\nu\) by \(Z\) with \(\dim Z\le\dim M\) and apply \(W\)
successively \(n\) times. The emitted word together with \(Z,M_n\)
is pure. By \eqref{eq:dyn-renew}, its marginal on \(V^n M_n\) is
\(\theta^{\otimes n}\otimes\nu\). Uniqueness of purification gives
an isometry on the sender's occupied \(B^n\) that produces this
pure state without touching \(R^n\). Assign
\[
 C_{\rm blk}=C^n ZM_n,\qquad P_{\rm blk}=P^n .
\]
Stationarity and subadditivity give \(S(P_{\rm blk})\le nS(P)\) and
\(S(C_{\rm blk})\le nS(C)+2S(\nu)\).

For the joint cost put \(X=AC\). In a separate calculation start
\(MK_0\) in \(\eta\) and run the generator alone. Tracing out \(K_0\)
gives the same \(X^n\) marginal as in the physical split. The
observer's first \(i-1\) steps define a channel from \(K_0X_{<i}\)
to \(K_{i-1}\). We may apply it after generating the word because
there is no feedback. By \eqref{eq:dyn-stat}, the resulting
\(X_i K_{i-1}\) marginal is \(\sigma_{XK}\). Data processing on the
conditioning register now gives
\begin{align*}
 S(X^n\mid K_0)
 &=\sum_{i=1}^n S(X_i\mid K_0 X_{<i})\\
 &\le\sum_{i=1}^n S(X_i\mid K_{i-1})
 = n S(X\mid K)_\sigma .
\end{align*}
Every extension \(\eta_{MK_0}\) of \(\nu\) can be prepared from
the purification on \(MZ\) by a channel on \(Z\). This channel commutes
with generation, so \(S(X^n\mid Z)\le S(X^n\mid K_0)\).
The two boundary registers each have entropy \(S(\nu)\). Hence
\begin{equation}
\begin{aligned}
 S(A^n C_{\rm blk})&\le S(X^n\mid Z)+S(Z)+S(M_n)\\
 &\le nS(AC\mid K)_\sigma+2S(\nu).
\end{aligned}
\label{eq:dyn-boundary}
\end{equation}
All three bounds hold for the same split. At fixed trial the memory
contributions vanish after division by \(n\), proving achievability
by closure. Since the left side of \eqref{eq:dyn-boundary} is
nonnegative for every \(n\), each trial has \(S(AC\mid K)_\sigma\ge0\).

\emph{Embedding both shares in \(r\)-level symbols.}
Fix a \(k\)-letter split with the dimension bounds above. If \(r=1\),
both shares can be trivial and a memoryless isometry emits the pure
\(\theta\) at each step. For \(r\ge2\), repeat the split \(m\) times
and put \(N=mk\). We will use a uniformly random phase in the
resulting block. We therefore need to control the entropy of the
\emph{average} one-symbol state.

For either share \(D\in\{C_{\rm blk},P_{\rm blk}\}\), let
\(h=S(D)/k\). Embed its \(m\) copies isometrically in \(N\)
symbols \(D^{(1)},\dots,D^{(N)}\) of dimension \(r\) each, so that
\begin{equation}
 S\!\left(\frac{1}{N}\sum_{j=1}^N\rho_{D^{(j)}}\right)
 \le h+o(1).
\label{eq:dyn-type}
\end{equation}
If \(h=\log_2 r\), dimension alone gives this bound. Otherwise,
fix \(\delta>0\) and choose a distribution \(p\) on \(r\) symbols
with \(h<H(p)<\min\{\log_2 r,h+\delta\}\).
Choose length-\(N\) types \(p_N\to p\) and
\(0<\epsilon<H(p)-h\). The type class has size
\(2^{N(H(p)-o(1))}\). A spectral typical subspace of
\(\rho_{D}^{\otimes m}\) has probability tending to one and
dimension at most \(2^{N(h+\epsilon)}\). Map its eigenvectors to
distinct words of type \(p_N\). There are enough unused words for
all remaining eigenvectors since \((\dim D)^m\le r^N\).

For each typical eigenvector the position average of the output
marginals is \(\operatorname{diag}p_N\). The average for the full
state therefore tends to \(\operatorname{diag}p\). Entropy
continuity in dimension \(r\), followed by \(\delta\rightarrow0\),
gives \eqref{eq:dyn-type}. Both shares can use the same sequence of
repetition lengths. The two local isometries preserve all correlations
with the reference and between shares. In particular,
\[
 S(A^N C^N)=mS(A^k C_{\rm blk}).
\]
Denote the resulting pure block by \(\Omega_{V^N C^N P^N}\).

\begin{figure}[t]
\centering
\begin{tabular}{@{}lccc@{}}
 & \multicolumn{3}{c}{Period of the stationary process}\\
 & \(b-1\) & \(b\) & \(b+1\)\\
\midrule
Block \(b\)   & \(C^N,P^N\) & \(V^N\) & \\
Block \(b+1\) &             & \(C^N,P^N\) & \(V^N\)
\end{tabular}
\caption{The generator emits each block's split symbols one period
before its source letters. When the first \(A\) of block \(b\)
arrives, the observer already holds that block's \(C^N\).}
\label{fig:dyn-pipeline}
\end{figure}

\emph{Coupling the generator and observer.}
If \(V_j\) were emitted alongside its own \(C_jP_j\), it could
remain correlated with later split symbols in the generator, violating
\eqref{eq:dyn-renew}. We instead use two independent copies of
\(\Omega\). Each period of \(N\) steps emits the source letters
of the ready block and the split symbols of the next, fresh block
(Fig.~\ref{fig:dyn-pipeline}). Both memories store the same
uniform cyclic phase \(j\).

At phase 1 the generator holds the ready \(V^N\) and appends a
fresh pure \(\Omega\). At phase \(j\) it releases the ready \(V_j\)
and the fresh \(C_jP_j\). After step \(N\) it holds just the fresh
\(V^N\), ready for the next period. Appending a pure state and
reassigning tensor factors are isometric operations. Distinct phase
sectors have distinct successors, so these steps define one isometry
on their direct sum. Each retained \(V\) lies in
\(\operatorname{supp}\theta\) of dimension \(r\), though the number
of retained factors can grow with \(N\).

Before step \(j\), the observer holds \(C^N,A_{<j}\) of the ready
block and \(C_{<j}\) of the fresh block. It appends the incoming
\(A_j,C_j\). At the end of the period it keeps only the fresh
\(C^N\) and resets the phase. With \(a=\operatorname{rank}\psi_A\),
the history space at phase \(j\) has dimension at most
\(r^N(ar)^{j-1}\). The direct sum gives a finite \(K\). The observer reads the phase, appends on the occupied support and sends orthogonal inputs to a fixed state in the next sector.

Define \(\eta\) by averaging the joint memory states over the
phases. In each phase take the marginal of the two independent blocks
on precisely the registers held by the generator and observer.
At phase 1 only the ready block contributes, since the generator
appends the fresh block during that step. Each step takes its
memory marginal to the next one, proving \eqref{eq:dyn-stat}.
In the generator marginal the remaining ready source letters form
a product of copies of \(\theta\), independent of the fresh block.
Tracing out the two emitted shares thus leaves \(V_j\) in state
\(\theta\), independent of the returning generator in every phase,
including the reset. This proves \eqref{eq:dyn-renew}.

The \(C,P\) marginals are exactly the averages in
\eqref{eq:dyn-type}. For the joint cost, condition on the phase
stored in \(K\). Independence separates the ready and fresh blocks,
and the chain rule gives
\begin{align*}
 NS(AC\mid K)_\sigma
   &=\sum_{j=1}^N S(A_j\mid C^N A_{<j})\\
   &\quad+\sum_{j=1}^N S(C_j\mid C_{<j})\\
   &= S(A^N C^N).
\end{align*}
The ready block contributes \(S(A^N|C^N)\) and the fresh block
contributes \(S(C^N)\). We have recovered the normalized joint cost
exactly. Taking \(m\) large bounds both other costs by their block
values per letter up to vanishing slack, with \(\dim C,\dim P\le r\).
Closure over the splits proves the reverse inclusion.
\end{IEEEproof}

\subsection{How Much History Does the Observer Need?}

For a fixed generator, the observer can approach the entropy rate
by keeping a finite window of outputs. The other two costs in
\eqref{eq:dyn-region} are independent of this choice.

\begin{proposition}[Finite window]\label{prop:observer-window}
Fix \((\nu,W)\) satisfying \eqref{eq:dyn-renew}. Run \(W\) from
\(\nu\) and write \(X_i=A_iC_i\), \(X^t=X_1\cdots X_t\),
\(H_t=S(X^t)\) and \(H_0=0\). Then
\[
 \inf_{\eta,\mathcal O} S(AC\mid K)_\sigma
   = h \coloneqq \lim_{n\to\infty} H_n/n ,
\]
where the infimum is over finite observers satisfying
\eqref{eq:dyn-stat} with \(\eta_M=\nu\). Keeping the last \(t\)
outputs gives, for every \(t\ge0\),
\[
 0\le S(X_{t+1}\mid X^t)-h\le\frac{2S(\nu)}{t+1}.
\]
Thus for any \(\delta>0\) it suffices to take
\[
 |K|\le (|A|\,|C|)^{\lceil 2\log |M|/\delta\rceil}
\]
to come within \(\delta\) of the infimum.
\end{proposition}
\begin{IEEEproof}
The process is stationary since \(W\) returns the marginal \(\nu\).
Strong subadditivity makes \(H_{t+1}-H_t\) nonincreasing, so these
increments converge to their Ces\`aro limit \(h\). For any observer,
the conditioning argument in Theorem~\ref{thm:dynamic} gives
\(S(X^n\mid K_0)\le nS(AC\mid K)_\sigma\). Since the generator
produces \(X^n\) from \(M_0\) alone,
\[
 I(X^n:K_0)\le I(M_0:K_0)\le 2S(\nu).
\]
Adding the bounds and dividing by \(n\) gives \(h\le S(AC\mid K)_\sigma\)
in the limit.

For \(t\ge1\), take \(\eta\) to be the state of \(M_t X^t\) and
let the observer discard the oldest output and append the newest.
Stationarity gives \eqref{eq:dyn-stat} and the cost is \(H_{t+1}-H_t\).
For \(t=0\) take \(K\) trivial. To bound the excess, the future
outputs \(X_{m+1}^{m+k}=X_{m+1}\cdots X_{m+k}\) are generated from
\(M_m\), so
\begin{align*}
 H_m+H_k-H_{m+k}
   &=I(X^m:X_{m+1}^{m+k})\\
   &\le I(X^m:M_m)\le 2S(\nu).
\end{align*}
As \(k\to\infty\), \(H_{m+k}-H_k\to mh\). Taking \(m=t+1\) and
using \(H_{t+1}-H_t\le H_m/m\) proves the estimate. Each stored
output has dimension \(|A|\,|C|\), and \(S(\nu)\le\log |M|\).
\end{IEEEproof}

We next optimize the generator as well. For a state
\(\rho_{A_0R_0}\), let \(E_p(\rho)\) be the minimum of \(S(A_0C)\)
over purifications on \(A_0R_0CP\)~\cite{terhal}, and put
\[
 E_p^\infty(\rho)=\inf_{k\ge1} k^{-1} E_p(\rho^{\otimes k}).
\]

\begin{proposition}[Cost of a trivial observer]\label{prop:observer-gap}
Let \(r=\operatorname{rank}\rho\). Purify \(\rho\) with \(B\)
and append a maximally entangled pair of local dimension \(r\)
on \(A_1R_1\). Take \(A=A_0A_1\), \(R=R_0R_1\), Alice first and
\(c=p_B=\log r\). The least private rates for Alice in
Theorem~\ref{thm:dynamic}, optimizing over all finite generators
with unrestricted and trivial observers respectively, are
\[
 p_A^{\rm opt}=E_p^\infty(\rho),\qquad
 p_A^{|K|=1}=E_p(\rho).
\]
\end{proposition}
\begin{IEEEproof}
Every split of \(B^k\) leaves the added pairs pure and independent,
so \(S(A^kC)=k\log r+S(A_0^kC)\). The second term minimizes to
\(E_p(\rho^{\otimes k})\). The rank reduction in the proof of
Theorem~\ref{thm:word} gives an optimizer with both share dimensions
at most \(r^k\), meeting both share budgets. Thus \eqref{eq:word}
and closure give the first equality.

With \(K\) trivial, \eqref{eq:dyn-renew} again leaves \(A_1R_1\)
pure, and \(\sigma_{A_0R_0C}\) extends \(\rho\). Purifying this
extension gives \(S(A_0C)_\sigma\ge E_p(\rho)\). Hence every
generator obeys \(c+p_A\ge\log r+E_p(\rho)\), also in closure.
A one-copy optimal split with both share dimensions at most \(r\)
attains equality with \(M\) and \(K\) trivial.
\end{IEEEproof}

The extra private rate is therefore exactly
\(E_p(\rho)-E_p^\infty(\rho)\).

For example, let $\rho$ have weight $f=1/64$ on the singlet
and $(1-f)/3$ on each triplet. Then $c=p_B=2$. Using the
one-copy result of Baghali Khanian and Negari~\cite[Prop.~IV.3]{wernerpre}
and their mixing bound~\cite[Eq.~(9)]{wernerpre} with weight $1/16$ gives
\[
 p_A^{|K|=1}\simeq0.849253,\qquad p_A^{\rm opt}<0.848832 .
\]
Indeed if $C_f=H(u,v,v,v)$ with
$u=(3-2f+2\sqrt{3f(1-f)})/4$ and $v=(1-u)/3$, the two
expressions are $C_f$ and an upper bound
$1/16+(15/16)[C_{1/60}-h_2(1/60)]+h_2(f)$, respectively.
The strict comparison uses the cited preprint's one-copy lower
bound. It leaves open the power of a classical observer.

\subsection{How Common Width Changes the Two Private Rates}
For classical letters and the classical reconstruction test of
Theorem~\ref{thm:classical-gw}, Alice can read the common codeword
index and forward it unchanged to Bob. Charging its width once
implements any classical Gray--Wyner code at its original rates.
For a classical auxiliary \(W\), the two bounds on Alice's incoming
rates sum to
\[
 I(AB:W)+H(A|W)=H(AW)-H(W|AB).
\]
When \(W\) is a deterministic feature of the pair, the two incoming
links thus pay for \((A,W)\) together. In the quantum network Alice
keeps \(A\) and forwards \(C\). The corresponding trial bound is
\(c+p_A\ge S(AC)-I(AC:K)\).

The corresponding bounds for Bob have a useful decomposition.
\begin{equation}\label{eq:serial-private-balance}
 \begin{aligned}
 I(AB:W)+H(B|W)&=H(B)+I(A:W|B),\\
 S(C)+S(P)&=S(B)+I(C:P)\\
 &\quad+I(CP:\widetilde M).
 \end{aligned}
\end{equation}
The first line is the classical chain rule. For the quantum identity,
purify the incoming generator state \(\nu_M\) by \(\widetilde M\)
and apply the generating isometry to \(M\). Purity and
\eqref{eq:dyn-renew} give
\[
 S(CP|\widetilde M)=S(ARM')-S(\widetilde M)=S(B).
\]
The two additional terms in \eqref{eq:serial-private-balance}
measure the correlation of \(C\) with \(P\) and that of \(CP\)
with the purification of the incoming memory.

Fix a trial and let \(d=c-S(C)\ge0\) be the common width above the
forwarding bound. Write \(p_i^{\min}\) for the least private rate
certified by the chosen inequalities at this budget. Then
\begin{equation}\label{eq:serial-opposite-width}
\begin{aligned}
 p_A^{\min}&=\bigl[S(A|C)\ratechange{-I(AC:K)}-d\bigr]_+,\\
 p_B^{\min}&=S(B)-c+d\ratechange{+I(C:P)+I(CP:\widetilde M)}.
\end{aligned}
\end{equation}
Each extra unit of common width can replace one unit of Alice's
private input until it reaches zero. For Bob the \(+d\) cancels
the part of \(-c\) beyond the forwarding bound, leaving \(S(P)\).
Before clipping at zero, an equal and opposite correction for Alice's history term would
require \(I(AC:K)=I(C:P)+I(CP:\widetilde M)\).

This identity can fail even at minimum total rate. Take three Bell
pairs, one on \(A_0B\) and two pairing \(A_1,A_2\) with the reference.
Set \(A=A_0A_1A_2\) and initialize \(MK\) in a Bell pair. The
generator emits \(M\) as \(A_0\), prepares the two reference pairs
and creates a fresh Bell pair on \(CM'\). Take \(P\) trivial.
The observer keeps \(C\) as \(K'\). Thus \(M'K'\) is again a Bell
pair and \(ARM'\) has the renewal marginal. We have \(I(AC:K)=2\)
bits while both correlation terms for Bob vanish. At \(c=1\)
the trial certifies \((p_A,p_B)=(1,0)\). Replacing the observer
by a trivial memory raises Alice's displayed bound to 3 because
\(S(AC)=4\). The generator, its initial marginal and hence the
physical split are unchanged.

To see why the total is optimal, observe that every pure block
split satisfies
\begin{align*}
 S(A^k C)+S(P)&\ge S(A^k CP)=kS(R),\\
 S(C)+S(P)&\ge S(CP)=kS(B).
\end{align*}
Theorem~\ref{thm:word} therefore bounds \(c+p_A+p_B\) below by
\(\max\{S(B),S(R)\}\), equal to 2 in this example. For any pure
source, taking \(C=B\) and trivial \(P\) achieves this maximum
as the common rate with both private rates zero. This gives the
minimum total for Alice first. For a Bell pair on \(AB\) with
trivial \(R\), the minimum is one qubit.

\subsection{A Public Choice of Decoding Order}
\label{sec:half-order-private}
Write \(\mathcal R_{A\to B}\) and \(\mathcal R_{B\to A}\) for the
two directed regions of Theorem~\ref{thm:dynamic}. In both,
\(p_A,p_B\) refer to the named receivers in the rate triple
\((c,p_A,p_B)\). The order is announced before encoding. The
receivers have no preshared resources and must recover the joint
state of both outputs and the reference with vanishing error.

\emph{Separate codes on equal halves.}
Assign half of an even block of \(N\) copies to each order and
encode and decode the two halves independently. For each half
charge the larger of its incoming and forwarded common log dimensions.
Add these charges and divide by \(N\). The exact region is
\begin{equation}\label{eq:half-order-region}
 \mathcal R_{\rm separate}
 =\overline{\bigl\{(q_++q_-)/2:
     q_+\in\mathcal R_{A\to B},\ q_-\in\mathcal R_{B\to A}\bigr\}} .
\end{equation}
The two halves may use different trials and rate allocations.
Concatenating their codes adds the log dimensions and bounds the
joint trace error by the sum of the two errors. Conversely, tracing
out either half gives a reliable directed code for the other. Take
a convergent subsequence of the bounded allocations and apply the
block converse of Theorem~\ref{thm:word} to each half. Their average
gives \eqref{eq:half-order-region} by upward closure.

\emph{Random partitions.}
A source-independent balanced partition announced before encoding
gives the same region under the same total link limits for every
draw. Permute the i.i.d. positions to use the two separate codes.
For the converse fix a partition of at most average error and undo
the permutation.

Independent public fair coins at each position also give
\eqref{eq:half-order-region} under average error and separate coding.
With probability tending to one, both group sizes lie within
\(N^{2/3}\) of \(N/2\). Use the directed codes at the realized sizes,
padding to the maximum widths over this range, and use a default
output otherwise. Conversely, choose a schedule in this range whose
error is at most the conditional average there. That average tends
to zero and the two relative sizes tend to \(1/2\), so the same
directed converses apply.

\emph{One fair coin for the whole block.}
With fixed link limits each order must fit the same installed
rates. Hence
\begin{equation}\label{eq:one-coin}
 \mathcal R_{\rm coin}=\mathcal R_{A\to B}\cap\mathcal R_{B\to A}.
\end{equation}
Indeed, each conditional error is at most twice the average.
Conversely, use the corresponding directed code for the announced
order. If only expected log dimensions are constrained, the two
conditional rate triples average as in \eqref{eq:half-order-region}.
In particular the common charge is
\(N^{-1}\mathbb E_o\max\{\log|D_{0,o}|,\log|D_{1,o}|\}\).
Each is bounded by twice the available average in each coordinate,
so the same subsequence argument applies.

For example, take Bell pairs on \(A_0B\) and \(A_1R\), with
\(A=A_0A_1\). At zero private rates the least common rate is
\(\max\{S(B),S(R)\}=1\) qubit for Alice first and
\(\max\{S(A),S(R)\}=2\) for Bob first. Equal halves cost \(3/2\)
qubits per copy. A single block coin gives the same minimum expected
cost but requires a peak width of 2.

\emph{Private savings on separate halves.}
For each order \(o=i\to j\), choose a stationary trial with
forwarded share \(C_o\), private share \(P_o\) for \(j\) and
observer memory \(K_o\). Allocate \(c_o\ge S(C_o)\), with
\((c_{A\to B}+c_{B\to A})/2\le c\). Relative to sending each
output privately at its marginal entropy, the savings certified
by \eqref{eq:serial-opposite-width} in this order are
\begin{equation}\label{eq:order-specific-savings}
\begin{aligned}
 d_o &=c_o-S(C_o),\\
 s_i^{\rm first}
 &=\min\{S(i),\ I(i:C_o)+I(iC_o:K_o)+d_o\},\\
 s_j^{\rm last}
 &=S(j)-S(P_o).
\end{aligned}
\end{equation}
The cap keeps the first private rate nonnegative within its half.
The last receiver's saving can be negative when \(S(P_o)>S(j)\).
To express it through correlations, let \(Z_o\) comprise the
returning generator memory and a purification of the incoming
generator memory. The state on \(iR C_oP_o Z_o\) is pure.
Expanding the mutual informations and using \(S(iR)=S(j)\) gives
\[
 s_j^{\rm last}=\tfrac12\bigl[I(C_o Z_o:iR)-I(C_o Z_o:P_o)\bigr].
\]
We use \(Z_o\) only to evaluate these quantities.

Each named private link pays the mean of its two rates. The least
rates certified by the two chosen trials and allocations are
\begin{equation}\label{eq:fair-private-savings}
\begin{aligned}
 p_A^{\min}&=S(A)-\tfrac12(s_A^{\rm first}+s_A^{\rm last}),\\
 p_B^{\min}&=S(B)-\tfrac12(s_B^{\rm first}+s_B^{\rm last}).
\end{aligned}
\end{equation}
Taking the closed union over the trials and budgets gives
\eqref{eq:half-order-region}. Each receiver gets the history
correction in the half where it is first, subject to the cap.
Specifically, fix both generators, their initial marginals and both
budgets. Replacing the observer for \(o=i\to j\) by a trivial
memory increases the displayed bound on \(p_i\) by
\[
 \tfrac12\min\!\left\{ I(iC_o:K_o),\ [S(i|C_o)-d_o]_+\right\}.
\]
The bound for \(j\) is unchanged because its private share has the
same marginal. This comparison concerns the bounds for
separate codes. It gives no converse for a joint code that can use
both routes for the same letters.

\section{Delayed Choice}\label{sec:delay}
At each length $n$ the sender encodes the $A^nB^n$ share of $\psi_{ABR}^{\otimes n}$ into $C,P_A,P_B$ before learning the request. Reader $i$ receives only $CP_i$. There is no assistance or feedback. The encoder and both decoders are fixed in advance. We test the two decoders in separate experiments on the same preparation. The full-word region $\mathcal D$ requires
\begin{equation}\label{eq:whole}
 \|\rho_{R^n\widehat X_i^n}-\theta_i^{\otimes n}\|_1\to0
 \qquad (i=A,B).
\end{equation}
Averaging the errors with fixed positive request probabilities gives the same criterion.

\subsection{A Regularized Formula}
For a request known in advance, the sender simulates a partial trace on $AB$. The unassisted cost on this input is the regularized entanglement of purification of $RX_i$~\cite[Thm.~3(c)]{qrs}. In blind compression~\cite{blindki,blindkw} the sender holds only the register to be compressed. Here the sender holds both registers and must choose one common message that works for either request.

Write $r=\psi_R$ and take $\mathcal H_R=\operatorname{supp}r$. A packet of length $b$ consists of a pure state on $R^bCP_AP_BG$ and two decoders acting on $CP_i$. The sender keeps $G$. We price the three messages by
\begin{equation}\label{eq:packet-price}
 S(C)\le bc+o(b),\qquad S(P_i)\le bp_i+o(b).
\end{equation}

\begin{lemma}[Slow repetition]\label{lem:slow}
A rate triple belongs to $\mathcal D$ exactly when there are packets at every sufficiently large $b$ with log dimensions $O(b)$ satisfying~\eqref{eq:whole} and~\eqref{eq:packet-price}. One may require the exact reference $r^{\otimes b}$ or allow $o(1)$ trace error in this marginal. The characterization also holds when $\theta_i$ are replaced throughout by any two fixed targets $\zeta_i$ with common reference marginal $r$.
\end{lemma}
\begin{IEEEproof}
Dilating any code and restricting $G$ to its Schmidt support gives packets with the exact reference. Conversely, for reference trace error $\eta_b=o(1)$, Uhlmann's theorem~\cite{uhlmann} gives an isometry on $A^bB^b$ preparing the packet to trace error at most $2\sqrt{\eta_b}$, padding $G$ if needed. This single encoder serves both requests. By entropy continuity~\cite{audenaert}, each price changes by $o(b)$. Let $\delta_b\to0$ bound both decoding errors, including the $2\sqrt{\eta_b}$ cost of correcting the reference.

Repeat this preparation independently $k$ times. For a message of dimension $d_b$ and entropy $S$, sample an eigenvalue $\lambda$ with its spectral weight. Since
$\Pr\{-\log\lambda>\log d_b+u\}\le2^{-u}$ for $u\ge0$, the variance of $-\log\lambda$ is $O(b^2)$ uniformly in $b$. On $k$ copies keep the subspace spanned by eigenvectors whose eigenvalues are at least $2^{-kS-k^{3/4}b}$. Chebyshev's inequality bounds the rejected mass by $O(k^{-1/2})$. The compressed message, including a failure flag, has log dimension at most $kS+k^{3/4}b+1$. The projections commute, so by gentleness~\cite{gentle} compression and decompression disturb the joint state by $O(k^{-1/4})$ in trace norm. Tracing out the unused message preserves this bound. Decoding adds at most $k\delta_b$.

Choose increasing $B_j\ge j$ with $\delta_b\le j^{-2}$ for all $b\ge B_j$. At length $N$ take the largest $k$ with $kB_k\le N$ and set $b=\lfloor N/k\rfloor$. Then $k\to\infty$, $k\le\sqrt N$ and $k\delta_b\le1/k$. The compression overhead per letter is $O(k^{-1/4})+o(1)$. Send both shares $AB$ of the fewer than $k$ remaining copies in common at cost $o(N)$. The selected reader can map this purification of $r$ to any extension $\zeta_i$ by a local channel.
\end{IEEEproof}

\subsection{Announced Omissions}
The selected reader now applies an instrument to $CP_i$ with classical outcome $S$, the set of omitted positions, and quantum output $\widehat X_i^{S^c}$. The region $\mathcal D_{\rm omit}$ requires, for each reader,
\begin{align}
 \mathbb E|S|/n&\to0,\nonumber\\
 \sum_s p(s)\left\|\rho_{R^{s^c}\widehat X_i^{s^c}|S=s}
             -\theta_i^{\otimes |s^c|}\right\|_1&\to0.
 \label{eq:omit}
\end{align}
Before conditioning on $S$, trace preservation fixes the reference state at $r^{\otimes n}$. Conditioned on $S$, we test the entire retained word jointly with its references and impose no separate test on the omitted references. Vanishing mean symbol error alone would be weaker.

Adjoin an orthogonal blank $|\perp_i\rangle$ to each output space $\widehat X_i$. Set $Y_i=R\widehat X_i$ and
\[
 L_i=\operatorname{supp}\theta_i\ \oplus\
       (\mathcal H_R\otimes\operatorname{span}\{|\perp_i\rangle\}).
\]
The stationary auxiliary $\Lambda_{\rm dc}$ uses two initial states $\tau_i$ on $MK_i$ with a common marginal $\nu$ on $M$. It uses the three isometries
\begin{equation}\label{eq:dc-maps}
 \begin{aligned}
 V&:M\longrightarrow RCP_AP_BFM',\\
 U_i&:K_iCP_i\longrightarrow\widehat X_i K'_iJ_i .
 \end{aligned}
\end{equation}
The generator $V$ serves both readers. Primes denote new copies of the memories and $F,J_i$ are discards. In experiment $i$ apply $V$ and then $U_i$ to $\tau_i$. Write $\omega_i$ for the resulting state on $Y_iM'K'_i$. The two starts need only agree on $M$. They need not admit a joint extension on $MK_AK_B$.

A triple $q=(c,p_A,p_B)$ belongs to $\mathcal L$ if and only if for every $\epsilon>0$ there is a finite auxiliary satisfying, for both readers,
\begin{align}
 (\omega_i)_{M'K'_i}&=\tau_i,\qquad
 \operatorname{supp}(\omega_i)_{Y_i}\subseteq L_i,\nonumber\\
 \|\omega_i-\theta_i\otimes\tau_i\|_1&\le\epsilon,\label{eq:test}\\
 S(C)&\le c+\epsilon,\quad S(P_i)\le p_i+\epsilon.\nonumber
\end{align}
All three entropies use $\sigma=V\nu V^\dagger$ before readout. For instance $S_{\Lambda_{\rm dc}}(C)=S(\sigma_C)$. Each of $C,P_A,P_B$ has dimension at most
\[
 d=\left\lceil 2^{4+2(\log\dim R+c+p_A+p_B)}\right\rceil.
\]
Memory sizes may grow as $\epsilon$ decreases. The generator describes a comparison state. By contraction, \eqref{eq:test} gives $\|\sigma_R-r\|_1\le\epsilon$, but exact memory return still permits correlations among successive references. The physical encoder acts only on $A^nB^n$.

For $0<t<1$, let $\mathcal D_e(t)$ be the full-word region for the same input with targets
\[
 \theta_i(t)=(1-t)\theta_i+t\,r\otimes|\perp_i\rangle\langle\perp_i| .
\]
Here the test includes the independent erasure flags and all $n$ references.

\begin{theorem}[One preparation and two possible readers]\label{thm:delayed}
For every finite pure source,
\begin{equation}\label{eq:main-d}
 \boxed{\displaystyle
 \mathcal D\ \subseteq\ \mathcal D_{\rm omit}
       =\mathcal L=\bigcap_{0<t<1}\mathcal D_e(t).}
\end{equation}
The following stronger test gives the same $\mathcal D_{\rm omit}$. The designer chooses one sequence $k_n=o(n)$ for both requests. The selected reader omits exactly $k_n$ letters. The joint state of the set, retained outputs and all references must approach the ideal state in trace norm. In that state the set is uniform among $k_n$-subsets. Conditional on the set, the retained pairs have their product target, independent of the omitted references in state $r^{\otimes k_n}$.

If for each $i$ there is an output unit vector $a_i$ with
$\mathcal H_R\otimes\operatorname{span}\{|a_i\rangle\}\subseteq\operatorname{supp}\theta_i$, then $\mathcal D=\mathcal L$ as well.
\end{theorem}

For example, consider the source
\[
 \sum_x\sqrt{p_x}|x\rangle_R
 \big(\sqrt{\alpha}|x\rangle_A|0\rangle_B+
       \sqrt{1-\alpha}|0\rangle_A|x\rangle_B\big)
\]
with $0<\alpha<1$, $p_x>0$ and $x$ ranging over nonzero basis labels. Each $\theta_i$ dominates a positive multiple of $r\otimes|0\rangle\langle0|$. Thus both targets can be singular and still meet the support condition.

\subsection{From a Code to a Stationary Update}
We first prove $\mathcal D_{\rm omit}\subseteq\mathcal L$. At length $b$ pad each omission with a blank. By~\eqref{eq:omit} the projection onto $L_i^{\otimes b}$ succeeds with probability $1-o(1)$. The average site trace error against $\theta_i$ is bounded by the conditional error in~\eqref{eq:omit} plus $2\mathbb E|S|/b$. Given $S=s$, Araki--Lieb~\cite{triangle} bounds the word entropy below by the retained entropy minus $|s|\log\dim R$. Averaging and using concavity and continuity gives $S(Y_i^b)\ge bS(\theta_i)-o(b)$. Subadditivity and the site error bound give the reverse estimate. Thus the total correlation
\[
 T_i^{(b)}=\sum_{\ell=1}^b S(Y_{i,\ell})-S(Y_i^b)
\]
is $o(b)$.

\emph{Exact support for both readers.}
Dilate the sender, restrict $G$ to its Schmidt support and trace out $C$ to obtain $w$ on $R^bGP_AP_B$. For $j\ne i$ the systems $R^bGP_j$ lie outside reader $i$'s control. Their marginal $x_i=\operatorname{Tr}_{P_i}w$ is unchanged by decoding. Project the decoded extension on $Y_i^bGP_j$ onto $L_i^{\otimes b}$ and normalize. Call the result $e_i$ and its outside marginal $y_i$. Gentleness gives $\|y_i-x_i\|_1=o(1)$.

For any densities $\pi_i$ on $P_i$, put
\[
 w'=w+\sum_{i=A,B}(y_i-x_i)_+\otimes\pi_i ,
\]
where the positive part is spectral and tensor factors are reordered. Each difference $\operatorname{Tr}_{P_i}w'-y_i$ is positive semidefinite. Add it tensored with the all-blank output to $e_i$. Divide all three operators by $\operatorname{Tr}w'=1+o(1)$. Both extensions now have the required support and agree exactly with the new state on their respective outside systems. The reference law may change. All three states move by $o(1)$ in trace norm, so the site and total correlation estimates persist.

\emph{Message dimensions.}
Purify the adjusted state with a new $C$. For each $i$, $CP_i$ purifies the outside marginal, hence a decoder on $CP_i$ realizes the adjusted extension. The original $w$ had rank at most $2^{b(c+o(1))}$. Closeness to $w$ puts mass $1-o(1)$ of the new common spectrum on at most this many eigenvectors. The Schmidt bound on $G$ gives
\[
 b^{-1}\log\dim C\le 2\log\dim R+c+2p_A+2p_B+o(1).
\]
The private dimensions are unchanged.

For a message of rate $a\in\{c,p_A,p_B\}$, map the eigenvectors carrying this mass to distinct words of one type in a $d$-letter alphabet. For a private message we may use its whole spectrum. Choose the type entropy $H=a+o(1)$ so that the lower bound $2^{bH}/(b+1)^d$ on the number of length-$b$ words covers the required dimension. The strict slack in $\log d$ permits this choice and leaves enough unused words for the rest of the basis. The position-averaged symbol state lies within $o(1)$ of the diagonal type distribution in trace norm, so its entropy is at most $a+o(1)$.

\emph{Stationarity.}
Use the staggered schedule of Fig.~\ref{fig:dyn-pipeline}. At phase $\ell$ the generator releases reference $\ell$ of a ready packet and the three message symbols at position $\ell$ of an independent fresh packet. The reader releases decoded letter $\ell$ of the ready packet and collects the fresh symbols available to it. Between steps the generator keeps the ready reference suffix and the rest of the fresh preparation. The reader keeps its decoded suffix and fresh prefix. At the last step it decodes the completed fresh messages for the next period. The discards $F,J_i$ receive $G$ and the decoder environment, respectively. Experiment $i$ traces out the other emitted share $P_j$.

Store the same uniform cyclic phase in both memories. These steps define isometries on the direct sum of the phase spaces. The phase marginals advance into one another, giving exact joint return. The generator marginal is common because neither decoder changes the reference suffix. At a fixed phase the fresh packet is independent of the released pair. Thus the mutual information of this pair with the returned memories, averaged over phases, equals
\[
 \frac1b\sum_{\ell=1}^b I(Y_{i,\ell}:Y_{i,>\ell})
 =T_i^{(b)}/b.
\]
By Pinsker's inequality and concavity of the square root, replacing the pair and memories by their product within each phase costs $o(1)$ on average in trace norm. Replacing the pair marginal by $\theta_i$ costs the mean site error. Averaging gives~\eqref{eq:test}.

\subsection{Coding from One Preparation}

The obstacle is already visible for a classical word. Let $n$
be even and draw uniformly from strings of weight $n/2$. Every
site is fair and the relative entropy to the fair product is
$n-\log\binom{n}{n/2}=O(\log n)$. Yet the trace norm distance
between the two diagonal states tends to two. Replacing each bit
independently by a fresh fair bit with probability $1-s$ leaves
the count variance per site at $(1-s^2)/4$, below $1/4$ for $s>0$.
One must control the fluctuations as well as the mean.

Here is the construction behind Proposition~\ref{prop:pack}.
For reader $i$, the systems outside its decoder are $R^n G P_j$,
$j\ne i$. We first work with comparison states, before any physical
encoding.
\begin{enumerate}
\item Lemma~\ref{lem:fock} shows that matching the fluctuation
states in the constructed Fock space family matches the entire
outside marginals in trace norm.
\item Lemma~\ref{lem:cov} makes both matches with one common
state on $R^n G P_A P_B$ and fixes the count fluctuations of
both candidate outputs.
\item Lemma~\ref{lem:smooth} uses one short list of permutations
and local replacement to produce both product words in trace
norm while preserving the outside matches.
\item Purify that common state once by $C$. For each request
$CP_i$ purifies its outside marginal, so Uhlmann's theorem gives
both decoders. Only $C,P_A,P_B$ are messages. The sender keeps
$G$ and never acts on $R^n$.
\end{enumerate}

\begin{proposition}[Coding from supported packets]\label{prop:pack}
Let $\zeta_i$ on $R\widehat X_i$ have common reference marginal $r$. For each $i$, suppose tracing out $\widehat X_i$ maps Hermitian operators on $H_i=\operatorname{supp}\zeta_i$ onto all Hermitian operators on $R$. Along an unbounded sequence of lengths $b$, suppose packets of log dimensions $O(b)$ satisfy~\eqref{eq:packet-price}. Let $h_i$ be the decoded state on $Y_i^b$. If for each $i$
\[
 \operatorname{supp}h_i\subseteq H_i^{\otimes b},\quad
 \frac1b\sum_{\ell=1}^b(h_i)_\ell\to\zeta_i,\quad
 \frac{S(h_i)}b\to S(\zeta_i),
\]
then $q$ is achievable on the physical source for the full targets $\zeta_i^{\otimes n}$.
\end{proposition}

\begin{IEEEproof}
Trace out $C$ to obtain $w$. For $j\ne i$, retain $GP_j$ with the decoded word to obtain $e_i$. Positivity confines the word in $e_i$ to $H_i^{\otimes b}$. Local decoding leaves $R^bGP_j$ unchanged, and purity gives $S(w)=S(C)$. Lemma~\ref{lem:cov} therefore applies with targets $\zeta_i$. At every sufficiently large $n$ it supplies $w_n,e_{i,n}$ of log dimensions $O(n)$ with outside marginals agreeing to $o(1)$ in trace norm. The limsup entropies per letter of $w_n$ and its private marginals are at most $c$ and $p_i$, respectively. Matching the outside states in trace norm uses Lemma~\ref{lem:fock}.

For the word marginals $h_{i,n}$, Lemma~\ref{lem:cov} also gives $D(h_{i,n}\|\zeta_i^{\otimes n})=o(n)$ and the count limits of Lemma~\ref{lem:smooth} for fixed informationally complete measurements on $H_i$. Average over that lemma's common list of $m_n=2^{o(n)}$ permutations, acting on the references in $w_n$ and on the pairs in $e_{i,n}$. Fix $0<s<1$. At each site independently, replace the reference in $w_n$ by $r$ with probability $1-s$. On $e_{i,n}$ replace the pair by $\zeta_i$ with that probability. These maps agree after tracing out $\widehat X_i^n$, so both outside errors remain $o(1)$. Lemma~\ref{lem:smooth} gives trace convergence of both words to their product targets.

Private marginals are unchanged. The entropy increase of $w_n$ is at most
\[
 \log m_n+n h_2(1-s)+2n(1-s)\log\dim R.
\]
The first two terms bound the entropy of the permutation index and replacement set. By Araki--Lieb, tracing out and refilling each replaced site costs at most $2\log\dim R$.

Purify the modified state $\widetilde w_n$ once with $\dim C=\operatorname{rank}\widetilde w_n$. The ambient dimension $\dim(R^nGP_AP_B)=2^{O(n)}$ bounds this rank. For each $i$, $CP_i$ purifies the corresponding outside marginal. For outside trace error $\delta_i$, Uhlmann's theorem with a padded decoder environment gives a decoder on $CP_i$ producing the modified extension to trace error at most $2\sqrt{\delta_i}$. Tracing down to $R^n$ bounds the reference error by $\delta_i$ plus the smoothed word error, hence by $o(1)$. Lemma~\ref{lem:slow} now gives one physical encoder for both decoders. Only the comparison states undergo permutations and replacements of references. Let $s\rightarrow1$ in rate closure.
\end{IEEEproof}

\emph{Order of limits.} For a fixed erasure probability $t>0$,
fix a supported packet length $b$ while the number of repetitions
in Lemma~\ref{lem:cov} grows. Its diagonal choice then takes
$b\to\infty$. Keep the replacement strength $1-s>0$ fixed
through smoothing and coding. Close the rates as $s\rightarrow1$
before taking $t\rightarrow0$. For fixed $t$ the ideal probability
of at least one blank is $1-(1-t)^n\to1$. This is why the
construction yields an omission theorem even though the target
with erasures is recovered as a whole word.

\subsection{From a Stationary Update to a Code}
Take $q\in\mathcal L$ and fix a trial in~\eqref{eq:test}. Include a minimal purifier of $\nu$ in the common message. Run $V$ for $b$ steps, keeping the discards and final memory in $G$. The selected reader can transform the initial purifier by a channel to realize its own extension $\tau_i$. Since there is no feedback, decoding after the last step gives the same word as interleaving $V$ and $U_i$. By stationarity and subadditivity, the packet messages satisfy
\[
 \begin{aligned}
 S(C_{\rm blk})&\le b(c+\epsilon)+\log\dim M,\\
 S(P_{i,\rm blk})&\le b(p_i+\epsilon).
 \end{aligned}
\]
Every pair has state within $\epsilon$ of $\theta_i$ and support in $L_i$, so the word is supported on $L_i^{\otimes b}$. The future pairs are obtained by a channel on the two returned memories. Thus
\[
 I(Y_{i,\ell}:Y_{i,>\ell})
 \le I(Y_i:M'K'_i)_{\omega_i}\le f(\epsilon),
\]
where $f(\epsilon)\to0$ uniformly in memory size. Indeed, \eqref{eq:test} gives $\|\omega_i-(\omega_i)_{Y_i}\otimes\tau_i\|_1\le2\epsilon$, so conditional entropy continuity~\cite{wintercont} on the fixed letter applies. Summing gives $T_i^{(b)}\le b f(\epsilon)$.

Fix $0<t<1$. On each extended output the reader independently applies
\begin{equation}\label{eq:insert}
 \mathcal B_{i,t}(Z)=(1-t)Z+
 t\operatorname{Tr}(Z)|\perp_i\rangle\langle\perp_i|.
\end{equation}
This channel sends $\theta_i$ to $\zeta_i=\theta_i(t)$ with the identity on $R$. Each pair remains in $L_i=\operatorname{supp}\zeta_i$ and is within $\epsilon$ of $\zeta_i$. Total correlation is the relative entropy to the product of the site marginals, so it cannot increase under these local channels. By continuity the mean site entropy tends to $S(\zeta_i)$ as $\epsilon\rightarrow0$. The word entropy per site differs from this mean by at most $f(\epsilon)$.

For each trial at $\epsilon=1/j$ take $b\ge j(1+\log\dim M)$. This absorbs the initial cost without requiring $b\epsilon\to0$. The message dimension cap and Schmidt restriction of $G$ give log dimensions $O(b)$ on this sequence. The partial trace on $L_i$ is onto, since $H\otimes|\perp_i\rangle\langle\perp_i|$ maps to $H$. For each fixed $t$, Proposition~\ref{prop:pack} gives $q\in\mathcal D_e(t)$ by slow repetition at fixed $s<1$ followed by rate closure as $s\rightarrow1$. Only then will we vary $t$.

Under the support condition of Theorem~\ref{thm:delayed}, instead measure blank versus occupied, keep the occupied output and replace a blank by $a_i$. This channel fixes $\theta_i$ and maps the allowed support into $\operatorname{supp}\theta_i$. The same estimates and the right inverse $H\mapsto H\otimes|a_i\rangle\langle a_i|$ give $q\in\mathcal D$.

\subsection{Returning to Announced Omissions}
Let $q$ belong to every $\mathcal D_e(t)$, $0<t<1$. Choose $t_n\rightarrow0$ by successive thresholds so that the rate excesses and both errors against $\theta_i(t_n)^{\otimes n}$ vanish at all large lengths. Read the blanks and set $k_n=\lceil n\sqrt{t_n}\rceil$. If there are at most $k_n$ blanks, omit additional positions uniformly among the survivors to reach that count. Otherwise return any output with the specified count.

In the ideal word the latter event has probability at most $\sqrt{t_n}$ by Markov's inequality. On success the final set is uniform by symmetry. Given the set, the retained pairs have their joint target and the remaining references factor off in state $r^{\otimes k_n}$. By contractivity the full trace error, including the set and all references, is at most the original error plus $2\sqrt{t_n}$. Tracing out the quantum registers gives the same bound on the $\ell^1$ error of the set probabilities. Substituting the observed probabilities thus at most doubles the bound. Tracing out the omitted references gives~\eqref{eq:omit}. Finally, allowing zero omissions gives $\mathcal D\subseteq\mathcal D_{\rm omit}$, completing the proof of Theorem~\ref{thm:delayed}.

Appendix~\ref{app:repairs} gives sufficient conditions for
repairing missing outputs. Their general availability is open.

\subsection{The Classical Specialization}
Replace the source by i.i.d. draws of a pair of classical letters, the reference by a classical copy of the pair, and every register, operation and readout by a classical one. Under these assumptions the ordinary network, delayed choice, delayed choice with omissions, and the classical version of~\eqref{eq:test} all have exactly the region~\eqref{eq:classical-gw-region}.

For complete words, both decoders can use a copy of the same common string. The probability of either error is at most the sum of their individual error probabilities. Conversely, any pair of simultaneous decoders handles the selected request. With omissions, fill each missing position arbitrarily. The mean symbol error tends to zero, so sitewise Fano and conditional subadditivity still give $H(X_i^n|M_0M_i)=o(n)$. The converse of Theorem~\ref{thm:classical-gw} applies unchanged.

One can also eliminate the classical memories in the test itself. Write $Z=(A,B)$ and run a fixed classical trial for $n$ ticks from each of its starts. The sender stream has the same law for either reader. Its source letters have a common marginal within $\epsilon$ of the true law. Each satisfies
\[
 I(Z_\ell:Z_{>\ell})\le I(Z_\ell:M'_\ell)
       \le f(\epsilon)
\]
for $f(\epsilon)\to0$, by lack of feedback, the near product condition and entropy continuity on $Z_\ell$. Thus the total correlation of $Z^n$ is at most $nf(\epsilon)$. For $W_\ell=(C^n,Z_{<\ell})$ the chain rule gives
\[
 \sum_\ell I(Z_\ell:W_\ell)
 =I(Z^n:C^n)+\sum_\ell H(Z_\ell)-H(Z^n).
\]
Thus
\begin{align*}
 \sum_\ell I(Z_\ell:W_\ell)
   &\le n(c+\epsilon+f(\epsilon)),\\
 \sum_\ell H(X_{i,\ell}|W_\ell)
   &\le H(X_i^n|C^n)\\
   &\le n(p_i+\epsilon)+H(K_i)+n g(\epsilon),
\end{align*}
where $g(\epsilon)\to0$ by Fano. The last inequality charges the initial reader memory once. For an independent uniform time $T$, stationarity gives $I(Z_T:T)=0$. Put $W=(T,W_T)$ and let $n$ tend to infinity at fixed trial. The alphabet reduction in Theorem~\ref{thm:classical-gw} and compactness then allow $\epsilon\rightarrow0$.

In reverse take a reliable deterministic classical code. The sender can run both decoders in advance and append a one-bit failure flag to the common string. Each reader returns an all-blank word on failure. Embed each index alphabet into one type and stagger two independent packets as in Fig.~\ref{fig:dyn-pipeline}. The sender samples the next packet and stores the remaining true suffix of the current one. Each reader keeps the decoded suffix and its fresh indices. Conditional on a phase, replacing the decoded letter and suffix by their true values changes the law by at most twice the block error in $\ell^1$. The true letter is independent of the remaining source and of the fresh packet. Restoring the actual suffix marginal costs at most twice the block error again. Uniform phase gives exact stationarity, and flagging failure gives the exact support condition. The three type entropies approach the code rates from above. Thus the stationary optimization itself reduces to $p(w|a,b)$.

\section{Complete words from one memory update}\label{sec:move}

A finite stationary auxiliary handles announced omissions.
For complete words we give a different characterization.
The generator may move its memory to a new density after
each step. The closer it comes to returning to its old density,
the more accurately it must reproduce the requested letter.
The three rates are still entropies of individual registers.

Compared with Lemma~\ref{lem:slow}, the new content is a
uniform local error test. It lets us pay for a moving memory
once, initialize either reader and control a whole word.
A finite generator would have an invariant density, forcing
exact recovery at that density. We characterize this restriction
below.

\subsection{The Auxiliary}
Fix a nonnegative triple $q=(c,p_A,p_B)$. Put
$r_0=\operatorname{rank}r$ and choose a port dimension
\[
 d=2^{\lceil 3+\max\{c,p_A,p_B,\log|A|,\log|B|\}\rceil}.
\]
Here $|A|,|B|$ are the local source dimensions. The larger
alphabet also accommodates direct transmission in our examples.
Let $M,K_A,K_B$ have finite or countably infinite orthonormal bases.
All densities are trace class. Channels act on trace-class operators
and have normal adjoints. Use the same arrangement as in
Fig.~\ref{fig:paired-diagrams}(e), now without a blank. Choose
isometries
\begin{align*}
 V &: M\longrightarrow R C P_A P_B F M',\\
 U_i &: K_i C P_i\longrightarrow X_i K_i' J_i .
\end{align*}
The primed memories are copies of the entering memories.
Each of $C,P_A,P_B$ has dimension $d$, and $|F|\le r_0^2d^3$.
Let $\mathcal S$ denote the marginal channel from $M$ to $M'$.
Let $\mathcal T_i$ be the joint step on $MK_i$ retaining
$R\widehat X_i M'K_i'$ and tracing out $F,J_i$ and the unused
private share. We identify the decoded space $\widehat X_i$ with $X_i$.

Choose two channels $\Xi_i:M\to MK_i$ with the same reduction
$\Pi=\operatorname{Tr}_{K_i}\Xi_i$. Require
\begin{equation}\label{eq:move-fixed}
 \Pi^2=\Pi,\qquad \mathcal S\Pi=\Pi\mathcal S\Pi.
\end{equation}
Thus the densities $m=\Pi m$ form a nonempty convex set, and
$\mathcal S m$ belongs to it whenever $m$ does.
The two $\Xi_i(m)$ are extensions of the same incoming density.
Only one must be supplied on a given request.

For every allowed $m$ write $\sigma=VmV^\dagger$. Require
\begin{equation}\label{eq:move-laws}
 \sigma_{RM'}=r\otimes\mathcal S m,\qquad
 \sigma_D=w_D,\quad D\in\{C,P_A,P_B\},
\end{equation}
where each $w_D$ is independent of $m$. Write
$d_{\rm B}(m,m')=(2-2\|\sqrt{m}\sqrt{m'}\|_1)^{1/2}$ for Bures distance.
For both readers require
\begin{equation}\label{eq:move-relative}
 \|\mathcal T_i\Xi_i(m)-\theta_i\otimes\Xi_i(\mathcal S m)\|_1
 \le \epsilon\, d_{\rm B}(m,\mathcal S m).
\end{equation}
Here $R$ is an output of a mathematical preparation. The physical
encoder has no access to the reference.

The requirement on mixtures is important. Even if successive
positions are perfectly distinguishable, a distribution spread
over many such positions can move very little in one step.
Equation~\eqref{eq:move-relative} then demands a correspondingly
accurate reading. At a fixed point it demands zero error.

\begin{theorem}[Complete delayed choice]\label{thm:move}
A triple belongs to $\mathcal D$ if and only if for every
$0<\epsilon<1$ there is a single choice
$\Lambda_{\rm w}=(V,U_A,U_B,\Xi_A,\Xi_B)$ satisfying
\eqref{eq:move-fixed}--\eqref{eq:move-relative} and
\begin{equation}\label{eq:move-rates}
 c+\epsilon\ge S(w_C),\qquad
 p_i+\epsilon\ge S(w_{P_i})\quad(i=A,B).
\end{equation}
\end{theorem}

The same $V$ and the same three port states serve both requests.
The test uses one source letter. A single isometry on a countable
basis can nevertheless specify different codes on arbitrarily
large subspaces. Theorem~\ref{thm:move} gives no finite search
bound. Proposition~\ref{prop:finite-record} shows that restricting
$M$ to finite dimension in this theorem changes the region even
after taking closure over all such dimensions.

\subsection{From the Auxiliary to an Encoder}
\begin{IEEEproof}[Proof of sufficiency]
For a packet of length $b$ we want the displacement in
\eqref{eq:move-relative} to be small on each of $b$ successive
steps. We can choose the entering density. For any $m_0=\Pi m_0$
and integer $s\ge1$, form
\begin{equation}\label{eq:move-sine}
 m_*=\sum_{j=0}^{s-1}a_j\mathcal S^jm_0,\qquad
 a_j=\frac{2}{s+1}\sin^2\frac{(j+1)\pi}{s+1}.
\end{equation}
The vector $(\sqrt{a_j})$, extended by zeros, has inner product
$\cos(\pi/(s+1))$ with its shift, by the sine addition formula.
Preparing $\mathcal S^jm_0$ conditional on $j$ and using
contractivity of Bures distance~\cite{uhlmann} gives
\[
 d_{\rm B}(\mathcal S^\ell m_*,\mathcal S^{\ell+1}m_*)
 \le d_{\rm B}(m_*,\mathcal S m_*)\le\frac{\pi}{s+1}.
\]
All these densities are allowed by~\eqref{eq:move-fixed}.
Compare the first $\ell$ outputs and the memory to
$\theta_i^{\otimes\ell}\otimes\Xi_i(\mathcal S^\ell m_*)$.
A physical update contracts the previous trace error. On the
comparison state it adds at most $\pi\epsilon/(s+1)$ by
\eqref{eq:move-relative}. Starting at $\Xi_i(m_*)$ therefore
costs at most $\pi b\epsilon/(s+1)$ in whole-word error.

\emph{Paying for the start.}
Prepare a purification of $m_*$ and include its purifying
register in common. Either reader can create its own extension
by a channel on this register, by uniqueness of purification.
This follows also for infinite rank by matching the Schmidt
vectors on the purifying spaces. The reader can wait until
the end since later generator operations act on other systems.
The sender runs only the $b$ desired steps. By~\eqref{eq:move-laws}
the reference word has density $r^{\otimes b}$ exactly, inductively
keeping the preceding references and the current memory.

The purifying register may have infinite entropy. Fix $0<z<1$.
Let the leading $h$ eigenvectors of $m_0$ capture mass at least
$1-z$. The channel $\mathcal S$ has at most $L=r_0^3d^6$ Kraus
operators, by resolving $RCP_AP_BF$ in a basis. Propagating
the spectral head through $j$ steps gives a positive operator
of rank at most $hL^j$ dominated by $\mathcal S^j m_0$.
Hence $m_*$ has mass at least $1-z$ in a space of dimension
at most $hsL^s$. Its purifying register has the same nonzero
spectrum. Compress that register to a spectral head and a
failure flag. Inversion with a default on failure adds at most
$2\sqrt z+z$ to the trace error by gentleness~\cite{gentle}.
This operation leaves the unconditioned reference unchanged.
Its common log width is at most
\begin{equation}\label{eq:move-start}
 \log h+\log s+s\log L+2 .
\end{equation}

The two competing costs are now explicit. For fixed
$\epsilon,z$, an initial subspace of dimension $h$ as above
and a packet of length $b$, we have
\begin{align*}
 \text{word error}&\le\pi b\epsilon/(s+1)+2\sqrt z+z,\\
 \text{initial qubits per letter}
 &\le\frac{s\log L+\log(hs)+2}{b}.
\end{align*}
Take $s=\lceil b\sqrt{\epsilon}\rceil$, $z=\epsilon^2$, and
choose the trial and $h$ independently of $b$. The extra common
price per letter is at most $\sqrt\epsilon\log L+o_b(1)$ and
both errors are $O(\sqrt\epsilon)$. By subadditivity each
bank before adding the initial register has entropy at most
$bS(w_D)$.

The reference and the transmitted systems are now finite.
Their joint density has a finite purification with log dimension
$O(b)$ once $b$ absorbs the fixed $\log h$. Matching Schmidt
vectors realizes the preparation on the physical shares. The
induced reader channels between finite input and output spaces
have finite dilations as well. Decrease $\epsilon$ in stages,
taking each threshold large enough for the preceding estimates
to hold at all larger lengths. Lemma~\ref{lem:slow} converts
these packet entropies to simultaneous link widths.
\end{IEEEproof}

\subsection{From Codes to One Update}

A single clock position is orthogonal to its successor. A mixture
of many positions can be nearly unchanged by a shift. The following
estimate controls the weight of the positions where an error enters
for \emph{every} mixture.

\begin{lemma}[Mass at packet boundaries]\label{lem:sparse}
Let $J$ be a set of nonnegative integers such that successive
values of $h+1$, $h\in J$, increase by a factor at least
$1+\beta$, $0<\beta<1$. For any probability law $p$ on the
nonnegative integers, with $p_{-1}=0$,
\[
 \sum_{h\in J}p_h\le K_\beta a_* ,\qquad
 a_*^2=\sum_{h\ge0}(\sqrt{p_h}-\sqrt{p_{h-1}})^2 ,
\]
where $K_\beta$ depends only on $\beta$.
\end{lemma}
\begin{IEEEproof}
We have $0<a_*\le\sqrt2$.

When $h+1\le 1/a_*$, telescoping and Cauchy--Schwarz give
$p_h\le(h+1)a_*^2$. Summing geometrically gives $O_\beta(a_*)$.

For the other positions take intervals of length
$l=\max\{1,\lfloor\beta/(4a_*)\rfloor\}$ ending at $h\in J$.
They lie in the half-line and are disjoint by the spacing.
For $k$ in such an interval $I$, telescoping within it gives
\[
 p_h\le 2p_k+2l\sum_{j\in I}(\sqrt{p_j}-\sqrt{p_{j-1}})^2 .
\]
Averaging over $k$ and summing over the intervals gives
$2/l+2l a_*^2=O_\beta(a_*)$.
\end{IEEEproof}

\begin{IEEEproof}[Proof of necessity]
Fix $q\in\mathcal D$ and $\epsilon>0$. Choose positive rational
laws $w_D$ on $d$ symbols with entropies strictly between $q_D$
and $q_D+\epsilon$, writing $q_C=c$ and $q_{P_i}=p_i$.
Choose $0<\beta<1/8$ and literal rates $u_D>q_D$ so that
$(1+3\beta)u_D<S(w_D)$ on each link. For any prescribed
$\delta>0$, at every sufficiently large length we have a physical
code at these rates with both errors at most $\delta$.

\emph{Making the slot states constant.}
Choose a large group length $a$ for which all $aw_D$ are integral.
In the type class with counts $aw_D$, take one normalized sum
per orbit under cyclic shift. These vectors are orthonormal.
Their span has log dimension at least
$aS(w_D)-O_d(\log a)$ by the type bound and the orbit size.
Every state on this span has marginal $w_D$ at every slot.
Cyclic symmetry and fixed counts give the diagonal, and fixed
counts exclude off-diagonal entries of any single slot.
Embed each bank isometrically into its complete groups.
Append independent states $w_D$ on leftover slots, including
their purifiers in the environment below. A period of $m$ steps
can thus carry a packet of length $m'\le (1+3\beta)m$ for
large $a$ and then large $m$.

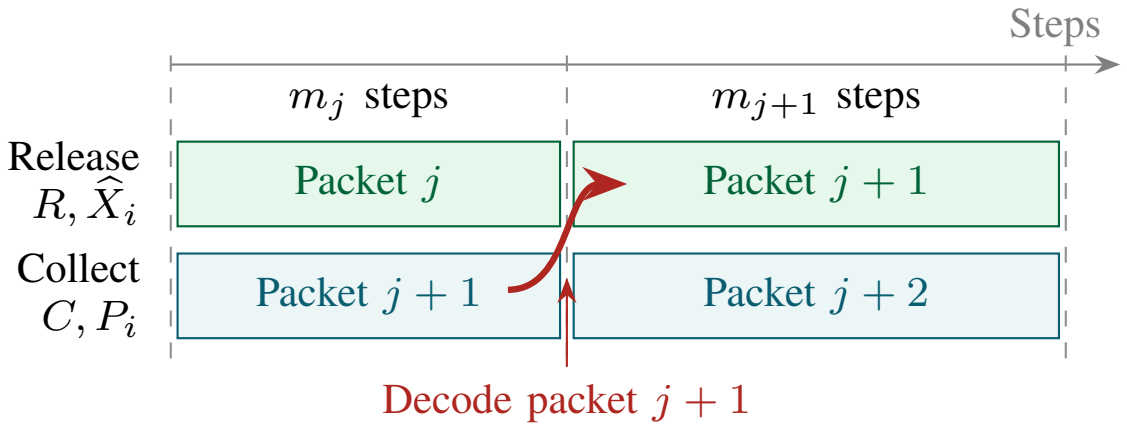
\begin{figure}[t]
\centering
\begin{tikzpicture}[x=1cm,y=1cm,>=Stealth,font=\footnotesize]
\draw[black!50,->] (0,1.83)--(6.28,1.83) node[above left] {Steps};
\foreach \x in {0,2.62,5.92}
 \draw[black!44,dashed] (\x,1.89)--(\x,-.18);
\foreach \l/\r/\j/\k/\n in {0/2.62/j/{j+1}/{m_j},2.62/5.92/{j+1}/{j+2}/{m_{j+1}}}{
 \node at ({(\l+\r)/2},1.58) {$\n$ steps};
 \filldraw[fill=auxwash,draw=choiceink] (\l+.045,.76) rectangle (\r-.045,1.32);
 \node[choiceink] at ({(\l+\r)/2},1.04) {Packet $\j$};
 \filldraw[fill=commonwash,draw=commonink] (\l+.045,.02) rectangle (\r-.045,.58);
 \node[commonink] at ({(\l+\r)/2},.30) {Packet $\k$};}
\node[anchor=east,align=right] at (-.08,1.04) {Release\\$R,\widehat X_i$};
\node[anchor=east,align=right] at (-.08,.30) {Collect\\$C,P_i$};
\draw[rateink,very thick,->] (2.23,.34) to[out=0,in=180] (3.02,1.04);
\node[rateink,below] at (2.62,-.16) {Decode packet $j+1$};
\draw[rateink,->] (2.62,-.17)--(2.62,.42);
\end{tikzpicture}
\caption{The auxiliary in the converse for complete words. Each step
releases one ready pair and delivers one slot of the next packet to
the selected reader. The arrow marks the only step of the first
period where a new decoding error can enter. Successive periods grow.
The reference is an output of the mathematical construction. It stays
outside the physical network.}
\label{fig:move-clock}
\end{figure}

\emph{Sending one packet while releasing another.}
Figure~\ref{fig:move-clock} shows the two overlapping operations.
Partition the nonnegative positions into successive periods
of lengths $m_0,m_1,\ldots$, with $m_{j+1}=\lceil(1+2\beta)m_j\rceil$.
Choose $m_0$ large so that all ratios lie between $1+\beta$ and
$1+3\beta$ and the preceding bounds apply. Each party's memory
is a direct sum of finite spaces indexed by position. During
a period of length $m$ the generator releases the $m$ ready
references, one per step. At the first step it independently
prepares the next packet, of length $m'$, with its three banks
embedded in $m$ slots each. It retains the new references and
the unsent slots. Together the new references and slots have
dimension at most $r_0^{m'}d^{3m}\le(r_0^2d^3)^m$.
A purifying environment therefore fits in $m$ factors of
dimension $r_0^2d^3$. Release one into $F$ per step, leaving
only the new references at the next period start.

Reader $i$ releases a ready letter per step and collects $CP_i$
for the next packet. At the last step it inverts the embeddings
and decodes into its new ready memory, retaining the unused
systems in $J_i$. Each finite-sector map is an isometry by
keeping local work and padding. Different entering positions
have orthogonal successor positions, so their direct sum is
one isometry. The generator needs no extra position record in
$F$. A countable $J_i$ accommodates all reader environments.

At position $h$, let $m_h^{\rm in}$ be the generator's density
on its remaining ready references and active systems for the
next packet. Let $y_{ih}$ consist of the ideal product of the
remaining ready pairs and the actual joint state of the fresh
packet in the two memories. The latter is empty at a period
start. It includes the remaining purification factors, with
earlier outputs and work traced out. The generator marginal
is $m_h^{\rm in}$ for either reader. Define $\Xi_i$ by measuring
the incoming position $h$ and preparing $y_{ih}$. Its marginal
$\Pi$ prepares $m_h^{\rm in}$. Since the generator sends
$m_h^{\rm in}$ to $m_{h+1}^{\rm in}$ on return, the maps
satisfy~\eqref{eq:move-fixed}. Independence of the packets,
the exact product reference in each packet and the type
embeddings give~\eqref{eq:move-laws}.

\emph{Controlling every incoming law.}
At an interior position the state $\mathcal T_i y_{ih}$ is
exactly $\theta_i\otimes y_{i,h+1}$. At a final position the
only discrepancy is the error of the newly decoded word,
at most $\delta$. Let $J$ be the set of final positions.
Every $m=\Pi m$ is a mixture of $m_h^{\rm in}$ with probabilities
$p_h$. Disjoint sectors give, with $p_{-1}=0$,
\[
 a_*^2=d_{\rm B}(m,\mathcal S m)^2
  =\sum_{h\ge0}(\sqrt{p_h}-\sqrt{p_{h-1}})^2 .
\]

Successive $h+1$ in $J$ grow by at least a factor $1+\beta$
by summing the period growth inequalities. Lemma~\ref{lem:sparse}
gives $\sum_{h\in J}p_h\le K_\beta a_*$. By convexity the left side
of~\eqref{eq:move-relative} is at most $\delta K_\beta a_*$.
Choosing $\delta\le\epsilon/K_\beta$ and then the first
period length proves necessity.
\end{IEEEproof}

\subsection{What Finite Generator Memory Enforces}

Call a packet \emph{exact} if the reference and both alternative
decoded words have their target laws exactly. A finite generator
in Theorem~\ref{thm:move} requires exact packets before the
entropy compression of Lemma~\ref{lem:slow}. The ensuing physical
codes may still have nonzero, vanishing error.

\begin{proposition}[Finite generators and exact packets]\label{prop:raw}
Fix $q$ and the port dimension $d$ of Section~\ref{sec:move}.
Theorem~\ref{thm:move} with finite $M$ in each trial holds at $q$
if and only if there are exact packets at lengths $n\to\infty$
such that, for $D=C,P_A,P_B$,
\[
 \limsup \frac{S(D)}n\le q_D,\qquad
 \limsup \frac{\log\operatorname{rank}\rho_D}n\le\log d .
\]
The finite dimension may vary with tolerance.
\end{proposition}
\begin{IEEEproof}
In finite dimension the Ces\`aro averages of the orbit of any
allowed density have a limit point $m$ fixed by both $\Pi$ and
$\mathcal S$. Equation~\eqref{eq:move-relative} forces exact
return of $\Xi_i(m)$ in product with the target. Send a purification
partner of $m$ once in common and run $n$ steps. Subadditivity
bounds each bank entropy by $n(q_D+\epsilon)$ and each log rank
by $n\log d$, with an additional $\log|M|$ on the common link.
All packet channels have finite input and output and hence finite
dilations even if $K_i$ is infinite. First absorb $\log|M|/n$,
then decrease $\epsilon$.

Conversely, append $o(n)$ letters sent unchanged on the private
links to make the three rank bounds literal. This is possible
because $\log d$ exceeds the log dimensions of both private
letters. Denote the new length by $b$ and restrict each bank
to its support. Repeat the packet $k$ times, putting $N=bk$.
For fixed $b$ and small $\delta>0$, a spectral typical subspace
of bank $D$ has dimension at most $2^{N(S(D)/b+\delta)}$
and mass tending to one as $k$ grows. Embed its eigenvectors as
distinct words of a single type on $d$ symbols of entropy
approaching $S(D)/b+2\delta$. There is room by the type bound
for sufficiently small $\delta$, since $\limsup S(D)/b\le
q_D<\log d$. Map every remaining eigenvector injectively to
an unused word, possible by the rank bound. This last step
retains exactness. The position-averaged slot state is diagonal
and has entropy at most $S(D)/b+2\delta+o_k(1)$.

Use a uniform cyclic phase as in Fig.~\ref{fig:dyn-pipeline}.
While releasing a ready packet, send the next one in $N$ slots.
Its purification fits in $(r_0 d^3)^N$ dimensions, so the split
discard meets the bound in Section~\ref{sec:move}. At a period
end invert the embeddings and decode exactly. Averaging over the
phase gives joint starts $\tau_i$ with one sender marginal $m$,
returning exactly in product with $\theta_i$. Set
$\Xi_i(x)=\tau_i\operatorname{Tr}x$. The sole allowed density
is $m$ and the slot states have the averaged entropies above.
Taking $b$ large, $\delta$ small and then $k$ large gives the
test at every tolerance.
\end{IEEEproof}

\section{The price of common access}\label{sec:balances}
Table~\ref{tab:rates-compact} gives the shortest expressions for the regions. Table~\ref{tab:results-guide} separates the entropy of a source letter from the saving certified by an auxiliary. The common term has a different interpretation in each model. In particular the conditional entropy in the serial calculation describes the input to the first receiver. It need not describe the message available to the second.

\begin{table*}[!tp]
\caption{Common prices and private savings. The \base{baseline} gives full credit for the common rate. The \ratechange{correction} adjusts that credit.}
\label{tab:results-guide}
\centering
\begingroup
\small
\newcommand{\lam}[1]{\auxvar{\Lambda_{#1}}}
\setlength{\tabcolsep}{2pt}
\renewcommand{\arraystretch}{1.3}
\begin{tabular*}{\linewidth}{@{\extracolsep{\fill}}lccc@{}}
\toprule
\textbf{Access} & \textbf{Common $c\ge$} & \textbf{Alice $p_A\ge$} & \textbf{Bob $p_B\ge$}\\
\midrule
Classical & $\base{H(\auxvar{W})}\ratechange{{}-H(\auxvar{W}|AB)}$ & $\base{H(A)-g}+\ratechange{I(B:\auxvar{W}|A)}$ & $\base{H(B)-g}+\ratechange{I(A:\auxvar{W}|B)}$\\
Assisted broadcast & $[\base{T}\ratechange{{}-p_A-p_B}]_+$ & $[\base{S(A)-c}+\ratechange{S(A|B)}]_+$ & $[\base{S(B)-c}+\ratechange{S(B|A)}]_+$\\
\midrule
Serial $A\to B$ & $g_{\lam{+}}$ & $\base{S(A)-c}+\ratechange{F_{\lam{+}}}$ & $\base{S(B)-c}+\ratechange{L_{\lam{+}}}$\\
Serial $B\to A$ & $g_{\lam{-}}$ & $\base{S(A)-c}+\ratechange{L_{\lam{-}}}$ & $\base{S(B)-c}+\ratechange{F_{\lam{-}}}$\\
Equal halves & $\tfrac12(c_++c_-)$ & $\base{S(A)-\bar c}+\ratechange{\tfrac12(F_{\lam{+}}+L_{\lam{-}})}$ & $\base{S(B)-\bar c}+\ratechange{\tfrac12(L_{\lam{+}}+F_{\lam{-}})}$\\
Block coin & $\max_o g_{\lam{o}}$ & $\base{S(A)-c}+\ratechange{\max\{F_{\lam{+}},L_{\lam{-}}\}}$ & $\base{S(B)-c}+\ratechange{\max\{L_{\lam{+}},F_{\lam{-}}\}}$\\
\midrule
Delayed, either test & $g_{\auxvar{\Lambda}}$ & $\base{S(A)-g_{\auxvar{\Lambda}}}+\ratechange{D_{A,\auxvar{\Lambda}}}+o(1)$ & $\base{S(B)-g_{\auxvar{\Lambda}}}+\ratechange{D_{B,\auxvar{\Lambda}}}+o(1)$\\
\bottomrule
\end{tabular*}
\par\smallskip
\begin{minipage}{\linewidth}
\textbf{Common price.} Use the optimizations, units and rate closure of Table~\ref{tab:rates-compact}. In the classical row $g=I(AB:\auxvar{W})$. In every unassisted quantum row, let $E$ purify $RC$ in the step being priced. The common share costs
\[
 g_{\auxvar{\Lambda}}=S_{\auxvar{\Lambda}}(C)
 =\base{I_{\auxvar{\Lambda}}(R:C)}\ratechange{{}-S_{\auxvar{\Lambda}}(C|E)}
 =\base{I_{\auxvar{\Lambda}}(R:C)}+\ratechange{S_{\auxvar{\Lambda}}(C|R)} .
\]
\textbf{Serial corrections.} For each order use $X_+=A$, $X_-=B$ and $d_o=c_o-g_{\lam{o}}\ge0$. Take $c_o=c$ except for separate halves, where $\bar c=(c_++c_-)/2$. Let $\widetilde M$ purify the entering generator state. For the first and last receiver, respectively,
\[
 \ratechange{F_{\lam{o}}}=\max\{c_o-S(X_o),\, S_{\lam{o}}(C|X_o)-I_{\lam{o}}(X_o C:K)\},
 \qquad \ratechange{L_{\lam{o}}}=d_o+I_{\lam{o}}(C:P)+I_{\lam{o}}(CP:\widetilde M).
\]
\textbf{Delayed corrections.} Use $\lam{\rm dc}$ for omissions and $\lam{\rm w}$ for complete words. For the latter, evaluate at any allowed entering density $m$. Evaluate all terms in the same trial. The error vanishes uniformly with its tolerance.
\[
 \ratechange{D_{i,\auxvar{\Lambda}}}=I_{\auxvar{\Lambda}}(C:P_i)+I_{\auxvar{\Lambda}}(CP_i:K_i)+\Delta_{i,\auxvar{\Lambda}},
 \qquad
 \ratechange{\Delta_{i,\auxvar{\Lambda}}}=S_{\auxvar{\Lambda}}(CP_i|K_i)-S_{\auxvar{\Lambda}}(\widehat X_i|K'_i).
\]
\end{minipage}
\endgroup
\end{table*}

\subsection{A Common Price on Each Link}
A classical codebook charges $H(W)-H(W|AB)$ because the encoder can choose among many conditional matches. For a transmitted quantum share, Schumacher compression preserves a purification. In each quantum update one may purify $RC$ by a register $E$. Purity gives
\begin{align*}
 I(C:R)&=S(C)+S(R)-S(E),\\
 I(C:E)&=S(C)+S(E)-S(R).
\end{align*}
Their mean is the entropy of the share. This identity refers to the prepared state. It does not presume a joint copy of the original $AB$ and the encoded share. If $C$ purifies $R$, $I(C:R)=2S(C)$. If $C$ is independent of $R$ but entangled with another share, $I(C:R)=0$ while $S(C)>0$. The latter possibility occurs in the optimal serial transmission of a known Bell pair. A mutual information with the reference alone would miss the cost of delivering the correlation between Alice and Bob.

In Fig.~\ref{fig:single-use}, $S(C)=0+1$ in serial access and $S(C)=2+(-1)$ in delayed choice. Both cost one qubit.

\subsection{The Private Prices in Delayed Choice}
Write $\widehat X=\widehat X_i$, $P=P_i$, $K=K_i$ and $J=J_i$.
In the two delayed optimizations define
\begin{equation}\label{eq:delta-balance}
 \Delta_i=S(CP|K)-S(\widehat X|K').
\end{equation}
For finite $D$ we use $S(D|K)=S(D)-I(D:K)$ even for infinite
memory. Here $I(D:K)$ can be defined as the supremum of
$I(D:Q)$ over channels from $K$ to finite systems $Q$. This
agrees with the usual definition in finite dimensions by
data processing and the identity channel.
Both terms in~\eqref{eq:delta-balance} are finite. The chain rule gives
\begin{align}
 S(C)+S(P)
 &= S(\widehat X)+I(C:P)+I(CP:K)\nonumber\\
 &\quad+\Delta_i-I(\widehat X:K').
 \label{eq:delay-balance}
\end{align}
For finite memories and environments, isometry gives
$S(CPK)=S(\widehat X K'J)$ and hence
\begin{equation}\label{eq:drift}
 \Delta_i=S(J|\widehat X K')+S(K')-S(K).
\end{equation}
In the omission test $S(K')=S(K)$, leaving only the unused
output's conditional entropy. For a moving memory the entropy
change must also be counted when using~\eqref{eq:drift}.
Equation~\eqref{eq:delta-balance} avoids any subtraction of
infinite entropies.

In either test the output and returned memory approach a product
with the target letter. Thus $I(\widehat X:K')=o(1)$ and
$S(\widehat X)=S(X_i)+o(1)$ uniformly by continuity on the finite
letter~\cite{wintercont}. For countable $K'$ apply the
finite-dimensional bound after any channel $K'\to Q$ with
finite output. The trace error cannot increase, and the bound
is independent of $|Q|$, so it also holds for the supremum.
This gives the delayed row of Table~\ref{tab:results-guide}.
The private price is $S(P_i)$ because that register is delivered
to the selected reader. A conditional entropy $S(X_i|C)$ would
need a joint state of the output and a common register that the
reader may consume.

\textbf{A negative correction forced by optimality.}
For the source in Proposition~\ref{prop:steep} with $0<\lambda<1/2$, consider the minimum-total point $(s,0,0)$. In every sequence of stationary omission trials approaching this point with vanishing tolerance, $S(C)\to s$ and $S(P_i)\to0$. The private prices vanish by~\eqref{eq:test}. If $S(C)\le s-\delta$ along a subsequence for some $\delta>0$, the construction leading to~\eqref{eq:insert} and the passage to announced omissions would give $(s-\delta,0,0)$, contradicting Proposition~\ref{prop:steep}. That construction only needs a uniform bound on the message dimensions, which the original budgets supply. By~\eqref{eq:delay-balance}, each alternative therefore satisfies
\[
 \ratechange{S(J_i|\widehat X_i K'_i)}\le -(1-s)+o(1).
\]
Equality is possible with no memories. The sender maps $|zz\rangle$ to $|z\rangle_C$ on the source support. The chosen reader applies $|z\rangle_C\mapsto|z\rangle_{\widehat X_i}|z\rangle_{J_i}$. The joint output has entropy $s$, while either factor has entropy one. Tracing out $J_i$ leaves exactly the desired reference and bit. The decoder can use the full coherent register for either request because the other output is never tested in the same run.

There is a corresponding statement about actual block codes. Dilate the selected decoder to an isometry with its entire unused output $J$, including any purification of local randomness. Fill any omissions locally before defining the final word $\widehat X^n$. At the optimal point,
\[
 \frac1n S(J|\widehat X^n)
 =\frac{S(CP_i)-S(\widehat X^n)}{n}\longrightarrow s-1 .
\]
The proof of Proposition~\ref{prop:steep} lower bounds $S(CP_i)$ by $ns-o(n)$, and link widths give the matching upper bound. The retained-word test gives $S(\widehat X^n)=n-o(n)$ by conditioning on the mask and using continuity on the retained letters. For the filled positions choose a fixed pure default. Negative conditional entropy witnesses entanglement between the output and the discarded systems of this dilation. This entanglement is created locally. It carries no preshared resource charge and does not by itself prove that a quantum memory improves the interior of the region.

For a check on the signs, take a trial with room in its message alphabets. The sender can append a Bell pair split between $C$ and $P$. In this reading the decoder can put both halves in $J$. The left side increases by two and $I(C:P)$ increases by two. This reversible change of description is inefficient. Individual correction terms can depend on a choice of representation even when the decoded source is unchanged.

\emph{The sign of the conditional entropy.}
Classically $I(B:W|A)\ge0$ counts common information of no help to Alice. With assistance her individual bound is $[S(A)-c+\ratechange{S(A|B)}]_+$. For a Bell pair $AR$ with $B$ pure, $S(A|B)=1$ and Alice needs two classical bits at $c=0$. For a Bell pair $AB$, $S(A|B)=-1$. Neither reader alone needs information about $R$, yet making the pair still requires $c+p_A+p_B\ge2$.

\subsection{When Does Splitting the Receivers Cost Extra?}
Let $t_*=\min(c+p_A+p_B)$ for a given network. The classical Pangloss plane is $c+p_A+p_B=H(A,B)$. A joint receiver needs $H(A,B)$ bits and separate receivers can meet that total by sending the entire pair in common. To compare quantum tasks we must first specify the communication resource and the reconstruction requirement.

\emph{Assisted broadcast.}
A joint receiver needs $2S(R)$ classical bits. Compression followed by teleportation achieves this price. Recovery requires $I(AB:R)=2S(R)$, and each classical bit can add at most one bit about $R$. For two receivers Theorem~\ref{thm:assisted-broadcast} gives
\[
 t_*=2S(R)+I(A:B).
\]
Substituting $c=t_*-p_A-p_B$ into the two individual cuts gives the whole minimum-total face,
\[
 0\le p_i\le 2S(X_i),\qquad p_A+p_B\le t_*.
\]
Every $c\in[0,t_*]$ occurs since $2S(A)+2S(B)\ge t_*$. If $I(A:B)>0$ this face lies strictly above the joint reconstruction price. On the Bell triangle the two prices are six and four classical bits per copy, respectively.

\emph{Serial access.}
A joint receiver needs $S(R)$ qubits. For $A\to B$, Eq.~\eqref{eq:word} gives $k(c+p_B)\ge S(CP)=kS(B)$ and $k(c+p_A+p_B)\ge S(A^kCP)=kS(R)$. Choosing $C=B^k$ and trivial $P$ attains the larger bound entirely in common. Reversing the order and applying~\eqref{eq:half-order-region} and~\eqref{eq:one-coin} gives
\begin{align*}
 t_+&=\max\{S(R),S(B)\}, & t_-&=\max\{S(R),S(A)\},\\
 t_{\rm halves}&=(t_++t_-)/2, & t_{\rm coin}&=\max\{t_+,t_-\}.
\end{align*}
For the coin the all-common codes attain the larger price with the same installed widths in both orders.

\emph{Delayed choice.}
For either criterion, pooling all three messages in common shows that $t_*$ equals the least common-only rate. The selected reader discards the unused private register. If $AB$ is uniform on the symmetric subspace of two qubits, swapping $A$ and $B$ fixes every purification. Thus $\psi_{RA}=\psi_{RB}$ after relabeling, so sending $A$ serves either request and $t_*\le1<\log_2 3=S(R)$.

\section{Rate regions for structured sources}\label{sec:examples}
We now compare the networks on sources whose correlations can be separated into a common label and pairwise entanglement. The examples also distinguish a fixed order, independent coding in opposite orders, and a single random choice of order for the whole block.

\subsection{Separating the Three Kinds of Pairs}\label{sec:pairs}
Consider a coherent label $Z$ and, conditional on it, one pure state for each pair of parties,
\begin{equation*}
 \sum_z\sqrt{p_z}\,|z,z,z\rangle_{A_0 B_0 R_0}
 |\alpha_z\rangle_{A_1R_1}|\beta_z\rangle_{B_1R_2}
 |\gamma_z\rangle_{A_2B_2}.
\end{equation*}
Let $g=H(Z)$ and let $a,b,e$ be the respective mean entanglement entropies of $\alpha_z,\beta_z,\gamma_z$. Thus $S(A)=g+a+e$, $S(B)=g+b+e$, and $S(R)=g+a+b$. The family includes all pure tripartite qubit stabilizer states up to local changes of basis and local pure factors, by the decomposition into Greenberger--Horne--Zeilinger (GHZ) states and Bell pairs~\cite{bfg}.

\begin{proposition}\label{prop:pairs}
For this family the following inequalities and nonnegativity give the exact regions. Both tasks require
\[
 c+p_A+p_B\ge g+a+b .
\]
The remaining two inequalities are
\begin{center}
\begin{tabular}{@{}lcc@{}}
\toprule
 & $c+p_A\ge$ & $c+p_B\ge$\\
\midrule
Delayed choice & $g+a$ & $g+b$\\
Serial $A\to B$ & $g+a+\ratechange{[e-c]_+}$ & $g+b+\ratechange{e}$\\
\bottomrule
\end{tabular}
\end{center}
The delayed region is unchanged by announced omissions. The reverse serial order exchanges the names. The separate halves follow by~\eqref{eq:half-order-region}.
\end{proposition}

\begin{IEEEproof}
In delayed choice the unused copy of $Z$ removes coherence between sectors in each target. Measure $Z$ at the sender. The selected reader can locally supply its marginal of $\gamma_z$. Compress the label at rate $g$ and the remaining two quantum words by conditional Schumacher coding at rates $a,b$. Put $\min(c,g)$ label bits in common. Duplicate any remaining label bits on the private links. When $c>g$, put $[a-p_A]_+$ and $[b-p_B]_+$ of the respective quantum descriptions in common. The inequalities guarantee the fit.

For necessity, measure the reference label and measure $R_1,R_2$ in the corresponding Schmidt bases, giving $X,Y$ independent given $Z$, of conditional entropies $a,b$. These are tests on the reference only. Alice can recover $Z^n X^n$ and Bob $Z^n Y^n$ with vanishing mean symbol error even with omissions. Sitewise Fano and the Holevo bound give the individual cuts. With $M=C P_A P_B$, the chain rule and conditional independence give
\begin{align*}
 I(Z^n X^n Y^n:M)
 &\ge I(Z^n X^n:M)+ I(Y^n:M|Z^n)\\
 &\ge n(g+a+b)-o(n).
\end{align*}
The left side is at most $\log|M|$. The two bounds on the right may use different decoders.

For serial access take a split in Theorem~\ref{thm:word}. The cuts $c+p_B\ge S(B)$ and $c+p_A+p_B\ge S(R)$ follow from subadditivity on $CP$ and $A^k CP$, respectively. Also
\begin{align*}
 S(A^k C)&\ge k(g+a+e)-S(C),\\
 S(A^k C)&=S(R^k P)\ge k(g+a).
\end{align*}
Indeed $R_0^k$ is classical in $R^k P$ after tracing Alice's label. In each sector $R_1^k$ factors from $R_2^k P$ and contributes $ka$ on average. This proves all the necessary inequalities.

For achievability, allocate the forwarded width first to pairs made at Alice, then to the label, then to Bob's reference partners. Set $x=\min(c,e)$ and $y=\min(c-x,g)$. The rate forwarded for the reference partners is
\[
 z'=[g+b+e-x-y-p_B]_+ .
\]
Here $z'\le b$ and $x+y+z'\le c$. Alice prepares a fraction of the $\gamma$ pairs of entropy rate $x$ and forwards the second halves. She coherently copies $y$ of the label rate to Bob and passes on $z'$ of the $\beta$ rate. Thus the required rates into Alice and on Bob's private link are respectively
\[
 g+a+e-x+z',\qquad g-y+b-z'+e-x .
\]
The latter fits by definition. If $z'=0$ the former fits by Alice's cut. If $z'>0$ then $x=e$, $y=g$ and $z'=b-p_B$, so the sum cut suffices.

To implement these allocations without measuring the label, first choose fixed fractions of the positions for each of the three splits. Take a zero fraction when the corresponding entropy is zero. Within each group the label controls reversible sorting and compression in the conditional Schmidt bases. The usual typical strings for the label and for the pair indices given the label fit in fixed registers of the indicated rates with arbitrarily small slack. Their joint squared amplitude tends to one by the finite-alphabet law of large numbers. On this subspace the sender encodes the two label copies reversibly as Alice's full label and Bob's complementary substring of the compressed label. Alice supplies the remaining substring. Conditional on her full label she can prepare the designated $\gamma$ pairs from scratch because the sender, which holds both halves, can unprepare those same known pure factors coherently. For these factors one may use the normalized conditional typical projection at Alice. Its mean fidelity tends to one. Each reader inverts its conditional sorting after obtaining the label. All temporary controls can be uncomputed from the retained labels. Equivalently, compare with the normalized projection onto the joint typical strings, taking separate conditional typical sets for each group and pair type. Conditional on the label, these projections preserve factorization. The code is exact on this normalized projected state because the sender can coherently unprepare the projected $\gamma$ factors and Alice can recreate them. Extend each operation off its good subspace by a default with local work. Gentle projection and contractivity give vanishing error on the original coherent source, including $R^n$.
\end{IEEEproof}

The label contributes $g$ to both sets of cuts. The difference is the pair $\gamma_z$. If Alice makes it, Bob still needs his half. Each qubit of forwarded width used this way removes one qubit from the amount that must reach Alice herself.

\subsection{Same Entropies, Different Communication Costs}\label{sec:matched}
\begin{figure*}[!tp]
\centering
\centering
\begingroup
\definecolor{serialblue}{HTML}{194F89}
\definecolor{halfink}{HTML}{B54522}
\definecolor{delayink}{HTML}{006D61}
\definecolor{linkgray}{HTML}{465569}
\begin{tikzpicture}[x=1cm,y=1cm,>=Stealth,font=\footnotesize,
 labeltext/.style={anchor=west,inner sep=0pt},
 party/.style={circle,fill=white,draw=linkgray,line width=.6pt,inner sep=0pt,minimum size=14pt}]
\node[labeltext] at (0,5.57) {\textbf{(a) Who shares each qubit?}};
\node[labeltext] at (4.7,5.57) {\textbf{(b) Least equal private rate $p$ (qubits per copy)}};
\node[labeltext] at (12.46,5.57) {\textbf{(c) Exact boundaries}};
\draw[black!18] (4.12,.03)--(4.12,5.28);
\foreach \x in {.92,2.84}{
 \draw[serialblue,thick] (\x,4.2)--(\x,4.97) (\x,4.2)--({\x-.64},3.73) (\x,4.2)--({\x+.64},3.73);
 \fill[serialblue] (\x,4.2) circle[radius=2.35pt];
 \node[party] at (\x,4.97) {$R$};
 \node[party] at ({\x-.64},3.73) {$A$};
 \node[party] at ({\x+.64},3.73) {$B$};
}
\node at (1.88,3.12) {Two GHZ triples};
\draw[delayink,line width=1.3pt] (.74,.79)--(1.88,2.44)--(3.02,.79)--cycle;
\node[party] at (.74,.79) {$A$};
\node[party] at (3.02,.79) {$B$};
\node[party] at (1.88,2.44) {$R$};
\node[delayink,fill=white,inner sep=1pt] at (1.31,1.62) {$\Phi$};
\node[delayink,fill=white,inner sep=1pt] at (2.45,1.62) {$\Phi$};
\node[delayink,fill=white,inner sep=1pt] at (1.88,.79) {$\Phi$};
\node at (1.88,.15) {Three Bell pairs};
\begin{scope}[shift={(5.13,.84)},x=3.22cm,y=2.09cm]
 \fill[serialblue!6] (0,2)--(2,0)--(2,2)--cycle;
 \fill[halfink!8] (0,2)--(1,.5)--(2,0)--cycle;
 \fill[delayink!11] (0,1)--(0,2)--(1,.5)--cycle;
 \foreach \x/\v in {0/0,.5/{0.5},1/1,1.5/{1.5},2/2}{
   \draw[black!13] (\x,0)--(\x,2) (0,\x)--(2,\x);
   \node[below] at (\x,-.015) {$\v$};
   \node[left] at (-.01,\x) {$\v$};
 }
 \draw[->,linkgray] (0,0)--(2.13,0);
 \draw[->,linkgray] (0,0)--(0,2.13);
 \draw[serialblue,line width=1.25pt] (0,2)--(2,0);
 \draw[halfink,line width=2.2pt] (0,2)--(1,.5)--(2,0);
 \draw[white,line width=1.5pt,dash pattern=on 4.2pt off 3pt] (2,0)--(1,.5);
 \draw[delayink,line width=1.25pt,dash pattern=on 4.2pt off 3pt] (2,0)--(0,1);
 \draw[<->,linkgray,line width=.85pt] (1,.55)--(1,.95);
 \fill[serialblue] (1,1) circle[radius=2.4pt];
 \fill[delayink] (1,.5) circle[radius=2.6pt];
 \node[anchor=east,fill=white,inner sep=1.15pt] at (.962,.893) {$0.5$};
 \node[align=center,serialblue] at (1.42,1.62) {All three boundaries\\permit these rates};
 \node[align=center,linkgray] at (.55,.32) {Infeasible for all\\three curves};
 \node at (1,-.35) {Common width $c$ (qubits per copy)};
\end{scope}
\draw[serialblue,line width=1.25pt] (12.48,4.98)--(13.15,4.98);
\node[labeltext,serialblue] at (13.32,4.98) {\textbf{Both sources}};
\node[labeltext] at (12.48,4.50) {Fixed order or fixed-link coin};
\node[labeltext] at (12.48,4.12) {and every GHZ curve};
\node[labeltext] at (12.48,3.66) {$p=2-c$};
\draw[halfink,line width=2.15pt] (12.48,3.03)--(13.15,3.03);
\node[labeltext,halfink] at (13.32,3.03) {\textbf{Bell triangle}};
\node[labeltext] at (12.48,2.58) {Serial, half in each order};
\node[labeltext] at (12.48,2.12) {$p=1-c/2+[1-c]_+$};
\draw[delayink,line width=1.25pt,dash pattern=on 4.2pt off 3pt] (12.48,1.46)--(13.15,1.46);
\node[labeltext,delayink] at (13.32,1.46) {\textbf{Bell triangle}};
\node[labeltext] at (12.48,1.01) {Delayed choice};
\node[labeltext] at (12.48,.55) {$p=1-c/2$};
\end{tikzpicture}
\endgroup
\par\vspace{.5em}
\caption{How much private capacity must we install on each link? For $0\le c\le2$, the region for each curve lies on or above it. Lower is better. All minima vanish for $c\ge2$. The two lower curves coincide from $c=1$ onward. Each dot joining three legs in (a) denotes one GHZ state. Each edge marked $\Phi$ denotes a Bell pair. Serial halves use separate codes. The delayed boundaries hold for complete words as well as for announced omissions.}
\label{fig:matched}
\end{figure*}
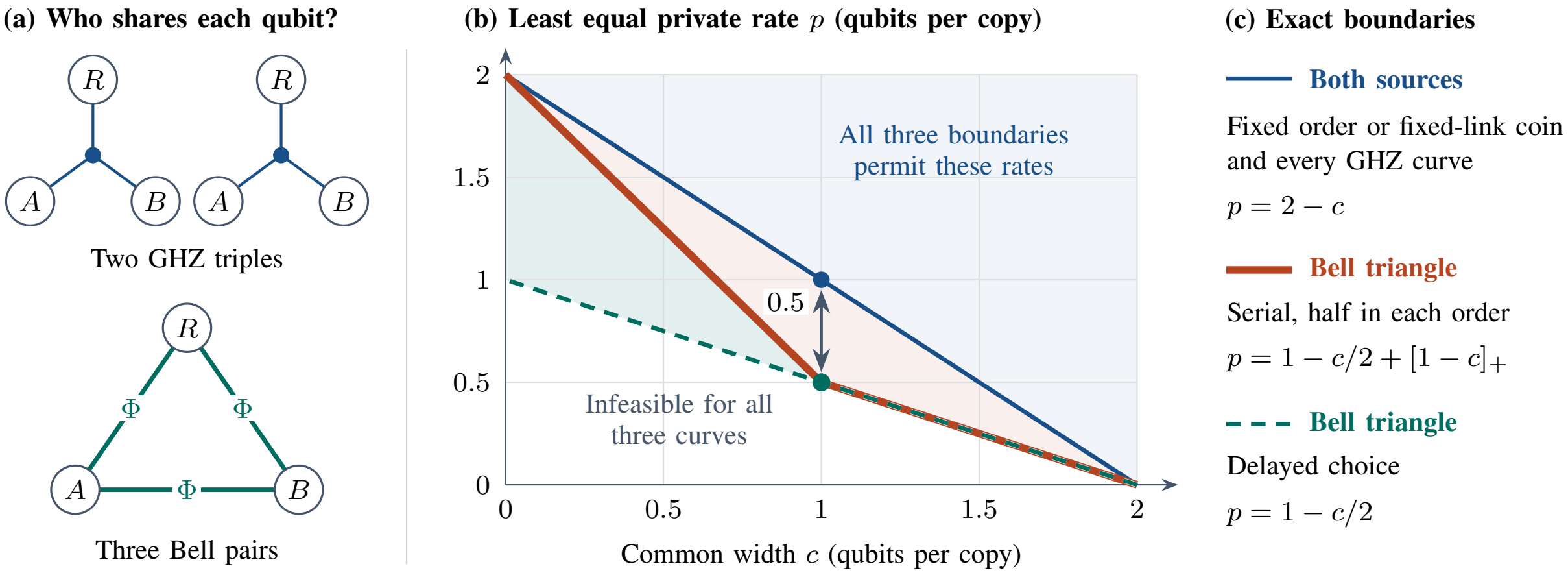

Two sources can agree on the entropy of every subset of $A,B,R$ and still require different private rates. Give each party two qubits. In one source the three parties share two GHZ states. In the other, each pair of parties shares a Bell state. Both sources are pure and have $S(A)=S(B)=S(R)=2$. Fig.~\ref{fig:matched} asks how small we can make \emph{both} private links at a prescribed common width.

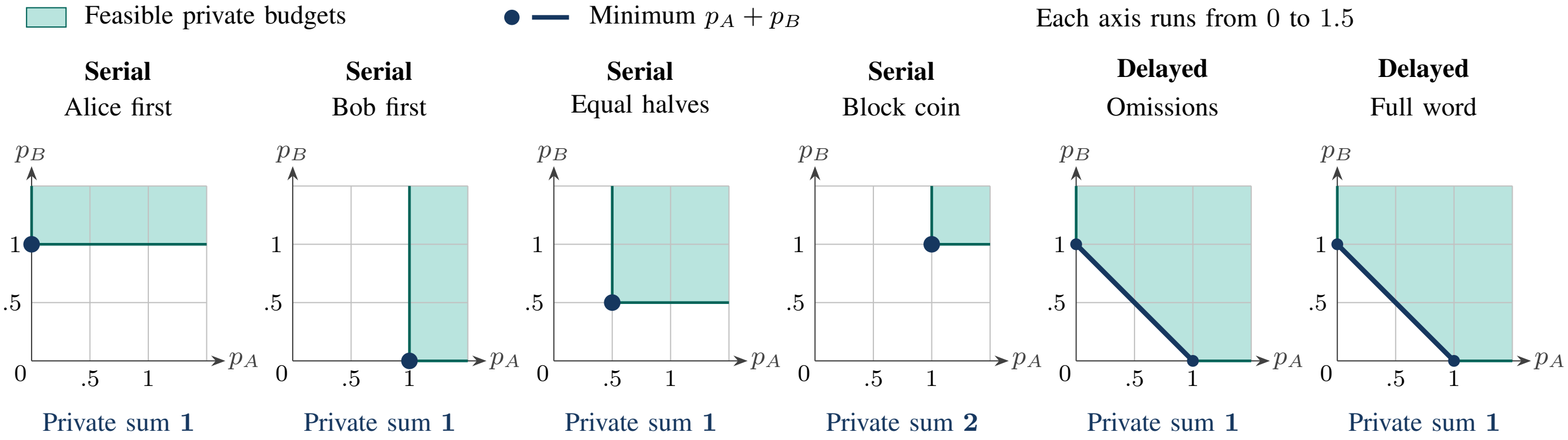
\begin{figure*}[!tp]
\centering

\centering

\begin{minipage}[c]{.20\textwidth}\centering
\begin{tikzpicture}[x=1cm,y=1cm,font=\small]
\draw[commonink,line width=1.2pt] (0,0)--(2.55,0)--(1.275,1.68)--cycle;
\foreach \x/\y/\party in {0/0/A,2.55/0/B,1.275/1.68/R}
 \node[circle,fill=white,draw=commonink,inner sep=3pt] at (\x,\y) {$\party$};
\foreach \x/\y in {.6375/.84,1.9125/.84,1.275/0}
 \node[fill=white,inner sep=1pt] at (\x,\y) {$\Phi$};
\end{tikzpicture}
\end{minipage}\hfill
\begin{minipage}[c]{.77\textwidth}\raggedright
\textbf{Same source and link budget in every panel.}
Each edge is an independent Bell pair. The sender holds $AB$ and cannot touch $R$.
Fix $c=1$ qubit per copy. Serial access charges the wider of the two common hops.
Delayed choice routes the common register once.\par\smallskip
Read Alice's private budget $p_A$ horizontally and Bob's $p_B$ vertically, in qubits per copy. Moving down or left saves capacity. Each shaded region continues up and to the right.
\end{minipage}\par\vspace{.75em}
\begingroup
\definecolor{okfill}{HTML}{B9E4DE}
\definecolor{okedge}{HTML}{006358}
\definecolor{best}{HTML}{16375F}
\resizebox{\textwidth}{!}{%
\begin{tikzpicture}[x=1cm,y=1cm,>=Stealth,font=\small]
\filldraw[draw=okedge,fill=okfill] (.25,3.98) rectangle (.72,4.21);
\node[anchor=west] at (.82,4.095) {Feasible private budgets};
\fill[best] (6.03,4.095) circle[radius=2.6pt];
\draw[best,line width=1.55pt] (6.27,4.095)--(6.71,4.095);
\node[anchor=west] at (6.83,4.095) {Minimum $p_A+p_B$};
\node[anchor=west] at (12.15,4.095) {Each axis runs from $0$ to $1.5$};
\foreach \idx/\topline/\secondline/\ax/\by/\cost in
 {0/Serial/Alice first/0/1/1,1/Serial/Bob first/1/0/1,2/Serial/Equal halves/.5/.5/1,3/Serial/Block coin/1/1/2,4/Delayed/Omissions/0/0/1,5/Delayed/Full word/0/0/1}{
\begin{scope}[shift={({3.11*\idx+.31},0)}]
\node[font=\small\bfseries] at (1.03,3.46) {\topline};
\node at (1.03,3.03) {\secondline};
\begin{scope}[x=1.39cm,y=1.39cm]
\ifnum\idx<4
  \fill[okfill] (\ax,\by) rectangle (1.5,1.5);
\else
  \fill[okfill] (0,1)--(1,0)--(1.5,0)--(1.5,1.5)--(0,1.5)--cycle;
\fi
\foreach \tick in {.5,1,1.5}{
 \draw[black!24,thin] (0,\tick)--(1.5,\tick) (\tick,0)--(\tick,1.5);
}
\draw[black!75,->] (0,0)--(1.66,0) node[right,inner sep=1pt] {$p_A$};
\draw[black!75,->] (0,0)--(0,1.67) node[above,inner sep=1pt] {$p_B$};
\node[below left,inner sep=1.4pt,font=\footnotesize] at (0,0) {$0$};
\foreach \t/\tname in {.5/{.5},1/1}{
 \node[below,inner sep=3.2pt,font=\footnotesize] at (\t,0) {$\tname$};
 \node[left,inner sep=3.2pt,font=\footnotesize] at (0,\t) {$\tname$};
}
\ifnum\idx<4
  \draw[okedge,line width=.9pt] (\ax,1.5)--(\ax,\by)--(1.5,\by);
  \fill[best] (\ax,\by) circle[radius=2.8pt];
\else
  \draw[okedge,line width=.9pt] (0,1.5)--(0,1) (1,0)--(1.5,0);
  \draw[best,line width=1.65pt] (0,1)--(1,0);
  \foreach \a in {0,1} \fill[best] (\a,{1-\a}) circle[radius=2pt];
\fi
\end{scope}
\node[text=best] at (1.04,-.73) {Private sum $\mathbf{\cost}$};
\end{scope}}
\end{tikzpicture}}
\endgroup
\caption{Exact slices of the Bell-triangle regions at $c=1$. The first three serial schedules preserve the entire state for the same minimum private sum as either delayed task. Delayed choice allows any split of that sum between the two links. The block coin requires each fixed link to be wide enough for whichever order is drawn. Section~\ref{sec:matched} gives the codes and converses.}
\label{fig:private-slice}
\end{figure*}

For the triangle in~\eqref{eq:tri}, the construction in Fig.~\ref{fig:single-use} uses one private qubit. Fig.~\ref{fig:private-slice} shows how the choice of access rule constrains the allocation of that qubit.

\textbf{Why the serial curves are tight.}
For either source, $S(B)=2$ and Theorem~\ref{thm:word} give $p_B\ge [2-c]_+$ when Alice is first. Also $S(A^k C)\ge 2k-S(C)$ gives $p_A\ge 2[1-c]_+$. For the triangle, sending both shares privately gives $(0,2,2)$. With two common qubits the sender sends $A_1B_1$, and Alice forwards $B_1$ and the locally prepared $B_0$. These two points and the code above attain both bounds by time sharing. With separate halves one averages the two private costs. Unequal common allocations cannot improve their mean because the sum of the two bounds is convex in $c$. Equal allocations attain the mean on \emph{each} link. In Fig.~\ref{fig:private-slice}, use the full budget and put $c_\pm=1\pm d$. The two bounds give $p_A,p_B\ge(1+|d|)/2$ on separate halves. One coin for the whole block with fixed link limits instead gives the fixed-order curve by~\eqref{eq:one-coin}.

\textbf{Why one request can be cheaper.}
In delayed choice either reader can generate its half of the $A_0B_0$ pair as a maximally mixed qubit. Only the two partners of the reference need to be routed. The full triangle region, for nonnegative rates, is
\[
 c+p_A\ge 1,\qquad c+p_B\ge 1,\qquad c+p_A+p_B\ge 2 .
\]
Store the fraction $[1-p_i]_+$ of partner $i$ in common and the rest privately. The inequalities say these two fractions fit. At $c=1$ the sender can store half of each word in common. This single preparation works for either request. To see necessity let $M=C P_A P_B$. The $2n$ reference qubits $R_{i,j}$ are independent. Recovering their Bell partners requires
\[
  2\log |M|\ge I(R^n:M)
  \ge\sum_{i,j} I(R_{i,j}:M)\ge 4n-o(n).
\]
Here $R_{i,j}$ denotes the qubit paired with receiver $i$ at position $j$. The last inequality uses the appropriate decoder separately for each summand. Using $C P_i$ for just one reader gives the individual bounds. For announced omissions, filling the missing sites arbitrarily gives vanishing mean site error, so continuity on a qubit pair gives the same converse.

\textbf{Why the GHZ curves stay together.}
Each triple is $(|000\rangle+|111\rangle)/\sqrt{2}$. Measuring each reference qubit in the computational basis gives two uniform bits per copy that either reader must recover. The Holevo bound and Fano's inequality give $c+p_i\ge2$ for each reader, also with vanishing mean bit error. These bounds survive averaging over separate halves. For achievability the sender can compress $|x,x\rangle$ coherently to $|x\rangle$ in the common register. In serial access the first reader copies the basis value coherently to a fresh register and forwards it. In delayed choice the selected reader dephases the common register in the $x$ basis, reproducing the marginal obtained by tracing out the other reader. Time sharing with direct private transmission gives the boundary.

\textbf{Which distinction does assistance see?}
For both sources the assisted theorem gives $c+p_i\ge 2$ and $c+p_A+p_B\ge 6$. With equal private ceilings this is $p=[3-c/2]_+$. Both axes here would be in classical bits per copy. Fig.~\ref{fig:matched} uses qubits throughout.

\subsection{How Much Common Capacity Buys the Minimum Total?}\label{sec:geometry}
Vary the kind of correlation while keeping $S(A)=S(B)=S(R)=2$. Take two independent coherent common bits of entropy $1-u$ each and an independent pure qubit pair of entanglement entropy $u$ on each edge $AR,BR,AB$. Here $0\le u\le1$. Every value is possible by varying Schmidt weights. At $u=0$ we have the two GHZ states of Fig.~\ref{fig:matched} and at $u=1$ the Bell triangle. These are the constant-pair instances of Proposition~\ref{prop:pairs}.
\par\medskip

Project the region onto $(c,p_A+p_B)$ as in~\eqref{eq:saving}.
Put $L_x=[x-c]_+$. The last column gives the full range of
common rates at which $c+P(c)$ is minimal.

\par\medskip

\begin{figure*}[!tp]
\centering
\centering
\begingroup
\renewcommand{\arraystretch}{1.19}
\begin{tabular*}{.96\textwidth}{@{\extracolsep{\fill}}lccc@{}}
\toprule
\textbf{Task} & \textbf{Minimum private sum $P(c)$} & \textbf{Minimum total $t_*$} & \textbf{Common rates at $t_*$} \\
\midrule
Classical measurement record & $L_{2-u}+L_{2+u}$ & $2+u$ bits & $[2-u,2+u]$\\
Assisted broadcast & $L_6$ & $6$ bits & $[0,6]$\\
\midrule
Serial, either fixed order & $L_u+L_{2-u}+L_2$ & $2$ qubits & $[2-u,2]$\\
Separate halves & $L_u+L_{2-u}+L_2$ & $2$ qubits & $[2-u,2]$\\
Block coin, fixed links & $2L_2$ & $2$ qubits & $\{2\}$\\
Delayed, either error criterion & $L_{2-2u}+L_2$ & $2$ qubits & $[2-2u,2]$\\
\bottomrule
\end{tabular*}
\endgroup
\par\vspace{1.7em}
\begin{tikzpicture}[font=\footnotesize,>=Stealth]
\definecolor{dcgreen}{HTML}{006963}
\definecolor{serblue}{HTML}{194E91}
\definecolor{coinred}{HTML}{A33D12}
\tikzset{axis/.style={draw=black!80,line width=.5pt,->},gridl/.style={black!16,line width=.3pt},
ser/.style={serblue,line width=1.2pt,line join=round},
del/.style={dcgreen,line width=1.35pt,line join=round},
coin/.style={coinred,line width=1.25pt,dash pattern=on 4pt off 2pt}}
\begin{scope}[x=3.38cm,y=1.09cm]
\node[anchor=west,font=\small\bfseries] at (-.16,4.69) {(a) Private rates at $u=3/4$};
\fill[dcgreen!6] (0,2.5)--(.5,1.5)--(2,0)--(2,4)--(0,4)--cycle;
\foreach \x in {.5,1,1.5,2}{\draw[gridl] (\x,0)--(\x,4);}
\foreach \y in {1,...,4}{\draw[gridl] (0,\y)--(2,\y); \node[left] at (0,\y){$\y$};}
\foreach \x/\t in {0/0,.5/0.5,1/1,1.5/1.5,2/2}{\node[below] at (\x,0){$\t$};}
\draw[axis] (0,0)--(2.09,0);
\draw[axis] (0,0)--(0,4.23);
\node[rotate=90] at (-.19,2){Private sum (qubits)};
\node at (1,-.62){Common rate $c$ (qubits)};
\draw[black!65,densely dotted,line width=.8pt] (0,2)--(2,0);
\draw[coin] (0,4)--(2,0);
\draw[ser] (0,4)--(.75,1.75)--(1.25,.75)--(2,0);
\draw[del] (0,2.5)--(.5,1.5)--(2,0);
\draw[serblue,line width=1.2pt,dash pattern=on 4pt off 3pt] (1.25,.75)--(2,0);
\fill[dcgreen] (.5,1.5) circle(2.15pt);
\fill[serblue] (1.25,.75) circle(2.15pt);
\fill[coinred] (2,0) circle(2.15pt);
\node[anchor=west,coinred] at (.60,3.45) {Block coin};
\draw[coinred] (.60,3.38)--(.43,3.14);
\node[anchor=west,serblue,align=left] at (1.32,2.34) {Fixed order\\or halves};
\draw[serblue] (1.32,2.11)--(1.12,1.57)--(.85,1.55);
\node[dcgreen,anchor=west] at (.02,.8) {Delayed};
\draw[dcgreen] (.36,.89)--(.5,1.5);
\node[black!75,scale=.93,rotate=-17.9] at (.92,.82) {$c+P=2$};
\end{scope}
\begin{scope}[shift={(9.16cm,0)},x=6.72cm,y=2.18cm]
\node[anchor=west,font=\small\bfseries] at (-.08,2.345) {(b) Where two qubits suffice in total};
\fill[dcgreen!15] (0,2)--(1,0)--(1,1)--cycle;
\fill[serblue!13] (0,2)--(1,1)--(1,2)--cycle;
\foreach \x/\t in {0/0,.25/0.25,.5/0.5,.75/0.75,1/1}{\draw[gridl] (\x,0)--(\x,2); \node[below] at (\x,0){$\t$};}
\foreach \y/\t in {.5/0.5,1/1,1.5/1.5,2/2}{\draw[gridl] (0,\y)--(1,\y); \node[left] at (0,\y){$\t$};}
\draw[axis] (0,0)--(1.045,0);
\draw[axis] (0,0)--(0,2.115);
\node[rotate=90] at (-.123,1) {Common rate $c$ (qubits)};
\node at (.5,-.31) {Pair entropy $u$ (bits per edge)};
\draw[del] (0,2)--(1,0);
\draw[ser] (0,2)--(1,1);
\draw[coin] (0,2)--(1,2);
\node[coinred,fill=white,inner sep=1pt] at (.65,2.015){Block coin also works here};
\node[serblue,align=center] at (.703,1.72){Serial and delayed};
\node[dcgreen,rotate=-26.1] at (.686,.97){Delayed only};
\node[black!75,align=center] at (.296,.6){More than two\\qubits needed};
\end{scope}
\end{tikzpicture}
\par\smallskip
\caption{Projected rate regions. (a) Each dot marks the first point on a boundary where the total reaches two qubits. The curve for fixed order or equal halves coincides with that for delayed choice from $c=5/4$ onward. (b) Delayed choice reaches two qubits for $2-2u\le c\le2$ (lower threshold). Both fixed orders and equal halves do so for $2-u\le c\le2$ (upper threshold). The fixed-link coin requires $c=2$ (dashed line).}
\label{fig:family-geometry}
\end{figure*}
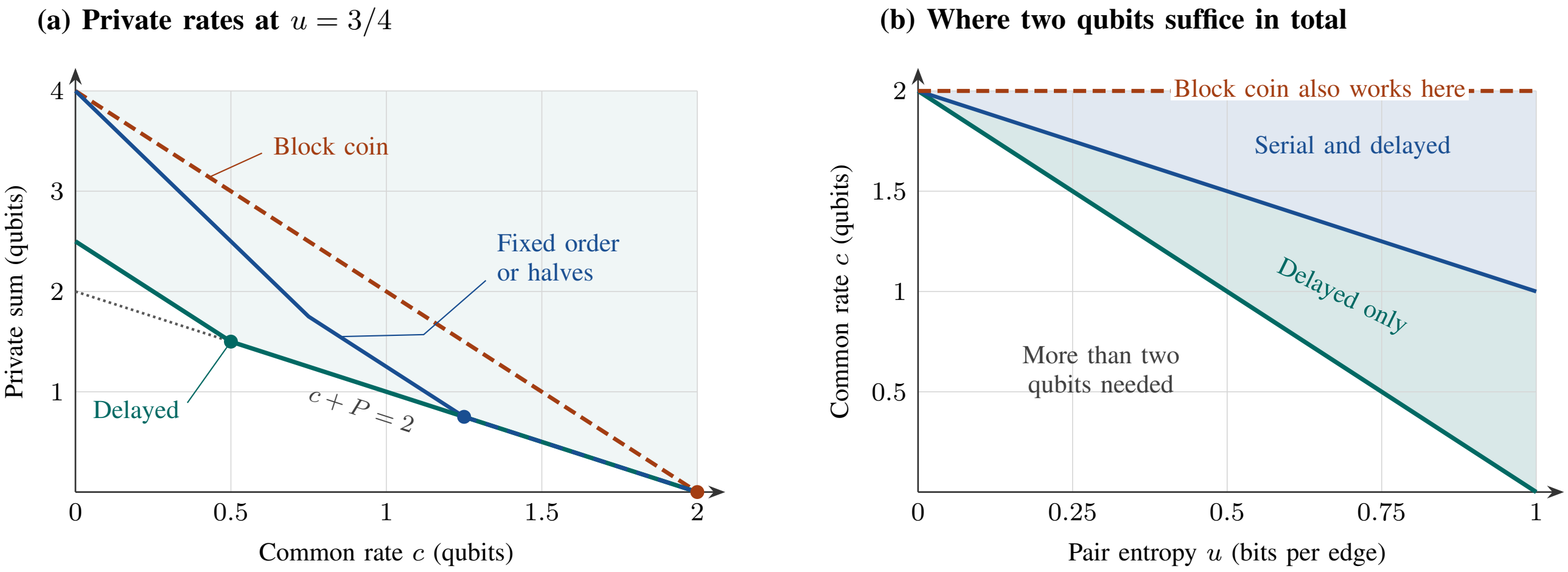

\textbf{Why the curves have these slopes.}
In Proposition~\ref{prop:pairs} set $g=2-2u$ and $a=b=e=u$. For delayed choice the private sum is at least $\max\{0,2-c,4-2u-2c\}$. Splitting this sum equally satisfies both individual cuts and the sum cut. Either reader can prepare its marginal of the $AB$ pair locally. A serial code must preserve the pair itself.

For Alice first, the least private rates are $L_u+L_{2-u}$ for Alice and $L_2$ for Bob. They already satisfy the sum cut. Within $0\le c\le u$ an increase $\Delta c$ saves $3\Delta c$ in private communication. Alice can create more of the $AB$ pair and forward Bob's half, saving one unit on each private link. The incoming hop can simultaneously carry a unit for Alice. The two hops are charged by their maximum. The saving depends on this convention.

Exchanging readers preserves the convex private sum, so equal common allocations attain the minimum on separate halves by Jensen's inequality. A fixed-link coin requires both last-reader cuts, which dominate the first-reader cuts. At minimum total in the Alice-first order $p_A=0$ and $0\le p_B\le u$. Reverse the names for the opposite segment. In the $(p_A,p_B)$ plane, averaging the segments gives the square $[0,u/2]^2$ and intersecting them gives the origin. Delayed choice gives $[0,u]^2$. Fig.~\ref{fig:private-slice} fixes $u=c=1$ and shows all feasible budgets in its window.

\textbf{Which classical problem?}
Measure $A$ and $B$ in the label and Schmidt bases. Each record has entropy two. They share the label and the $AB$ outcome, of total entropy $2-u$, with independent remainders of entropy $u$ each. Sending the shared part first on the common link and then moving private information there attains the region given by the three cuts. At total $2+u$ bits the feasible private rates form the square $[0,u]^2$. The assisted row follows from the three cuts in~\eqref{eq:assisted-broadcast-region}. The comparisons change what must be reproduced. Dropping the unused partner in delayed choice is allowed by the test. This explains the saving here without invoking selective forgetting in an encoder memory.

\subsection{The Entire Projection for Unequal Pairs}
The plot in Fig.~\ref{fig:family-geometry} also has a closed form when the pair entropies differ. Write $s_A=g+a+e$, $s_B=g+b+e$ and $r_S=g+a+b$. For each model there are three ordered widths $k_1\le k_2\le k_3$ such that
\[
 P(c)=\sum_{j=1}^3[k_j-c]_+,\qquad
 c+P(c)=k_3\ \Longleftrightarrow\ c\in[k_2,k_3].
\]
Assisted broadcast has $(0,0,T)$. For delayed choice take $(0,g,r_S)$. For the classical records obtained by measuring in the conditional Schmidt bases, take $(0,g+e,r_S+e)$. In both cases the individual cuts and the sum cut suffice. In the classical case the common record has entropy $g+e$, and the two remaining records are independent conditional on it, of conditional entropies $a,b$.

For order $A\to B$ put
\[
 m=\max\{s_B,r_S\},\quad h=s_A+s_B-m,\quad
 v=\min\{e,h/2\}.
\]
The widths are $(v,h-v,m)$. To check this, minimizing the private sum in Proposition~\ref{prop:pairs} gives
\begin{align*}
 c+P(c)=\max\{&c,m,s_A+s_B-2c,\\
               &s_A+s_B-e-c\}.
\end{align*}
The terms $s_A-e$ and $s_A-c$ from expanding the positive parts are redundant since $s_A-e\le r_S$ and $s_A-c\le s_A+s_B-e-c$. When $e\ge h/2$ the last term is redundant. Otherwise it lies on the boundary from $c=e$ to $c=h-e$. The ordering follows from $h/2\le m$ by the entropy triangle inequality and $h-e\le s_A-e\le r_S$. This proves the formula. Exchange $A,B$ for the reverse order.

For separate halves, average the two ordered triples coordinate by coordinate. Indeed the sum of the two functions $[k_j^\pm-c_\pm]_+$ divided by two is at least $[\bar k_j-c]_+$ when $\bar c\le c$. Equality for all three indices holds at $(c_+,c_-)=(k_j^+,k_j^-)$ for $c=\bar k_j$, and by linear interpolation between consecutive such allocations, starting at zero. Beyond the final width both private sums vanish. For the coin put $m_0=\max\{s_A,s_B,r_S\}$. The two last-reader cuts and the sum cut give $(0,s_A+s_B-m_0,m_0)$.

The varying widths give a direct way to compare access rules over a family of sources. Averaging the ordered widths works for the private \emph{sum}. The two individual private prices still depend on which receiver goes first.

\section{The sharp saving from common access}\label{sec:steep-delay}
\subsection{Forwarding a Quantum Register}\label{sec:steep}
We prove Theorem~\ref{thm:saving}. For any of the access rules,
$P$ is nonincreasing by unused capacity and convex by time
sharing. Thus $P(c)\ge P(0)-Lc$ bounds the saving on every
interval by $L$ times its length, by monotonicity of secant slopes.

For Alice first,~\eqref{eq:word} and $S(A^kC)\ge kS(A)-S(C)$ give
\[
 p_A\ge S(A)-2c,\qquad p_B\ge S(B)-c.
\]
Add the inequalities and use separate compression to attain
$P(0)=S(A)+S(B)$. The coefficient three persists upon reversing
the order or averaging separate codes on equal halves. For the
Bell triangle, Section~\ref{sec:matched} gives $P(c)=4-3c$ on
$[0,1]$. A block coin forces both last-reader cuts. Its sharp
coefficient is two, attained on the same triangle.

For comparison, the classical individual cuts give the sharp
coefficient two. Assisted broadcast gives $P(c)=[T-c]_+$ since
$I(A:R)+I(B:R)=2S(R)\le T$. Delayed choice has coefficient at
most two on the family of Proposition~\ref{prop:pairs}. The
following family has no such uniform bound.

\subsection{Choosing the Reader After Encoding}
For~\eqref{eq:saving-source} set $s=h_2(\lambda)$ and write
\begin{align*}
 |\psi_\lambda\rangle
 &=\frac{|00\rangle|r_0\rangle+|11\rangle|r_1\rangle}{\sqrt2},\\
 |r_z\rangle&=\sqrt{1-\lambda}\,|0\rangle+(-1)^z\sqrt\lambda\,|1\rangle .
\end{align*}

\begin{figure*}[!tp]
\centering
\begin{tikzpicture}[font=\footnotesize,>=Stealth]
\definecolor{cord}{HTML}{006963}
\definecolor{slate}{HTML}{194E91}
\definecolor{wire}{HTML}{A33D12}
\begin{scope}[x=6.62cm,y=1.46cm]
\node[anchor=west,font=\small\bfseries] at (-.055,2.56) {(a) Replacing the private links};
\foreach \x/\t in {0/0,.25/0.25,.5/0.5,.75/0.75,1/1}{\draw[black!15] (\x,0)--(\x,2); \node[below] at (\x,0) {$\t$};}
\foreach \y/\t in {1/1,2/2}{\draw[black!15] (0,\y)--(1,\y); \node[left] at (0,\y){$\t$};}
\draw[->] (0,0)--(1.065,0);\draw[->] (0,0)--(0,2.31);
\node[rotate=90] at (-.096,1.05){Private sum (qubits)};
\node at (.5,-.47){Common rate $c$ (qubits)};
\foreach \x/\v/\txt/\col in {.125/.125/{1/8}/wire,.375/.375/{3/8}/slate,1/1/{1}/cord}{
 \draw[\col,line width=1.1pt] (0,2)--(\x,0);
 \fill[\col] (\x,0) circle(2pt);
}
\fill[black] (0,2) circle(2.2pt);
\node[wire,anchor=west,inner sep=1pt] at (.145,.32){$s=\tfrac18$};
\draw[wire] (.141,.31)--(.106,.304);
\node[slate,anchor=west,inner sep=1pt] at (.332,.90){$s=\tfrac38$};
\draw[slate] (.327,.87)--(.22,.827);
\node[cord,anchor=west] at (.57,1.14){$s=1$};
\draw[cord] (.58,1.06)--(.50,1);
\end{scope}
\begin{scope}[shift={(9.17cm,0)},x=6.62cm,y=1.46cm]
\node[anchor=west,font=\small\bfseries] at (-.055,2.56) {(b) Saving per common qubit};
\foreach \x/\t in {.125/{1/8},.25/{1/4},.5/{1/2},.75/{3/4},1/1}{\node[below] at (\x,0){$\t$};}
\foreach \y/\t in {0/1,.5/2,1/4,1.5/8,2/16}{\draw[black!15] (0,\y)--(1,\y); \node[left] at (0,\y){$\t$};}
\draw[->] (0,0)--(1.065,0);\draw[->] (0,0)--(0,2.31);
\node[rotate=90] at (-.114,1.06){Saving ratio (log scale)};
\node at (.5,-.47){Reference entropy $s$ (bits)};
\draw[slate,line width=1.15pt,dashed] (.094,.5)--(1,.5);
\draw[cord,line width=1.35pt,->,domain=1:.094,samples=110] plot (\x,{.5*ln(2/\x)/ln(2)});
\foreach \x in {.125,.375,1}{\fill[cord] (\x,{.5*ln(2/\x)/ln(2)}) circle(2pt);}
\node[slate] at (.47,.275){Serial $2$};
\node[cord] at (.59,1.58){Delayed $2/s$};
\draw[cord] (.47,1.48)--(.36,1.237);
\end{scope}
\end{tikzpicture}
\par\smallskip
\caption{In (a) the dots give exact endpoints for delayed choice. The segments are achievable by time sharing. We make no optimality claim for their interiors. Panel (b) divides the private sum at $c=0$ by the least common rate that eliminates both private links. This is a secant slope in magnitude. In either serial order the last reader needs one common qubit since $S(A)=S(B)=1$. One qubit also suffices on the incoming hop since $S(R)=s\le1$. The serial value two is for this family. The Bell triangle attains the universal bound three of Theorem~\ref{thm:saving}. The classical pair $(Z,Z)$ needs one common bit. Take the coding limit first at each fixed $s>0$.}
\label{fig:steep}
\end{figure*}
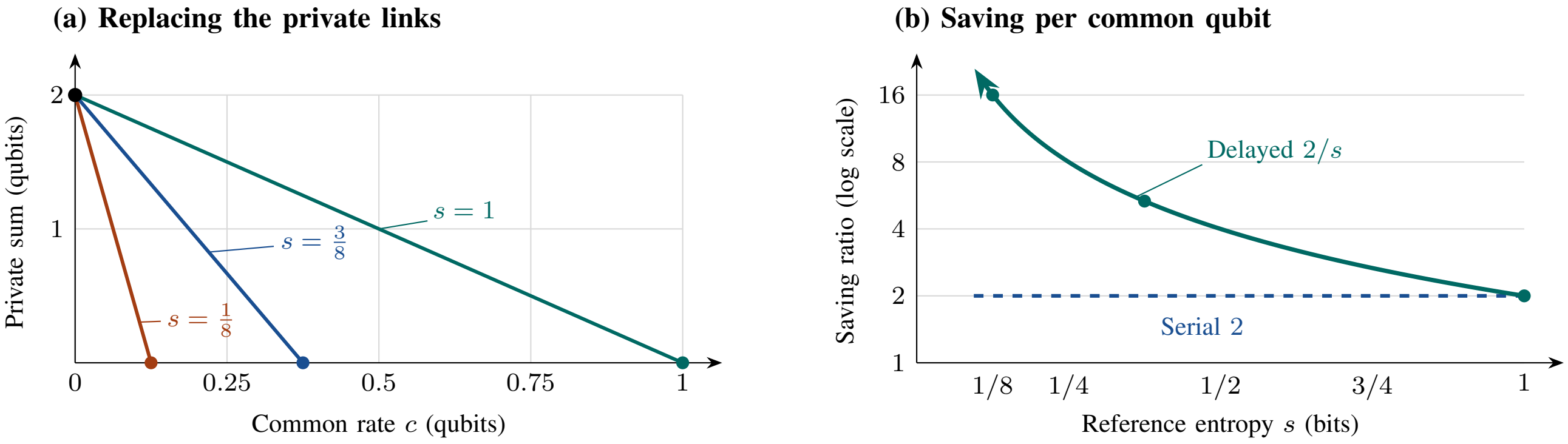

Each reader wants a fair bit $Z$ correlated with one of two pure states of $R$. A sender can compress the coherent two-dimensional support of $AB$ at rate $s$. Whichever reader is selected can decompress it and measure the bit. At zero common rate each private message must carry the full bit, however close the reference states are. Fig.~\ref{fig:steep} shows the two endpoints and the resulting saving of $2/s$ private qubits per common qubit. At $\lambda=0$ the reference decouples and the reader can generate a fair bit locally.

\begin{proposition}\label{prop:steep}
For either delayed criterion on $\psi_\lambda$,
\[
 P(0)=2,\quad \min\{c:P(c)=0\}=s .
\]
Only $(s,0,0)$ attains the minimum total. More precisely, put $v=1-2\lambda$. Both $i=A,B$ obey
\[
 p_i\ge\max\left\{s-c,\ 1-h_2\left(\min\left\{\tfrac12,
          \sqrt{\frac{c\ln 2}{1-v^2}}\right\}\right)\right\}.
\]
Thus no finite source-independent constant bounds the private saving per common qubit, even at fixed dimensions.
\end{proposition}

\begin{IEEEproof}
The two codes are direct private transmission and the common compression above. We prove the converse allowing omissions. Let $Q=P_B$ be Bob's private bank. Measure Alice's output in the bit basis, filling omissions with zeros, and call the result $Z^n$. The retained-word test~\eqref{eq:omit} gives $H(Z^n)\ge n-o(n)$ by conditioning on the mask and using entropy continuity on the retained bits. The mean trace error on $R_i Z_i$ vanishes. Thus $\sum_i S(R_i|Z_i)=o(n)$ by continuity and purity given the bit.

Keep the complete sender environment $G$. Alice's operation leaves $R^nQG$ unchanged. With the classical $Z^n$ adjoined,
\[
 S(QG|R^n)\ge S(QG|R^n Z^n)\ge -S(R^n|Z^n)\ge-o(n).
\]
Purity before reading gives $S(CP_A)=S(R^n QG)\ge ns-o(n)$. Exchanging readers gives the other cut. These cuts force $p_i\ge s-c$. They also give $c+p_A+p_B\ge s+|c-s|$, proving uniqueness at minimum total.

In Bob's experiment $I(R^n:CQ)\ge ns-o(n)$ by decoding, independence of the reference sites and the site tests, each with target information $s$. Removing $C$ costs at most $2\log|C|$ in mutual information. Consequently $S(R^n|Q)\le 2nc+o(n)$, also in Alice's experiment. Put $D_i=QZ_{<i}$. Then
\[
 \sum_i S(R_i|D_i)\le S(R^n|Q)+2\sum_j S(R_j|Z_j).
\]
Indeed the excess is at most $\sum_i I(R_i:R_{<i}|D_i)$ by the chain rule. Expand $R_{<i}$ backwards. For fixed $j<i$ the terms $I(R_i:R_j|D_i R_{j+1}^{i-1})$ sum over $i>j$ to at most $I(R_{>j}Z_{>j}:R_j|Q Z_{\le j})$ by adjoining $Z_i$ to $R_i$ and telescoping. This is at most $2S(R_j|Z_j)$.

For each site $i$ replace the marginal on $R_iZ_iD_i$ by
$\tfrac12\sum_z [r_z]\otimes[z]\otimes\sigma_z$, using the conditional states of $D_i$, with brackets denoting projectors. The mean trace change is $o(1)$ by gentle projection onto $r_z$ given $z$ and the bit test. The resulting changes in $S(R_i|D_i)$ and $S(Z_i|D_i)$ are $o(1)$ on average, independent of the size of $D_i$~\cite{wintercont}.

Put $f_i=\|\sqrt{\sigma_0}\sqrt{\sigma_1}\|_1$. On this replacement, purify the two states to overlap $f_i$~\cite{uhlmann}. Conditioning also on the purifying system gives
\[
 S(R_i|D_i)\ge h_2((1+vf_i)/2)-h_2((1+f_i)/2)
 \ge\frac{1-v^2}{2\ln 2} f_i^2 .
\]
The two entropies follow by diagonalizing equal mixtures of two pure states. The last inequality integrates $\operatorname{arctanh}(x)\ge x$. A binary test has error at most $f_i/2$ by the fidelity bound on trace distance, so $S(Z_i|D_i)\le h_2(f_i/2)$. Averaging, Cauchy--Schwarz and concavity now give the stated bound from
\[
 \log|Q|\ge I(Z^n:Q)=H(Z^n)-\sum_i S(Z_i|D_i).
\]
Exchange readers to finish. At $c=0$ the bound forces both private rates to be at least one. Together with the serial calculation this proves Theorem~\ref{thm:saving}.
\end{IEEEproof}

Measuring $Z^n$ at the sender before encoding would force $c+p_i\ge1$ for each reader. Indeed, for a decoded bit $Y_j$ the test projecting $R_j$ onto $|r_{Y_j}\rangle$ then fails with probability $(1-v^2)\Pr\{Y_j\ne Z_j\}$. At fixed $\lambda>0$ the mean failure probability vanishes even with omissions filled by zeros. Thus the mean bit error vanishes, and Fano's inequality and the Holevo bound give the claim.

\section{Private communication for coherent records}
\label{subsec:delayed-common-information}
For finite random variables $X,Y$ with law $p_{xy}$, prepare the coherent record
\[
 |\psi\rangle_{RAB}=\sum_{x,y}\sqrt{p_{xy}}\,
                  |xy\rangle_R|x\rangle_A|y\rangle_B .
\]
Both $\psi_R$ and $\psi_{AB}$ are diagonal. The target $\psi_{RA}$
retains coherence between $x$ labels at fixed $y$, and $\psi_{RB}$
between $y$ labels at fixed $x$. Keep only letters of positive
probability and join $x$ to $y$ when $p_{xy}>0$.
Write $Z$ for the connected component of the sampled edge and
define the two posterior labels
\[
 W_X=p_{Y|X}(\cdot|X),\qquad W_Y=p_{X|Y}(\cdot|Y).
\]
Each label determines $Z$, since letters with the same posterior
have the same neighbors.

\begin{theorem}[The Pangloss rectangle and a private corner]\label{thm:endpoint}
For delayed choice with either complete words or announced
omissions, the minimum of $c+p_A+p_B$ is $H(XY)$. On this plane
the feasible private rates form precisely the rectangle
\begin{equation}\label{eq:coherent-face}
 0\le p_A\le H(X|W_X),\qquad 0\le p_B\le H(Y|W_Y).
\end{equation}
The least common rate on the face is $H(W_X,W_Y)$.
Without the total-rate constraint, at $c=H(X)$ and $p_A=0$,
Bob needs
\begin{align}
 p_B^{\min}
 &= H(Y|X)+\tfrac12 I(X:Y|Z) \label{eq:coherent-endpoint}\\
 &=\tfrac12\bigl[H(Y|Z)+H(Y|X)\bigr].\nonumber
\end{align}
\end{theorem}

For a fair bit and its copy through a binary symmetric channel
with crossover $0<p<1/2$, each posterior identifies its letter.
Only $(1+h_2(p),0,0)$ attains minimum total. At $p=1/2$ both
posteriors are constant and the rectangle is the entire unit square.

\begin{IEEEproof}
\emph{Attaining the rectangle.}
Write $u,v$ for the posterior labels of $x,y$, respectively.
Since $X$ is independent of $Y$ given $W_X$, and $Y$ is
independent of $W_X$ given $W_Y$,
\[
 p(x,y)=p(u,v)p(x|u)p(y|v).
\]
Thus the joint label entropy and the two upper bounds
in~\eqref{eq:coherent-face} sum to $H(XY)$.

Coherently put both label words in $C$. In $P_A$ put the $x$
word grouped by $u$ in a fixed class order, preserving the order
within each class. Group the $y$ word by $v$ in $P_B$. Alice
inverts her permutation using $u^n$ and uncomputes $u^n$ from
$x^n$. The discarded $v^n$ and grouped $y$ word form an isometric
encoding of $y^n$, so her target is exact. Bob's decoding is symmetric.
Orthogonality on $R^n$ makes the message marginals diagonal.
We have $S(C)=nH(W_X,W_Y)$. Given $u^n$, the grouped $x$ word
has a product law depending only on the class counts. These have
entropy $O(\log n)$, so $S(P_A)\le nH(X|W_X)+O(\log n)$,
and likewise for Bob. Apply Lemma~\ref{lem:slow} and move any
fractions of the compressed private messages into common.

\emph{Attaining the corner.}
Each target is block diagonal in the component, since tracing
out either letter removes cross terms between components.
Measure $Z^n$, send its compressed index in common at rate
$H(Z)$ and group positions by component. Within each group send
$A$ in common by Schumacher compression~\cite{schumacher}.
If selected, Bob decompresses $A$ for use as quantum side
information~\cite{redistribution,yardcoding}. Fully quantum
Slepian--Wolf transfer~\cite{splitting} of $B$ on the conditional
pure source costs $\tfrac12 I(B:R)$ qubits per group member.
Its encoder acts only on $B$, preserving Alice's marginal.
Bob's two errors add by contractivity. Typical counts give
common rate $H(Z)+H(X|Z)=H(X)$ and, by purity, private rate
$\tfrac12[H(Y|Z)+H(Y|X)]$. A default on atypical words costs
at most twice their probability in trace error.

\emph{Converse with omissions.}
Fill omissions with a fixed pure letter and dilate all operations
to isometries. Let $F$ be the full sender environment, $D=CP_A$,
and write Alice's isometry as $D\to\widehat A^n J$.
By~\eqref{eq:omit} both mean site trace errors vanish and
\[
 S(R^n\widehat A^n)=nH(Y)+o(n).
\]
Indeed, conditional on the mask the retained pairs have their
target entropy up to $o(n)$ on average by continuity. Restoring
the omitted references costs at most $\mathbb E|S|\log|R|$
by Araki--Lieb~\cite{triangle}. Concavity gives the lower bound,
and subadditivity and the site tests give the upper bound.

In the analysis measure $Z^n$ on $R^n$, keeping coherence within
each component word. Conditional on the result the full state
remains pure. Expressions involving $X^n,Y^n$ use the refined
measurement of all labels, whose law is exactly $p^{\otimes n}$.
At an independent uniform site $T$ write $R,X,Y,Z$ for the
corresponding single-site registers.

\emph{Information within a component.}
For any quantum register $L$ accompanying the classical pair,
\[
 \begin{aligned}
 &I(X:L|Y)+I(Y:L|X)=o(1)\\
 &\qquad\Longrightarrow I(XY:L|Z)=o(1).
 \end{aligned}
\]
Indeed, the two terms average the relative entropies of the
state of $L$ on an edge from its states at the respective
endpoints. Each occupied edge has fixed positive weight.
Pinsker's inequality and paths in the finite graph therefore
make all edge states in a component $o(1)$ apart in trace norm.
Continuity of conditional entropy on the finite pair~\cite{wintercont}
gives the implication, uniformly in the dimension of $L$.

For any register $Q$ accompanying the word put
$V_Q=(T,Q,X_{<T},Y_{<T},Z_{\ne T})$. Independence and the
chain rule give
\begin{align*}
 nI(XY:V_Q|Z)&=I(X^nY^n:Q|Z^n),\\
 nI(X:V_Q|Z)&\ge I(X^n:Q|Z^n),\\
 nI(Y:V_Q|X)&\le I(Y^n:Q|X^n).
\end{align*}
For the second line drop the past $Y$ labels. For the third
adjoin the remaining $X$ labels, which determine their components.
Thus the preceding implication gives
\begin{equation}\label{eq:coherent-component}
 \begin{aligned}
 &I(X:V_Q|Y)+I(Y:V_Q|X)=o(1)\\
 &\qquad\Longrightarrow I(X^nY^n:Q|Z^n)=o(n).
 \end{aligned}
\end{equation}
If $Q$ is generated from $Y^n$ alone, the first term vanishes
and $n$ times the second is at most
\begin{align*}
 I(Y^n:Q|X^n)
 &= I(Y^n:Q|Z^n)-I(X^n:Q|Z^n)\\
 &\le S(Q|X^n).
\end{align*}

\emph{What the sender can discard.}
Before measuring $R^n$ put $L=(T,F,R_{\ne T})$.
For each $T$, Uhlmann's
theorem~\cite{uhlmann} compares Alice's decoded purification
of $R_T\widehat A_T$ with the ideal one followed by an isometry
on $B_T$, allowing pure padding. The trace errors are $o(1)$
on average by the square-root bound and concavity. Thus $RL$
is within $o(1)$ of an image of $\psi_{RB}$ by a channel on
$B$. Bob's test puts the same $RL$ within $o(1)$ of an image
of $\psi_{RA}$ by a channel on $A$.

The images are diagonal in $X$ and $Y$, respectively.
Contractivity and the triangle inequality show that dephasing
both labels changes $RL$ by $o(1)$. After dephasing, the two
comparisons generate $L$ from $Y$ alone and $X$ alone,
respectively. Hence $I(X:L|Y)+I(Y:L|X)=o(1)$ by continuity.
The component argument and continuity after recording $Z$ give
$I(R:L|Z)=I(XY:L|Z)+o(1)=o(1)$. Consequently
\begin{equation}\label{eq:coherent-discard}
 I(R^n:F|Z^n)\le n I(R:L|Z)=o(n).
\end{equation}
Indeed, independence rewrites the $i$th chain rule term as
$I(R_i:F R_{<i} Z_{\ne i}|Z_i)$. The other labels and pinched
earlier references are obtained by local processing of $R_{\ne i}$.
Alice's comparison also
applies to $(T,J,R_{\ne T})$. Reading the indicated labels gives
\[
 I(X:V|Y)=o(1),\qquad V=V_J .
\]

\emph{Entropy bounds.}
Write $t=c+p_A+p_B$, $f=S(F|Z^n)/n$, and
$j_U=S(J|U^n)/n$ for $U=X,Z$. Alice's letter measurement
predicts $X$ with vanishing mean error, so sitewise Fano and
data processing give $S(X^n|D)=o(n)$ and $S(Z^n|D)=o(n)$.
Also $S(\widehat A^n|X^n)\le\sum_i S(\widehat A_i|X_i)=o(n)$
by the site tests. Conditional Araki--Lieb and Alice's isometry
give
\begin{align*}
 nj_X&\le S(D|X^n)+S(\widehat A^n|X^n)\\
     &\le n(c+p_A-H(X))+o(n).
\end{align*}
By purity in each component and~\eqref{eq:coherent-discard},
\begin{align*}
 S(DP_B|Z^n)&=S(R^nF|Z^n)\\
 &=n[H(XY|Z)+f]-o(n)\\
 &\le n[t-H(Z)]+o(n),
\end{align*}
where the last bound uses the widths and recovery of $Z^n$
from $D$. Pinching $R^n$ by component cannot lower entropy,
so purity also gives
\begin{align*}
 S(JP_BF|Z^n)&=S(R^n\widehat A^n|Z^n)\\
 &\ge S(R^n\widehat A^n)-nH(Z)\\
 &=nH(Y|Z)+o(n).
\end{align*}
By subadditivity we have proved
\begin{equation}\label{eq:record-bounds}
 \begin{aligned}
 t&\ge H(XY)+f-o(1),\\
 j_X&\le c+p_A-H(X)+o(1),\\
 j_Z&\ge H(Y|Z)-p_B-f-o(1).
 \end{aligned}
\end{equation}

\emph{The corner.}
At $c=H(X)$ and $p_A=0$ we have $j_X=o(1)$.
Now $I(Y:V|X)\le I(Y^n:J|X^n)/n\le j_X$, so
\eqref{eq:coherent-component} gives $I(X^nY^n:J|Z^n)=o(n)$.
Since $Z$ is a function of $X$,
$j_Z=j_X+I(X^n:J|Z^n)/n=o(1)$. Thus~\eqref{eq:record-bounds}
gives $p_B-f\ge H(Y|X)-o(1)$ and $p_B+f\ge H(Y|Z)-o(1)$.
Averaging proves~\eqref{eq:coherent-endpoint}.

\emph{Equality in total rate.}
Since $f\ge0$, the total is at least $H(XY)$.
At equality $f=o(1)$, so~\eqref{eq:record-bounds} yields
\begin{align*}
 I(X:Y|Z)-o(1)&\le j_Z-j_X\\
 &=I(X^n:J|Z^n)/n\le I(X:V|Z).
\end{align*}
The chain rule and Alice's comparison give
\[
 I(X:V|Z)+I(X:Y|VZ)=I(X:Y|Z)+o(1).
\]
Hence $I(X:Y|VZ)=o(1)$ and $j_Z-j_X=I(X:Y|Z)+o(1)$.
Adding the bound on $j_X$ gives $j_Z\le H(Y|Z)-p_B+o(1)$.

We show that $VZ$ predicts the posterior $W_Y$.
By Fawzi--Renner recovery~\cite{fawzi}, a channel on $VZ$
recovers $YVZ$ from the marginal $XVZ$ with $o(1)$ trace
error jointly with $X$. Read its output letter $Y'$ and
discard the other outputs. Apply this same measurement to
$VZ$ with the original classical $Y$ retained. Then
$p_{XY'}$ is $o(1)$ from $p_{XY}$ in $\ell^1$, and
$I(X:Y'|Y)\le I(X:VZ|Y)=o(1)$. By the chain rule and
continuity, $I(X:Y|Y')=o(1)$ as well.

Thus $p_{X|YY'}$ is close on average to both $p_{X|Y}$ and
$p_{X|Y'}$ by Pinsker. Writing $w_y=p_{X|Y}(\cdot|y)$ on the
occupied alphabet, we also have
\[
 \mathbb E\|p_{X|Y'}-w_{Y'}\|_1
 \le 2\|p_{XY'}-p_{XY}\|_1=o(1).
\]
It follows that $\mathbb E\|w_Y-w_{Y'}\|_1=o(1)$.
There are only finitely many distinct posteriors, so
$w_{Y'}$ predicts $W_Y$ with vanishing error. By the word
identity for $V_J$, data processing and Fano,
\begin{align*}
 j_Z&\ge I(XY:V|Z)\ge I(W_Y:V|Z)\\
    &\ge H(W_Y|Z)-o(1).
\end{align*}
Together with the upper bound on $j_Z$ this gives
$p_B\le H(Y|Z)-H(W_Y|Z)=H(Y|W_Y)$.
Exchange the readers to obtain the bound on $p_A$.
\end{IEEEproof}

\subsection{How Much Memory Does the Formula Need?}

There is a strict difference between one countable memory and the
closure over finite memories. To see it, keep the auxiliary of
Theorem~\ref{thm:move} and require only $M$ to have finite dimension.
The dimension may increase arbitrarily as $\epsilon$ decreases.

\begin{proposition}[Finite sender memory]\label{prop:finite-record}
Suppose any two $y$ vertices within the same component have a
common $x$ neighbor. At $c=H(X)$ and $p_A=0$, the minimum $p_B$
in the finite-sender restriction is $H(Y|Z)$. The resulting excess
over the operational minimum is $\tfrac12 I(X:Y|Z)$.
\end{proposition}

\begin{IEEEproof}

By Proposition~\ref{prop:raw} there are exact packets with
$S(C)+S(P_A)\le nH(X)+o(n)$ and $S(P_B)\le n p_B+o(n)$.
Write $J$ for Alice's decoder environment and $J_B$ for Bob's.

\emph{What exactness preserves.}
Let $F$ be the packet encoder's full environment. Exactness and
purification uniqueness give isometries
\[
 U:B^n\to J P_B F,\qquad V':A^n\to J_B P_A F
\]
for the two decoded pure states, with local padding. The actual
$R^nF$ is unchanged by either reader. Write $\mathcal E_U$ and
$\mathcal E_{V'}$ for the reductions of these isometries to $F$.
For any two occupied word edges $(x,y)$ and $(x',y')$, compare
the corresponding matrix element on $R^n$ after dividing by the
positive product of amplitudes. This gives
\begin{equation}\label{eq:record-env}
 \delta_{xx'}\mathcal E_U(|y\rangle\langle y'|)
 =\delta_{yy'}\mathcal E_{V'}(|x\rangle\langle x'|).
\end{equation}
The diagonal states agree along every path within a component
word. For distinct $y,y'$ with that component word, choose
$x=x'$ one letter at a time using the shared-neighbor hypothesis.
Thus $\mathcal E_U$ annihilates every off-diagonal within this
subspace. It sends any state on the subspace to the same density.

Purify $Y^n$ conditional on the component word by a fresh reference
and apply $U$. By~\eqref{eq:record-env} that reference and $F$
are independent. Purity therefore gives
\[
 S(JP_B|Z^n)=nH(Y|Z)+S(F|Z^n).
\]
We have $S(J|Z^n)=o(n)$ as in Theorem~\ref{thm:endpoint}. Indeed,
$S(CP_A)=nH(X)+S(J|X^n)$ by Alice's isometry and the exact
classical marginal on $X^nJ$. The bound on $S(C)+S(P_A)$
gives $S(J|X^n)=o(n)$. The isometry $U$ generates $J$ from $Y^n$ alone after reading the reference labels. Applying~\eqref{eq:coherent-component}
to $J$ gives the claim. Subadditivity now forces
$S(P_B)\ge nH(Y|Z)-o(n)$.

\emph{Attainment with finite generators.}
Send $A^n$ unchanged in common. Dephase the component word at
the sender, keeping the record in its environment. Each target
is already block diagonal in that word. The private message
to Bob encodes $y$ by an injective relabeling chosen separately
for each component word $z$. Bob can read $z$ coherently from
$A^n$, invert the relabeling and discard $A^n$. Alice discards
no part of her desired word. Tracing Bob's message preserves
the coherences within each fixed $y$, so both tests are exact.

For each $z$ sort the $y$ positions by component as in
Theorem~\ref{thm:endpoint}. The sorted word has entropy at most
$nH(Y|Z)+O(\log n)$ and rank at most $|B|^n$. The common rank
is at most $|A|^n$. Proposition~\ref{prop:raw} gives attainment.

\end{IEEEproof}

The proposition concerns the displacement test of
Theorem~\ref{thm:move}. It does not separate $\mathcal D$ from
$\mathcal L$. The stationary test in Theorem~\ref{thm:delayed}
allows small errors even at an invariant density.

\subsection{A Noisy Bit with the Record at the Reference}

\begin{figure}[t]
\centering
\begin{tikzpicture}[x=12.85cm,y=4.6cm,>=Stealth,font=\footnotesize]
\foreach \y in {.25,.5,.75,1}{
 \draw[black!14] (0,\y)--(.5,\y);
 \node[left] at (0,\y) {\pgfmathprintnumber{\y}};}
\foreach \x in {.1,.2,.3,.4,.5}{
 \draw[black!12] (\x,0)--(\x,1);
 \node[below] at (\x,0) {\pgfmathprintnumber{\x}};}
\draw[->] (0,0)--(.526,0);
\draw[->] (0,0)--(0,1.155);
\node[below left] at (0,0) {0};
\node[below] at (.25,-.072) {Mismatch probability $p$};
\node[anchor=west] at (.012,1.252) {Minimum Bob-private rate at $c=1$, $p_A=0$};
\draw[thick,dash dot,rateink] (0,1)--(.5,1);
\node[anchor=west,rateink] at (.012,1.087) {Finite sender in Theorem~\ref{thm:move}};
\draw[very thick,commonink] plot coordinates {
(0.00000000,0.50000000) (0.00001250,0.50011081) (0.00005000,0.50039326) (0.00011250,0.50081902)
(0.00020000,0.50137303) (0.00031250,0.50204474) (0.00045000,0.50282604) (0.00061250,0.50371030)
(0.00080000,0.50469193) (0.00101250,0.50576610) (0.00125000,0.50692853) (0.00151250,0.50817540)
(0.00180000,0.50950326) (0.00211250,0.51090895) (0.00245000,0.51238956) (0.00281250,0.51394240)
(0.00320000,0.51556495) (0.00361250,0.51725488) (0.00405000,0.51900995) (0.00451250,0.52082810)
(0.00500000,0.52270735) (0.00551250,0.52464581) (0.00605000,0.52664169) (0.00661250,0.52869330)
(0.00720000,0.53079899) (0.00781250,0.53295721) (0.00845000,0.53516643) (0.00911250,0.53742522)
(0.00980000,0.53973217) (0.01051250,0.54208593) (0.01125000,0.54448520) (0.01201250,0.54692872)
(0.01280000,0.54941526) (0.01361250,0.55194363) (0.01445000,0.55451268) (0.01531250,0.55712128)
(0.01620000,0.55976834) (0.01711250,0.56245280) (0.01805000,0.56517361) (0.01901250,0.56792977)
(0.02000000,0.57072027) (0.02101250,0.57354416) (0.02205000,0.57640048) (0.02311250,0.57928831)
(0.02420000,0.58220673) (0.02531250,0.58515487) (0.02645000,0.58813184) (0.02761250,0.59113679)
(0.02880000,0.59416888) (0.03001250,0.59722727) (0.03125000,0.60031116) (0.03251250,0.60341975)
(0.03380000,0.60655225) (0.03511250,0.60970789) (0.03645000,0.61288590) (0.03781250,0.61608554)
(0.03920000,0.61930606) (0.04061250,0.62254673) (0.04205000,0.62580684) (0.04351250,0.62908567)
(0.04500000,0.63238252) (0.04651250,0.63569669) (0.04805000,0.63902751) (0.04961250,0.64237430)
(0.05120000,0.64573638) (0.05281250,0.64911310) (0.05445000,0.65250380) (0.05611250,0.65590783)
(0.05780000,0.65932456) (0.05951250,0.66275334) (0.06125000,0.66619355) (0.06301250,0.66964456)
(0.06480000,0.67310576) (0.06661250,0.67657653) (0.06845000,0.68005627) (0.07031250,0.68354438)
(0.07220000,0.68704025) (0.07411250,0.69054329) (0.07605000,0.69405292) (0.07801250,0.69756855)
(0.08000000,0.70108960) (0.08201250,0.70461548) (0.08405000,0.70814564) (0.08611250,0.71167949)
(0.08820000,0.71521647) (0.09031250,0.71875602) (0.09245000,0.72229758) (0.09461250,0.72584058)
(0.09680000,0.72938448) (0.09901250,0.73292873) (0.10125000,0.73647276) (0.10351250,0.74001604)
(0.10580000,0.74355802) (0.10811250,0.74709815) (0.11045000,0.75063590) (0.11281250,0.75417073)
(0.11520000,0.75770209) (0.11761250,0.76122945) (0.12005000,0.76475229) (0.12251250,0.76827005)
(0.12500000,0.77178222) (0.12751250,0.77528826) (0.13005000,0.77878765) (0.13261250,0.78227985)
(0.13520000,0.78576433) (0.13781250,0.78924058) (0.14045000,0.79270805) (0.14311250,0.79616624)
(0.14580000,0.79961461) (0.14851250,0.80305264) (0.15125000,0.80647981) (0.15401250,0.80989558)
(0.15680000,0.81329944) (0.15961250,0.81669086) (0.16245000,0.82006932) (0.16531250,0.82343430)
(0.16820000,0.82678527) (0.17111250,0.83012170) (0.17405000,0.83344307) (0.17701250,0.83674885)
(0.18000000,0.84003852) (0.18301250,0.84331156) (0.18605000,0.84656742) (0.18911250,0.84980559)
(0.19220000,0.85302554) (0.19531250,0.85622672) (0.19845000,0.85940862) (0.20161250,0.86257070)
(0.20480000,0.86571242) (0.20801250,0.86883325) (0.21125000,0.87193264) (0.21451250,0.87501007)
(0.21780000,0.87806499) (0.22111250,0.88109685) (0.22445000,0.88410511) (0.22781250,0.88708923)
(0.23120000,0.89004866) (0.23461250,0.89298284) (0.23805000,0.89589122) (0.24151250,0.89877324)
(0.24500000,0.90162835) (0.24851250,0.90445598) (0.25205000,0.90725558) (0.25561250,0.91002657)
(0.25920000,0.91276838) (0.26281250,0.91548044) (0.26645000,0.91816218) (0.27011250,0.92081301)
(0.27380000,0.92343235) (0.27751250,0.92601962) (0.28125000,0.92857422) (0.28501250,0.93109556)
(0.28880000,0.93358304) (0.29261250,0.93603606) (0.29645000,0.93845401) (0.30031250,0.94083628)
(0.30420000,0.94318226) (0.30811250,0.94549132) (0.31205000,0.94776284) (0.31601250,0.94999619)
(0.32000000,0.95219073) (0.32401250,0.95434582) (0.32805000,0.95646082) (0.33211250,0.95853508)
(0.33620000,0.96056793) (0.34031250,0.96255872) (0.34445000,0.96450676) (0.34861250,0.96641140)
(0.35280000,0.96827193) (0.35701250,0.97008768) (0.36125000,0.97185795) (0.36551250,0.97358202)
(0.36980000,0.97525920) (0.37411250,0.97688876) (0.37845000,0.97846997) (0.38281250,0.98000210)
(0.38720000,0.98148441) (0.39161250,0.98291614) (0.39605000,0.98429652) (0.40051250,0.98562480)
(0.40500000,0.98690018) (0.40951250,0.98812189) (0.41405000,0.98928911) (0.41861250,0.99040104)
(0.42320000,0.99145686) (0.42781250,0.99245573) (0.43245000,0.99339681) (0.43711250,0.99427924)
(0.44180000,0.99510215) (0.44651250,0.99586467) (0.45125000,0.99656589) (0.45601250,0.99720492)
(0.46080000,0.99778082) (0.46561250,0.99829267) (0.47045000,0.99873950) (0.47531250,0.99912036)
(0.48020000,0.99943426) (0.48511250,0.99968020) (0.49005000,0.99985716) (0.49501250,0.99996411)
(0.50000000,1.00000000)};
\draw[thick,dashed,choiceink] plot coordinates {
(0.00000000,0.00000000) (0.00001250,0.00022163) (0.00005000,0.00078652) (0.00011250,0.00163805)
(0.00020000,0.00274605) (0.00031250,0.00408948) (0.00045000,0.00565207) (0.00061250,0.00742059)
(0.00080000,0.00938386) (0.00101250,0.01153220) (0.00125000,0.01385706) (0.00151250,0.01635081)
(0.00180000,0.01900653) (0.00211250,0.02181791) (0.00245000,0.02477913) (0.00281250,0.02788480)
(0.00320000,0.03112991) (0.00361250,0.03450975) (0.00405000,0.03801991) (0.00451250,0.04165621)
(0.00500000,0.04541469) (0.00551250,0.04929161) (0.00605000,0.05328339) (0.00661250,0.05738660)
(0.00720000,0.06159799) (0.00781250,0.06591441) (0.00845000,0.07033286) (0.00911250,0.07485043)
(0.00980000,0.07946433) (0.01051250,0.08417186) (0.01125000,0.08897041) (0.01201250,0.09385744)
(0.01280000,0.09883052) (0.01361250,0.10388726) (0.01445000,0.10902536) (0.01531250,0.11424256)
(0.01620000,0.11953669) (0.01711250,0.12490560) (0.01805000,0.13034723) (0.01901250,0.13585953)
(0.02000000,0.14144054) (0.02101250,0.14708832) (0.02205000,0.15280096) (0.02311250,0.15857661)
(0.02420000,0.16441347) (0.02531250,0.17030974) (0.02645000,0.17626368) (0.02761250,0.18227358)
(0.02880000,0.18833775) (0.03001250,0.19445454) (0.03125000,0.20062232) (0.03251250,0.20683950)
(0.03380000,0.21310450) (0.03511250,0.21941578) (0.03645000,0.22577181) (0.03781250,0.23217108)
(0.03920000,0.23861212) (0.04061250,0.24509347) (0.04205000,0.25161368) (0.04351250,0.25817134)
(0.04500000,0.26476503) (0.04651250,0.27139339) (0.04805000,0.27805503) (0.04961250,0.28474860)
(0.05120000,0.29147277) (0.05281250,0.29822620) (0.05445000,0.30500760) (0.05611250,0.31181567)
(0.05780000,0.31864912) (0.05951250,0.32550668) (0.06125000,0.33238710) (0.06301250,0.33928912)
(0.06480000,0.34621152) (0.06661250,0.35315307) (0.06845000,0.36011255) (0.07031250,0.36708876)
(0.07220000,0.37408050) (0.07411250,0.38108659) (0.07605000,0.38810584) (0.07801250,0.39513710)
(0.08000000,0.40217919) (0.08201250,0.40923096) (0.08405000,0.41629127) (0.08611250,0.42335898)
(0.08820000,0.43043294) (0.09031250,0.43751204) (0.09245000,0.44459516) (0.09461250,0.45168117)
(0.09680000,0.45876897) (0.09901250,0.46585745) (0.10125000,0.47294552) (0.10351250,0.48003208)
(0.10580000,0.48711604) (0.10811250,0.49419631) (0.11045000,0.50127180) (0.11281250,0.50834145)
(0.11520000,0.51540418) (0.11761250,0.52245891) (0.12005000,0.52950457) (0.12251250,0.53654010)
(0.12500000,0.54356444) (0.12751250,0.55057653) (0.13005000,0.55757529) (0.13261250,0.56455969)
(0.13520000,0.57152866) (0.13781250,0.57848115) (0.14045000,0.58541611) (0.14311250,0.59233248)
(0.14580000,0.59922922) (0.14851250,0.60610528) (0.15125000,0.61295961) (0.15401250,0.61979116)
(0.15680000,0.62659888) (0.15961250,0.63338173) (0.16245000,0.64013865) (0.16531250,0.64686860)
(0.16820000,0.65357053) (0.17111250,0.66024339) (0.17405000,0.66688613) (0.17701250,0.67349770)
(0.18000000,0.68007705) (0.18301250,0.68662311) (0.18605000,0.69313484) (0.18911250,0.69961118)
(0.19220000,0.70605107) (0.19531250,0.71245344) (0.19845000,0.71881724) (0.20161250,0.72514140)
(0.20480000,0.73142484) (0.20801250,0.73766649) (0.21125000,0.74386529) (0.21451250,0.75002014)
(0.21780000,0.75612997) (0.22111250,0.76219370) (0.22445000,0.76821023) (0.22781250,0.77417847)
(0.23120000,0.78009731) (0.23461250,0.78596567) (0.23805000,0.79178243) (0.24151250,0.79754648)
(0.24500000,0.80325670) (0.24851250,0.80891197) (0.25205000,0.81451116) (0.25561250,0.82005314)
(0.25920000,0.82553676) (0.26281250,0.83096089) (0.26645000,0.83632436) (0.27011250,0.84162602)
(0.27380000,0.84686470) (0.27751250,0.85203924) (0.28125000,0.85714844) (0.28501250,0.86219112)
(0.28880000,0.86716608) (0.29261250,0.87207212) (0.29645000,0.87690802) (0.30031250,0.88167256)
(0.30420000,0.88636451) (0.30811250,0.89098264) (0.31205000,0.89552568) (0.31601250,0.89999237)
(0.32000000,0.90438146) (0.32401250,0.90869165) (0.32805000,0.91292165) (0.33211250,0.91707016)
(0.33620000,0.92113586) (0.34031250,0.92511743) (0.34445000,0.92901353) (0.34861250,0.93282279)
(0.35280000,0.93654386) (0.35701250,0.94017536) (0.36125000,0.94371589) (0.36551250,0.94716405)
(0.36980000,0.95051840) (0.37411250,0.95377752) (0.37845000,0.95693995) (0.38281250,0.96000421)
(0.38720000,0.96296882) (0.39161250,0.96583227) (0.39605000,0.96859305) (0.40051250,0.97124960)
(0.40500000,0.97380037) (0.40951250,0.97624378) (0.41405000,0.97857822) (0.41861250,0.98080208)
(0.42320000,0.98291372) (0.42781250,0.98491146) (0.43245000,0.98679361) (0.43711250,0.98855847)
(0.44180000,0.99020430) (0.44651250,0.99172933) (0.45125000,0.99313178) (0.45601250,0.99440983)
(0.46080000,0.99556164) (0.46561250,0.99658533) (0.47045000,0.99747900) (0.47531250,0.99824072)
(0.48020000,0.99886852) (0.48511250,0.99936039) (0.49005000,0.99971432) (0.49501250,0.99992822)
(0.50000000,1.00000000)};
\foreach \y/\col in {.5/commonink,1/rateink}
 \draw[draw=\col,fill=white,thick] (0,\y) circle[radius=2pt];
\fill (0,0) circle[radius=2pt];
\draw[rateink,<->] (.1,.737)--(.1,.997);
\node[left,text=rateink,fill=white,inner sep=1pt] at (.097,.864) {$0.2655$};
\node[text=commonink,fill=white,inner sep=1pt] at (.180,.942) {Coherent record};
\node[text=choiceink,fill=white,inner sep=1pt] at (.345,.51) {Classical record};
\draw[choiceink,->] (.34,.555)--(.30,.86);
\draw[commonink,->] (.165,.903)--(.145,.803);
\end{tikzpicture}
\caption{A noisy bit with both labels at $R$. In Fig.~\ref{fig:relay} both are at Alice. The dashed curve is the classical price in bits. The solid curve is the operational full-word price in qubits and equals the countable-memory formula. The dash-dotted line is the same formula restricted to finite sender memory. For every positive $p\le1/2$ that restriction costs one qubit. The arrow shows its excess at $p=0.1$. At $p=0$ all three minima are zero. The open circles indicate right limits.}
\label{fig:binary}
\end{figure}
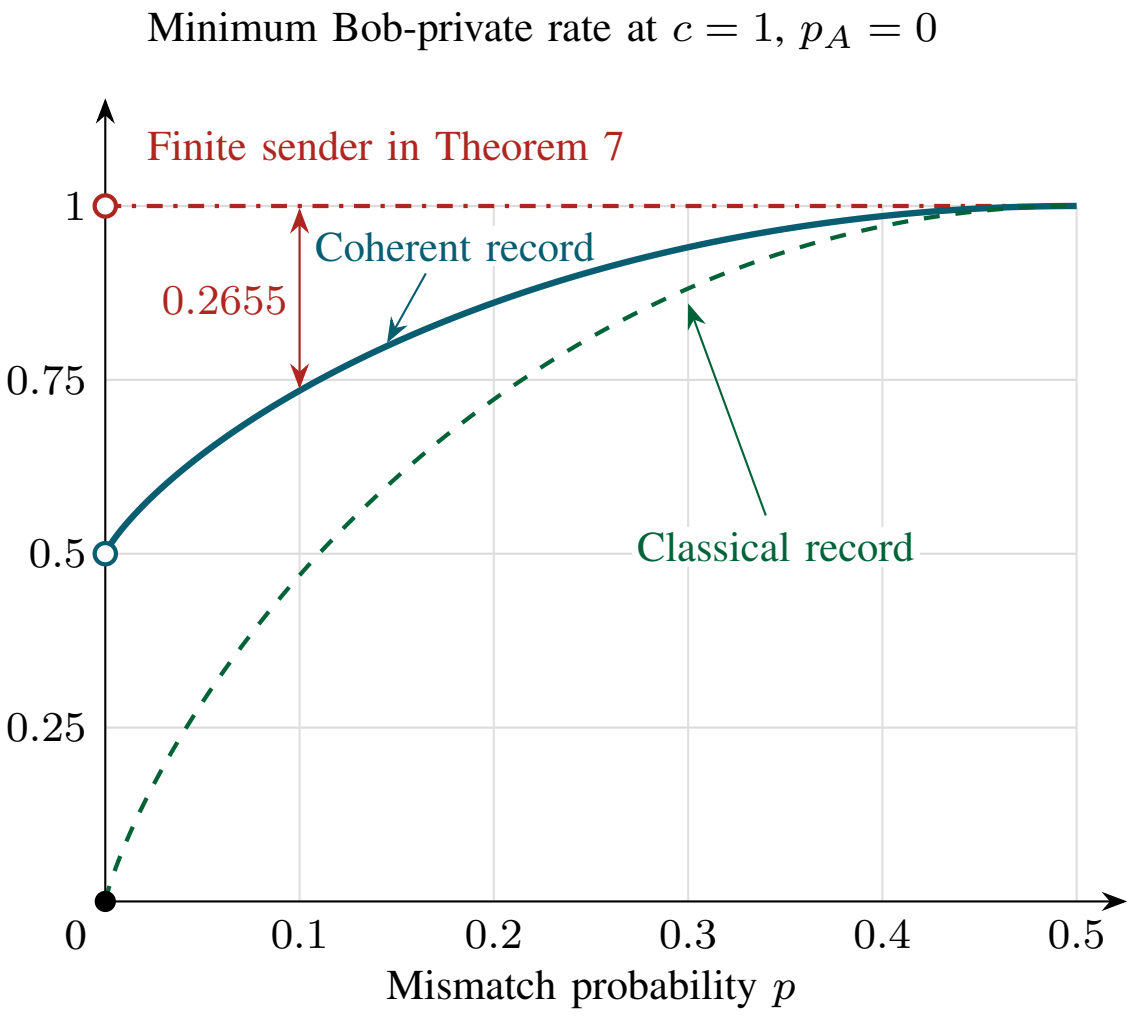

For a fair bit $X$ and $Y=X\oplus N$ with independent noise of
probability $0<p<1/2$, there is one component. At $c=1$ and
$p_A=0$, the classical choice $W=X$ costs Bob $h_2(p)$ bits.
The coherent record with $R$ holding both labels (Fig.~\ref{fig:binary}) costs him $(1+h_2(p))/2$ qubits. At $p=0.1$
these prices are $0.4690$ bits and $0.7345$ qubits per copy.
With $X$ known to Bob, the sender need only describe the noise. In the coherent task his
reconstruction must also preserve the phases between different
values of $Y$ at fixed $X$. For every positive crossover
probability up to $1/2$ the finite-sender restriction costs one
qubit. Its excess is $(1-h_2(p))/2$. At $p=1/4$ the operational
minimum is $0.90564$ qubits to five decimal places. As $p$
decreases to zero through positive values the excess tends to
half a qubit. At $p=0$ the shared component determines both
bits and all three private prices vanish.

\section{What may the first reader forward?}\label{sec:forward}
Alice receives $CP_A$ and decodes $A$ if selected. On Bob's
request she sends $C'$ to Bob, who decodes from $C'P_B$. Both
common hops have ceiling $c$. A passive relay acts on $C$ alone
when forwarding. This gives the delayed-choice switch region,
since Bob can absorb the channel $C\to C'$ into his decoder and
Alice can always forward $C$ unchanged. An active relay can
use both $C$ and $P_A$ to prepare $C'$. Only the requested output
must survive. All other resources and the full-word test are unchanged.

\subsection{The Price of the Second Hop}
For a classical reference label and quantum signals, write
\[
 \psi_{RB}=\sum_x p_x[x]\otimes\sigma_x,\qquad
 e=\inf_{m\ge1}\frac1m E_p(R^m:B^m)_{\psi^{\otimes m}} .
\]
Here $[x]$ is the projector on an orthogonal basis state. Alice's
target is the complementary marginal of the physical purification.
The quantity $e$ is the unassisted visible compression rate of this
ensemble~\cite{mixedcompression,hayashi}. In visible compression
the sender knows the label. In the relay, Alice can wait for
Bob's request before reading it.

\begin{proposition}\label{prop:active}
With $p_B=0$ the active relay region is exactly
\[
             c+p_A\ge H(X),\qquad c\ge e .
\]
\end{proposition}
\begin{IEEEproof}
Alice can read $X$ perfectly from her ideal output. Indeed the
purification has orthogonal Schmidt partners on $A$ for the
eigenvectors of $\psi_{RB}$ chosen within each label. Measuring
the reference for analysis, Fano's inequality and the Holevo bound
give the first cut. For the second, dilate Bob's reader and include
all its work on his side. The entanglement across this cut is
$S(C'P_B)\le nc+o(n)$. A Stinespring environment of dimension at
most $|C'P_B||B|^n$ suffices. By Uhlmann's theorem correct the
tested pair to its ideal marginal in a comparison purification,
padding the other side as needed. Continuity on Bob's side gives
$E_p(R^n:B^n)\le nc+o(n)$.

Conversely send $AB$ coherently to Alice by Schumacher compression
at $S(AB)=H(X)$, splitting the transmission over her two links.
On her request she keeps $A$. For Bob she changes the purification
of $R^m$ by an isometry on her systems to any split purification
of $\psi_{RB}^{\otimes m}$ with extra registers $R',B'$. She keeps
$R'$ and compresses $B^m B'$ across independent groups for the
second hop. Its entropy per group is $S(R^mR')$. Bob discards $B'$.
The two errors add by contractivity. At fixed $m$ send fewer than
$m$ leftover letters directly at vanishing extra rate. Optimizing
the split and $m$ proves sufficiency in closure.
\end{IEEEproof}

\subsection{A Noisy Bit with the Record at Alice}\label{sec:noise-relay}
Let $X$ be fair and $Y$ its copy through a binary symmetric channel
of crossover probability $0\le q\le1/2$. Write $P_{xy}=p(y|x)/2$.
In Theorem~\ref{thm:endpoint} and Fig.~\ref{fig:binary} the reference
holds both labels. Here Alice holds both, so the source is
\begin{equation}\label{eq:relay-source}
 |\psi_q\rangle=\sum_{x,y}\sqrt{P_{xy}}\,
        |x\rangle_R |x,y\rangle_A |y\rangle_B .
\end{equation}
Tracing out Alice gives the doubly symmetric binary source (DSBS)
$\rho_q=\sum_{x,y}P_{xy}[x]_R\otimes[y]_B$. To price the second
hop in Proposition~\ref{prop:active}, we evaluate the entanglement
of purification of this table.

\subsubsection{Purifying the binary table}
Let $E_{p,\alpha}$ be the infimum over purifications of the
R\'enyi entropy $(1-\alpha)^{-1}\log\operatorname{Tr}\omega^\alpha$
on one side of the cut. At orders $1$ and $\infty$ use $S(\omega)$
and $-\log\|\omega\|_\infty$, respectively. Write $H_\alpha$ for
the corresponding classical entropy.

\begin{proposition}[Strong additivity for the DSBS]\label{prop:dsbs-additivity}
For every finite-dimensional bipartite quantum state $\zeta$ and
$1\le\alpha\le\infty$, with $\lambda_\pm=\tfrac12\pm\sqrt{q(1-q)}$,
\begin{equation}\label{eq:dsbs-additivity}
 E_{p,\alpha}(\rho_q\otimes\zeta)
   =H_\alpha(\lambda_+,\lambda_-)+E_{p,\alpha}(\zeta).
\end{equation}
\end{proposition}

Negari and Baghali Khanian~\cite[Thms.~1 and~3]{negari} evaluate
the one-copy quantity for all classical two-qubit tables at every
order and prove additivity with finite classical partners for
$2\le\alpha\le\infty$. The symmetry of $\rho_q$ lets us adapt
their block argument to quantum partners down to order one, where
Baghali Khanian and Negari~\cite{wernerpre} report nonadditivity
for certain two-qubit Werner states.

\begin{IEEEproof}
Copying $x$ and $y$ into local purifying registers gives the
canonical purification of $\rho_q$. In the paired bases its
coefficient matrix is $(\sqrt{P_{xy}})_{xy}$, with squared singular
values $\lambda_\pm$. Tensoring with purifications of $\zeta$ gives
the upper bound.

For the reverse bound let $T$ be the coefficient matrix of any
purification of $\rho_q\otimes\zeta$ across the enlarged bipartition.
Fixing row label $x$ and column label $y$ gives a block that, divided
by $\sqrt{P_{xy}}$ when $P_{xy}>0$, purifies $\zeta$. Write $T=D+O$
for the diagonal and off-diagonal blocks. Changing signs on the
rows $x=1$ and columns $y=1$ gives $D-O$. Hence Hein\"avaara's
Hanner inequality for Schatten norms~\cite[Cor.~1.1]{hanner} gives
\begin{equation}\label{eq:dsbs-hanner}
 2\|T\|_s^s\le (d_s+o_s)^s+|d_s-o_s|^s,\qquad s\ge2,
\end{equation}
where $d_s=\|D\|_s$ and $o_s=\|O\|_s$. Zero padding allows rectangular
matrices. Put $a=\sqrt{1-q}$ and $b=\sqrt q$.

For $2<s=2\alpha<\infty$, each normalized block has Schatten
$s$-norm at most $g=2^{(1-\alpha)E_{p,\alpha}(\zeta)/s}$. The two
blocks of each parity have orthogonal row and column spaces, so
the $s$th powers of their norms add. Thus
\[
 d_s\le 2^{1/s-1/2}ag,\qquad o_s\le 2^{1/s-1/2}bg .
\]
The right side of~\eqref{eq:dsbs-hanner} is nondecreasing in each
argument. Since $(a\pm b)^2=2\lambda_\pm$, substitution gives
\[
 \operatorname{Tr}[(TT^\dagger)^\alpha]=\|T\|_s^s
    \le g^s(\lambda_+^\alpha+\lambda_-^\alpha).
\]
Taking logarithms and dividing by $1-\alpha<0$ proves the lower
bound. At order $\infty$ the same block decomposition gives
$\|T\|_\infty\le d_\infty+o_\infty
 \le\sqrt{\lambda_+}\,2^{-E_{p,\infty}(\zeta)/2}$.

At order one differentiate~\eqref{eq:dsbs-hanner} from the right
at $s=2$, where equality holds, keeping the purification fixed.
For nonzero $V$ put $S_V=S(VV^\dagger/\|V\|_2^2)$. Then
\[
 \left.\frac{d}{ds}\|V\|_s\right|_{s=2}
 =-\tfrac14(\ln 2)\|V\|_2 S_V .
\]
Using $d_2=a$, $o_2=b$ and $(a\pm b)^2=2\lambda_\pm$ yields
\[
 S(TT^\dagger)\ge a^2 S_D+b^2 S_O+h_2(\lambda_-)-1 ,
\]
with zero-weight terms omitted. Within each occupied parity the
normalized marginal is an equal mixture of two orthogonal block
marginals, so its entropy is at least $1+E_p(\zeta)$. Taking the
infimum proves~\eqref{eq:dsbs-additivity} at $\alpha=1$.
\end{IEEEproof}

\subsubsection{Active relay and switch}
The incoming rate $c+p_A=1$ just suffices to convey the Schmidt
index to Alice. We ask how much of this qubit can go privately.

\begin{proposition}\label{prop:noise-relay}
Fix $c+p_A=1$ and $p_B=0$ for~\eqref{eq:relay-source}. For
$0\le q<1/2$ the minimum common rates are
\begin{align*}
 c_{\rm relay}&=h_2\bigl(\tfrac12-\sqrt{q(1-q)}\bigr),\\
 c_{\rm switch}&=1\quad\text{with or without omissions}.
\end{align*}
At $q=1/2$ all three minima are zero.
\end{proposition}
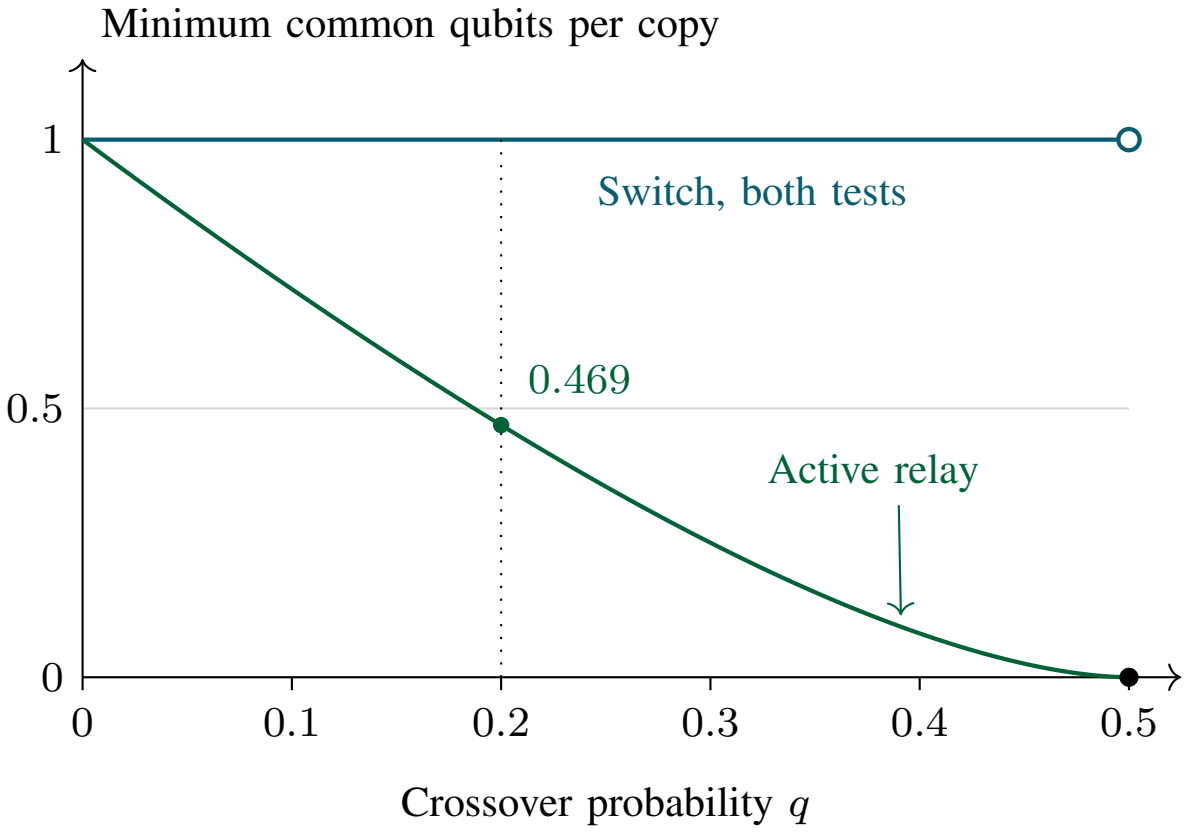
\begin{figure}[t]
\centering
\begin{tikzpicture}[x=5.45in,y=1.40in,font=\footnotesize]
\foreach \y in {0,.5,1}{
 \draw[black!15] (0,\y)--(.5,\y);
 \node[left] at (0,\y) {\pgfmathprintnumber{\y}};}
\draw[->] (0,0)--(.525,0);
\draw[->] (0,0)--(0,1.15);
\foreach \x in {0,.1,.2,.3,.4,.5}{
 \draw (\x,0)--++(0,-.024) node[below] {\pgfmathprintnumber{\x}};}
\node[anchor=west] at (0,1.21) {Minimum common qubits per copy};
\node at (.25,-.24) {Crossover probability $q$};
\draw[thick,commonink] (0,1)--(.5,1);
\draw[thick,choiceink] plot coordinates {(0.00000,1.0000000) (0.00250,0.9927925) (0.00500,0.9855972) (0.00750,0.9784140) (0.01000,0.9712431) (0.01250,0.9640844) (0.01500,0.9569382) (0.01750,0.9498044) (0.02000,0.9426832) (0.02250,0.9355746) (0.02500,0.9284787) (0.02750,0.9213956) (0.03000,0.9143253) (0.03250,0.9072680) (0.03500,0.9002236) (0.03750,0.8931924) (0.04000,0.8861744) (0.04250,0.8791697) (0.04500,0.8721783) (0.04750,0.8652003) (0.05000,0.8582359) (0.05250,0.8512851) (0.05500,0.8443479) (0.05750,0.8374246) (0.06000,0.8305151) (0.06250,0.8236196) (0.06500,0.8167382) (0.06750,0.8098709) (0.07000,0.8030179) (0.07250,0.7961792) (0.07500,0.7893550) (0.07750,0.7825452) (0.08000,0.7757501) (0.08250,0.7689698) (0.08500,0.7622042) (0.08750,0.7554536) (0.09000,0.7487181) (0.09250,0.7419976) (0.09500,0.7352924) (0.09750,0.7286025) (0.10000,0.7219281) (0.10250,0.7152692) (0.10500,0.7086260) (0.10750,0.7019986) (0.11000,0.6953870) (0.11250,0.6887915) (0.11500,0.6822120) (0.11750,0.6756488) (0.12000,0.6691019) (0.12250,0.6625714) (0.12500,0.6560576) (0.12750,0.6495604) (0.13000,0.6430800) (0.13250,0.6366166) (0.13500,0.6301702) (0.13750,0.6237410) (0.14000,0.6173292) (0.14250,0.6109348) (0.14500,0.6045579) (0.14750,0.5981987) (0.15000,0.5918574) (0.15250,0.5855341) (0.15500,0.5792288) (0.15750,0.5729418) (0.16000,0.5666732) (0.16250,0.5604231) (0.16500,0.5541916) (0.16750,0.5479790) (0.17000,0.5417853) (0.17250,0.5356107) (0.17500,0.5294554) (0.17750,0.5233195) (0.18000,0.5172032) (0.18250,0.5111065) (0.18500,0.5050298) (0.18750,0.4989730) (0.19000,0.4929365) (0.19250,0.4869203) (0.19500,0.4809247) (0.19750,0.4749497) (0.20000,0.4689956) (0.20250,0.4630625) (0.20500,0.4571507) (0.20750,0.4512602) (0.21000,0.4453913) (0.21250,0.4395442) (0.21500,0.4337190) (0.21750,0.4279159) (0.22000,0.4221351) (0.22250,0.4163768) (0.22500,0.4106412) (0.22750,0.4049286) (0.23000,0.3992390) (0.23250,0.3935727) (0.23500,0.3879299) (0.23750,0.3823109) (0.24000,0.3767157) (0.24250,0.3711448) (0.24500,0.3655982) (0.24750,0.3600761) (0.25000,0.3545789) (0.25250,0.3491067) (0.25500,0.3436598) (0.25750,0.3382384) (0.26000,0.3328428) (0.26250,0.3274731) (0.26500,0.3221297) (0.26750,0.3168128) (0.27000,0.3115226) (0.27250,0.3062594) (0.27500,0.3010235) (0.27750,0.2958151) (0.28000,0.2906345) (0.28250,0.2854820) (0.28500,0.2803578) (0.28750,0.2752623) (0.29000,0.2701958) (0.29250,0.2651585) (0.29500,0.2601507) (0.29750,0.2551727) (0.30000,0.2502249) (0.30250,0.2453076) (0.30500,0.2404210) (0.30750,0.2355656) (0.31000,0.2307416) (0.31250,0.2259494) (0.31500,0.2211893) (0.31750,0.2164617) (0.32000,0.2117670) (0.32250,0.2071055) (0.32500,0.2024776) (0.32750,0.1978836) (0.33000,0.1933240) (0.33250,0.1887991) (0.33500,0.1843094) (0.33750,0.1798552) (0.34000,0.1754371) (0.34250,0.1710553) (0.34500,0.1667104) (0.34750,0.1624028) (0.35000,0.1581329) (0.35250,0.1539013) (0.35500,0.1497084) (0.35750,0.1455546) (0.36000,0.1414405) (0.36250,0.1373667) (0.36500,0.1333335) (0.36750,0.1293416) (0.37000,0.1253915) (0.37250,0.1214837) (0.37500,0.1176189) (0.37750,0.1137976) (0.38000,0.1100204) (0.38250,0.1062879) (0.38500,0.1026008) (0.38750,0.0989598) (0.39000,0.0953654) (0.39250,0.0918184) (0.39500,0.0883195) (0.39750,0.0848694) (0.40000,0.0814689) (0.40250,0.0781187) (0.40500,0.0748197) (0.40750,0.0715726) (0.41000,0.0683783) (0.41250,0.0652376) (0.41500,0.0621515) (0.41750,0.0591209) (0.42000,0.0561468) (0.42250,0.0532301) (0.42500,0.0503719) (0.42750,0.0475733) (0.43000,0.0448354) (0.43250,0.0421593) (0.43500,0.0395462) (0.43750,0.0369974) (0.44000,0.0345142) (0.44250,0.0320981) (0.44500,0.0297503) (0.44750,0.0274725) (0.45000,0.0252661) (0.45250,0.0231330) (0.45500,0.0210747) (0.45750,0.0190933) (0.46000,0.0171906) (0.46250,0.0153689) (0.46500,0.0136302) (0.46750,0.0119771) (0.47000,0.0104121) (0.47250,0.0089380) (0.47500,0.0075580) (0.47750,0.0062753) (0.48000,0.0050939) (0.48250,0.0040177) (0.48500,0.0030517) (0.48750,0.0022013) (0.49000,0.0014732) (0.49250,0.0008753) (0.49500,0.0004183) (0.49750,0.0001171) (0.50000,0.0000000)};
\draw[dotted] (.2,0)--(.2,1);
\fill[choiceink] (.2,.468996) circle[radius=1.55pt];
\node[right,choiceink] at (.204,.554) {$0.469$};
\node[commonink] at (.32,.90) {Switch, both tests};
\node[choiceink] at (.378,.38) {Active relay};
\draw[choiceink,->] (.39,.32)--(.391,.115);
\draw[commonink,thick,fill=white] (.5,1) circle[radius=2pt];
\fill (.5,0) circle[radius=1.8pt];
\end{tikzpicture}
\caption{Alice holds both labels in~\eqref{eq:relay-source}.
At $c+p_A=1$ and $p_B=0$ the passive relay has the switch cost.
An active relay can use Alice's private qubits after Bob is selected.
At $q=1/5$ this saves $0.531$ common qubits per copy.}
\label{fig:relay}
\end{figure}

\begin{IEEEproof}
Iterating~\eqref{eq:dsbs-additivity} at order one gives
$e=h_2(\lambda_-)$ in Proposition~\ref{prop:active}. To attain
the relay curve in Fig.~\ref{fig:relay}, Alice reads $x$ only on
Bob's request and sends compressed qubits
$\sum_y\sqrt{p(y|x)}|y\rangle$. Their average has spectrum
$\lambda_\pm$, as in Horodecki's two-state purification bound
\cite[preprint, Eq.~(19)]{horobound}. Bob measures in the bit basis.

For the switch, sending the Schmidt qubit in common always suffices.
At $q=1/2$ Bob can prepare his state locally and Alice receives
the qubit privately. At $q=0$ Bob must predict the fair reference
bits with vanishing mean error even with omissions. Fano's inequality
and the Holevo bound give $c+p_B\ge1$.

\emph{Switch converse for $0<q<1/2$.}
Fill omissions locally with a fixed pure output. On either arm the
mean site error vanishes and the tested word has total correlation
$o(n)$. Indeed, by~\eqref{eq:omit} its retained entropy conditioned
on the mask agrees with the ideal value up to $o(n)$ on average.
Araki--Lieb costs at most $\mathbb E|S|\log|R|$ for the omitted
references. Use concavity for the word and continuity for its sites.

Let $F$ be the encoder environment and $D_0=P_B F$. Measure $R^n$
in its bit basis for analysis, obtaining $X^n$. Alice can predict
each bit with vanishing mean error. By Fano and purity given $X^n$,
\[
 n+o(n)\ge S(CP_A)=n+S(D_0|X^n)-o(n).
\]
Thus $S(D_0|X^n)=o(n)$. We show that even $S(D_0)=o(n)$.

Measuring only the $y$ indices at Alice gives $Y^n$. Given $y$,
the ideal pair of the reference and Alice's remaining bit is pure.
By site continuity and conditional subadditivity the entropy of
these pairs given $Y^n$ is $o(n)$. Twice this entropy bounds
$I(X^n:D_0|Y^n)$ by data processing. Also
$I(Y^n:D_0|X^n)\le S(D_0|X^n)=o(n)$.

Put $Z_i=(X_i,Y_i)$ and $U_i=D_0Z^{i-1}$. Local processing gives
$\Delta=\sum_i H(Z_i)-H(Z^n)=o(n)$. By the chain rule,
\[
 \sum_i I(X_i:U_i|Y_i)
 \le \Delta+I(X^n:D_0|Y^n)=o(n),
\]
since one can condition the subtracted entropies on all of $Y^n$.
The same bound holds with $X,Y$ exchanged. Outside a vanishing
fraction of sites, both conditional informations tend to zero and
all four cell probabilities are bounded below at fixed $q$.
Pinsker's inequality makes the conditional states of $U_i$ close
along each row and column, hence all close. Continuity on the bit,
independence and the chain rule give
\[
 I(X^n:D_0)\le\sum_i I(X_i:U_i)=o(n).
\]
It follows that $S(D_0)=o(n)$ and $S(F)\le S(D_0)+S(P_B)=o(n)$.

Dilate Bob's reader to $\widehat B^n J$ and put $s=h_2(q)$.
Purity before the reference measurement and the word entropy give
\begin{align*}
 S(\widehat B^n J)&=S(CP_B)\le nc+o(n),\\
 S(P_A F J)&=S(R^n\widehat B^n)=n(1+s)+o(n).
\end{align*}
Since $p_A=1-c$, we get $S(J)\ge n(c+s)-o(n)$. For a uniform
independent site $i$ put $L=(i,J,\widehat B^{i-1})$, $X=X_i$
and $B_*=\widehat B_i$. After reading the reference,
$S(B_*|X)=s+o(1)$ by the site test and
$S(B_*|L)=S(\widehat B^n|J)/n\le-s+o(1)$ by the chain rule.

\emph{Why the switch must convey the bit.}
Let $E$ purify $XB_*L$. By duality,
\[
 0\le I(B_*:E|X)=S(B_*|X)+S(B_*|L)=o(1).
\]
Recovery~\cite{fawzi} gives a channel $X\to XE$ reconstructing
$B_*XE$ from $XB_*$ to vanishing trace error. Measuring the output
label gives a transition matrix $K$ with columns indexed by the
input bit. Measuring $B_*$ in the bit basis for comparison, the
site test and recovery imply
\[
 KP=P+o(1),\qquad \det P=(1-2q)/4>0 .
\]
Thus $K$ tends to the identity for fixed $q$. A purification
of the recovered state can keep a copy of the classical input bit,
which agrees with the measured output with probability $1-o(1)$.
Uhlmann's theorem transfers this guess to a measurement on the
original purifier $L$ with vanishing loss. Hence $I(X:L)\ge1-o(1)$.
Independence, data processing and the Holevo bound give
\[
 nI(X:L)\le I(X^n:\widehat B^n J)
          \le S(\widehat B^n J)\le nc+o(n).
\]
This forces $c=1$.
\end{IEEEproof}

\section{Discussion}
A classical auxiliary performs two jobs. It specifies the description both receivers can use, and its joint law with the source determines how much each private link can save. The quantum networks separate these jobs. For a copied classical message, independent entanglement assistance lets the sender reallocate classical correction bits. For serial access, the useful quantity is the price of a split evaluated with its history. For delayed choice, both readings must be possible on the same preparation, even though only one will be performed.

Resource assumptions matter even for one receiver. In visible compression the sender knows a classical label. With free shared randomness~\cite{wintervisible}, the Koashi--Imoto decomposition~\cite{nondisturb} determines when the Holevo rate suffices~\cite{visible}. The relay in Section~\ref{sec:forward} has no such randomness. In Section~\ref{sec:steep-delay}, the classical label describes the requested marginal. The encoder receives the physical pair $AB$, with its coherence intact. Reading the label at the start can change what the sender can accomplish. Likewise, erasing a classical record can improve a mixed-memory objective for communication-limited entanglement distillation~\cite{forgetting}. In our model, any proposed erasure must leave the same preparation usable for both requests.

For the classical information bottleneck, an approximate alphabet bound can depend only on the relevance alphabet and the desired accuracy~\cite{hirche}. For the Blackwell channel, the sender and second summary alphabets in the classical construction with independent labels must both grow as $2R_1+R_2$ approaches its maximum~\cite[Thm.~3]{saleksmith}. That restriction gives no lower bound on the quantum memories here. Our serial summary has to update and return consistently. Even preserving correlations with a small reference can require large quantum memory~\cite{incompressible}. The optimization here is free to replace a given memory by another preparation at the same rates. A lower bound for compressing one prescribed state therefore leaves the optimized dimension question open.

Theorems~\ref{thm:dynamic} and~\ref{thm:move} both evaluate the prices on one step. In the serial formula each trial uses a finite memory with a stationary density. In the complete-word formula an infinite memory can keep moving through mutually orthogonal sectors. Proposition~\ref{prop:finite-record} rules out restricting that particular formula to finite generator memories. It leaves room for a different finite auxiliary and does not place a lower bound on the workspace of every physical code.

One candidate is the stationary test for announced omissions. The question is whether $\mathcal D=\mathcal L$. By Theorem~\ref{thm:delayed} it is equivalent to removing independent announced erasures as their probability tends to zero. At every fixed $t>0$ the ideal word has at least one blank with probability $1-(1-t)^n$. Letting $n$ grow first therefore gives no approximation to a complete word by itself. The problem is to construct a single reliable preparation with the same limiting prices. A proof could change the preparation entirely.

\appendices

\section{Matching the fluctuations of quantum outputs}\label{app:fock}

Fix one finite packet and let its repetition count $N$ grow. We will
change the fluctuations of the repeated packet while preserving
its limiting entropy per copy. For the common encoder we also
need two constructions to agree in trace norm on a whole output
word. Equal Gaussian limits alone give no such guarantee for
arbitrary sequences. Here we align the purifications of the base
output state to represent both words by fixed densities on one
Fock space.
This lets us test the two words against observables that vary with
$N$. Related Gaussian experiments appear in quantum local
asymptotic normality~\cite{kahn}.

For a density $y$ on $Y$, let $V_y$ be the real space of Hermitian
$U$ with $\operatorname{Tr}yU=0$. Write
$M_y(U,V)=\operatorname{Tr}yUV$, with sesquilinear extension to the
complexification. Its imaginary part records the commutator.

\begin{lemma}[Matching outputs]\label{lem:fock}
Let $y$ be faithful and $D_y$ a real symmetric form on $V_y$ such
that $M_y+D_y$ is strictly positive definite on the complexification.
There are permutation-invariant states $y_N$ on $Y^{\otimes N}$
with the following properties. For any fixed channel
$\mathcal L:Y\to O$, put $x=\mathcal L(y)$ and
$x_N=\mathcal L^{\otimes N}(y_N)$. Then
\begin{gather}
 (x_N)_1\longrightarrow x,\qquad S(x_N)/N\longrightarrow S(x),
 \label{eq:fock-rate}\\
 \operatorname{Tr}\bigl[x_N(e^{iB/\sqrt N})^{\otimes N}\bigr]
 \longrightarrow \exp\bigl(-Q(B)/2\bigr)
 \label{eq:fock-cf}
\end{gather}
for every $B\in V_x$, where
\[
 Q(B)=M_x(B,B)+D_y(\mathcal L^*B,\mathcal L^*B).
\]
Here $\mathcal L^*$ is the adjoint for the trace pairing.
If two applications of this construction, possibly with different
inputs and channels, have the same faithful $x$ and the same $Q$,
their output states satisfy $\|x_N-\widetilde x_N\|_1\to0$.
\end{lemma}

\begin{IEEEproof}
\emph{Embedding in a symmetric tensor power.}
Purify $y$ by a unit vector $v$ on $J=Y\otimes D$, and set
$K=v^\perp$. Use inner products conjugate linear in the first
argument. In the bosonic Fock space
$\mathcal F(K)=\bigoplus_{m\ge0}\operatorname{Sym}^m K$, define
$I_N$ on degrees $m\le N$ by adjoining $N-m$ copies of $v$ and
symmetrizing isometrically. Equivalently, complete each normalized
occupation vector by the missing occupation of $v$. Put $I_N=0$
on degrees above $N$. Its range is $\operatorname{Sym}^N J$.
For a fixed density $\rho$ on $\mathcal F(K)$, define
\begin{equation}\label{eq:fock-sequence}
 y_N=\operatorname{Tr}_{D^N}
       \frac{I_N\rho I_N^*}{\operatorname{Tr}(I_N\rho I_N^*)}.
\end{equation}
Let $P_{\le j}$ project onto degrees through $j$ and put
$p_j=\operatorname{Tr}(\rho P_{\le j})$. The denominator is
$p_N\rightarrow1$. Fill any undefined terms with $y^{\otimes N}$.
The symmetric range of $I_N$ ensures permutation invariance
after tracing out $D^N$.

The exponential vectors $f(z)=\bigoplus_{m\ge0}z^{\otimes m}/\sqrt{m!}$
span a dense subspace by their power series. The strongly
continuous Weyl unitaries satisfy
\begin{align*}
 W(u) f(z)&=e^{-\|u\|^2/2-\langle u,z\rangle} f(z+u),\\
 W(u)W(w)&=e^{-i\operatorname{Im}\langle u,w\rangle}W(u+w).
\end{align*}
For Hermitian $T$ on $J$ with $\langle v,Tv\rangle=0$ we have
\begin{equation}\label{eq:fock-weyl}
 I_N^*(e^{iT/\sqrt N})^{\otimes N}I_N\longrightarrow W(iTv)
\end{equation}
strongly, also for adjoints. Indeed the pullback of
$(v+z/\sqrt N)^{\otimes N}$ tends in norm to $f(z)$ since the
degree-$m$ coefficient relative to $f(z)$ is
$\sqrt{N!/((N-m)!\,N^m)}$ for $m\le N$. The matrix element between
two such product vectors, with arguments $a,z$, is the $N$th
power of
\[
 1+\frac{\langle a,z\rangle+\langle a,u\rangle
       -\langle u,z\rangle-\|u\|^2/2}{N}+O(N^{-3/2}),
\]
where $u=iTv$. The limit is $\langle f(a),W(u)f(z)\rangle$.
This gives weak operator convergence by density and contractivity.
The limit is unitary, so convergence is strong. Replace $T$ by
$-T$ for adjoints.

\emph{Choosing the fluctuations.}
The real map $U\mapsto i(U\otimes I)v$ on $V_y$ is injective by
faithfulness and has Gram form $M_y$. On a real basis of its
image prescribe the Gram matrix $M_y+D_y$. Complete the basis
over the reals to all of $K$, retaining the imaginary part of
the original inner product on every pair of basis vectors.
Take the new real cross entries zero and the new real diagonal
large enough for strict positivity by the Schur complement.
Realizing this matrix by vectors in a finite complex space $K_0$
gives a real-linear map $T_0:K\to K_0$ preserving
$\operatorname{Im}\langle\cdot,\cdot\rangle$.

The Weyl representation on $\mathcal F(K)$ is irreducible.
Indeed, if a bounded $A$ commutes with all $W(u)$, then
\[
 \langle f(u),Af(u)\rangle
 =e^{\|u\|^2}\langle f(0),Af(0)\rangle .
\]
Comparing coefficients in $u,\bar u$ shows that $A$ is scalar.
On the full real space underlying $K$ the symplectic form is
nondegenerate. Both $W(u)$ and $W(T_0u)$ are strongly continuous
with the same Weyl multiplier. The finite-mode Stone--von Neumann
theorem with multiplicity~\cite[Ch.~1]{folland} therefore identifies
$W(T_0u)$ with $W(u)$ tensored with an identity. Transport the vacuum on
$\mathcal F(K_0)$ and trace out the multiplicity space. The
resulting density $\rho$ satisfies
\[
 \operatorname{Tr}\rho W\bigl(i(U\otimes I)v\bigr)
 =\exp\bigl(-(M_y+D_y)(U,U)/2\bigr).
\]
For $K=0$ use the scalar vacuum.

\emph{Passing through the channel.}
Tensor a dilation isometry for $\mathcal L$ with $I_D$ to obtain
$S$, retaining $D$ in the work system. Put $v'=Sv$ and write
$I_{N,v}$ for the embedding in \eqref{eq:fock-sequence}.
The occupation basis gives
\[
 S^{\otimes N}I_{N,v}=I_{N,v'}\Gamma(S|_K),
\]
where $\Gamma$ takes the direct sum of symmetric tensor powers.
Thus the output has the same representation with base vector
$v'$ and a fixed Fock density $\sigma=\Gamma(S|_K)\rho\Gamma(S|_K)^*$.
The added modes are in the vacuum and the cutoff masses are unchanged.

For $B\in V_x$ put $u_B=i(B\otimes I)v'$. Its projection onto
$SJ$ is $S i(\mathcal L^*B\otimes I)v$ by the dilation identity.
The perpendicular component has squared norm
$M_x(B,B)-M_y(\mathcal L^*B,\mathcal L^*B)$. Weyl operators
factor over orthogonal modes, as seen on exponential vectors.
The vacuum contributes the exponential of minus half this squared
norm. Thus \eqref{eq:fock-weyl} and $p_N\to1$ give
\[
 \lim_N\operatorname{Tr}\bigl[x_N(e^{iB/\sqrt N})^{\otimes N}\bigr]
 =\operatorname{Tr}\sigma W(u_B)
 =e^{-Q(B)/2}.
\]
Only the \emph{change} $D_y$ pulls back along the channel.

\emph{Comparing words on one space.}
Suppose the two constructions have the same faithful $x$ and
the same $Q$. Embed the work systems in a common finite space
$D'$ and align the two purifications of $x$ by a unitary on $D'$.
These fixed work isometries leave the output words unchanged.
By the same embedding identity, both words now use the same
$v'\in J'=O\otimes D'$, the same $I_N=I_{N,v'}$, and fixed
densities $\sigma,\widetilde\sigma$ on $\mathcal F(K')$ with
$K'=(v')^\perp$. Equality of $Q$ gives
\[
 \operatorname{Tr}[(\sigma-\widetilde\sigma) W(u_B)]=0
 \qquad (B\in V_x).
\]

Take arbitrary Hermitian contractions $A_N$ on $O^{\otimes N}$
and set $Z_N=I_N^*(A_N\otimes I)I_N$. By \eqref{eq:fock-sequence},
\begin{align*}
 \operatorname{Tr}[(x_N-\widetilde x_N)A_N]
 &=\frac{\operatorname{Tr}\sigma Z_N}{p_N}
   -\frac{\operatorname{Tr}\widetilde\sigma Z_N}{\widetilde p_N}\\
 &=\operatorname{Tr}[(\sigma-\widetilde\sigma)Z_N]+o(1).
\end{align*}
The error is uniform since both cutoff masses tend to one and
$\|Z_N\|\le1$. Every subsequence admits a further subsequence
converging in the weak operator topology to a contraction $Z$,
by a diagonal argument on a countable dense set. Along it the
last trace converges to $\operatorname{Tr}[(\sigma-\widetilde\sigma)Z]$.
Indeed, finite-rank pairings converge by definition, and trace
norm approximation controls the remainder uniformly. It therefore
suffices to place each such $Z$ in the von Neumann algebra
generated by the $W(u_B)$.

\emph{Commutation with work rotations.}
For Hermitian $T$ on $D'$ centered in the work marginal of $v'$,
set $w_T=i(I\otimes T)v'$ and
\[
 R_N=(I\otimes e^{iT/\sqrt N})^{\otimes N},
 \qquad C_N=I_N^*R_NI_N.
\]
The work rotation $R_N$ commutes with $A_N\otimes I$ and, as a
tensor power, with the symmetric projection $I_NI_N^*$. Hence
\[
 Z_N C_N=I_N^*(A_N\otimes I)R_N I_N=C_N Z_N .
\]
This holds even when $A_N\otimes I$ moves vectors out of the
symmetric subspace. By \eqref{eq:fock-weyl}, $C_N$ and $C_N^*$
converge strongly to $W(w_T)$ and its adjoint. For fixed vectors
$a,z$ we can therefore pass to the chosen subsequence in
\[
 \langle a,Z_N C_N z\rangle=\langle C_N^*a,Z_N z\rangle .
\]
Uniform boundedness of $Z_N$ controls the errors in replacing
$C_N z$ and $C_N^*a$ by their limits. Weak operator convergence
then gives $ZW(w_T)=W(w_T)Z$ for every such $T$.

\emph{Identifying the commutant.}
Let $U$ and $V$ be the real subspaces of $K'$ swept out by
$u_B$ and $w_T$, respectively. They are orthogonal for the
symplectic form $\operatorname{Im}\langle\cdot,\cdot\rangle$
since the output and work observables commute. Write $o=\dim O$
and $d=\dim D'$. Faithfulness gives Schmidt rank $o$ for $v'$.
Thus $B\mapsto u_B$ is injective, while the kernel of
$T\mapsto w_T$ consists of Hermitians supported on the unused
$d-o$ work dimensions. Accounting for centering gives
\[
 \dim_{\mathbb R}U=o^2-1,\qquad
 \dim_{\mathbb R}V=d^2-(d-o)^2-1 .
\]
Their sum is $2(od-1)=\dim_{\mathbb R}K'$. Nondegeneracy of
the ambient form gives $V=U^{\perp_{\rm sp}}$.

Write $\mathcal M(E)$ for the von Neumann algebra generated by
the Weyl operators with arguments in a real subspace $E$.
We claim $\mathcal M(V)'=\mathcal M(U)$ even when the form
restricted to $U$ is degenerate. Split off the complete canonical
pairs in $U$. Its remaining directions span $U\cap V$. Extend
a basis of these directions to canonical pairs in the symplectic
complement of the first pairs, then complete the symplectic basis.
Thus $U$ consists of the first pairs and the middle position
directions. Its symplectic complement $V$ consists of the same positions
and the last pairs.

In the Schr\"odinger representation for these coordinates,
complete pairs generate all bounded operators on their factor by
irreducibility. The middle positions generate the maximal abelian
multiplication algebra $\mathcal A$ by the spectral theorem.
Writing $\mathcal B_j$ for all bounded operators on factor $j$,
we have
\begin{align*}
 \mathcal M(U)&=\mathcal B_1\bar\otimes\mathcal A\bar\otimes I,\\
 \mathcal M(V)&=I\bar\otimes\mathcal A\bar\otimes\mathcal B_3 .
\end{align*}
Any operator in $\mathcal M(V)'$ commutes with the matrix
units on the last factor, so it has the form $F\otimes I$.
The entries of $F$ in a basis of the first factor commute with
$\mathcal A$ and hence belong to $\mathcal A$. Compressing on
the first factor to increasing finite spans of this basis thus
gives operators in $\mathcal M(U)$ converging strongly to
$F\otimes I$. The reverse inclusion follows from symplectic
orthogonality, proving the claim.

\emph{Concluding trace norm convergence.}
The Weyl relations make the linear span of the $W(u_B)$ a
unital $*$-algebra. Its ultraweak closure is $\mathcal M(U)$.
The two fixed densities define normal functionals, so their
agreement on this span extends to $\mathcal M(U)$. In particular
they agree on every limit $Z$ above, since $Z\in\mathcal M(V)'$.
Take $A_N=\operatorname{sgn}(x_N-\widetilde x_N)$. Every
subsequence of $\|x_N-\widetilde x_N\|_1$ thus has a further
subsequence tending to zero, proving the assertion.

\emph{Entropy.}
First truncate $\rho$ at a fixed degree $k$ with $p_k>0$ and
normalize. Denote the output by $x_N^{(k)}$. By symmetry
the probability of leaving the base ray at one position is at
most $k/N$, so the output marginal tends to $x$. Each pure
component before discarding work is a superposition of at most
$m_N=O_k(N^k)$ product basis vectors with at most $k$ factors
different from $v$. By Cauchy--Schwarz its density is bounded
above by $m_N$ times the mixture with squared amplitude weights.
Each exceptional input marginal is bounded above by
$\lambda_{\min}(y)^{-1}y$. Applying the channel and averaging gives
\[
 x_N^{(k)}\le m_N\lambda_{\min}(y)^{-k}x^{\otimes N}.
\]
Write $A=x_N^{(k)}$ and $B$ for the upper bound. By operator
monotonicity, $\log(A+\epsilon I)\le\log(B+\epsilon I)$. Trace
against $A$ and let $\epsilon\rightarrow0$ on the support of
$B$ to obtain $D(A\|x^{\otimes N})=O_k(\log N)$. By symmetry,
\[
 \frac{S(A)}N=-\operatorname{Tr} A_1\log x
              -\frac{D(A\|x^{\otimes N})}N \longrightarrow S(x),
\]
with $\log x$ taken on the occupied space even for singular $x$.

For $N\ge k$, projecting a purification of the normalized embedded
state onto degrees through $k$ succeeds with probability $p_k/p_N$.
Consequently
\[
 \tfrac12\|x_N-x_N^{(k)}\|_1
 \le\sqrt{1-p_k/p_N}\le\sqrt{1-p_k}.
\]
The same bound holds for the one-site marginals. Entropy
continuity bounds the error per copy by
$\sqrt{1-p_k}\log\dim O+o(1)$. Letting $k$ grow proves both
limits in \eqref{eq:fock-rate}.
\end{IEEEproof}

\section{Two readouts from one preparation}\label{app:cov}

When reader $i$ receives $CP_i$, the systems $R^b G P_j$ stay
outside that reader's control. We call their joint marginal the
\emph{panel} for $i$. Both panels must come from the same preparation.
We show how to preserve this constraint to vanishing trace error
while correcting the fluctuations of both readouts.

Let the two target states $\theta_i$ on $RX_i$ have common reference
marginal $r$. Restrict $R$ to its occupied space. Set
$H_i=\operatorname{supp}\theta_i$ and let $N_i$ embed an operator
on $H_i$ in $RX_i$ and trace out $X_i$. For packet length $b$ and
$j\ne i$, use the maps
\[
 T_i=\operatorname{Tr}_{P_i},\qquad
 L_i=N_i^{\otimes b}\otimes\operatorname{id}_{GP_j}.
\]
They take states on $R^bGP_AP_B$ and $H_i^{\otimes b}GP_j$,
respectively, to the same panel space.

\begin{lemma}[Matching two panels]\label{lem:cov}
Suppose each $N_i$ maps onto the real space of Hermitian
operators on $R$. Along an unbounded sequence of $b$, suppose
there are states $w,e_A,e_B$ in the indicated domains with
$\log\dim(GP_AP_B)=O(b)$ and
\[
 x_i:=T_i(w)=L_i(e_i).
\]
Write $h_i$ for the marginal of $e_i$ on $H_i^{\otimes b}$.
Assume its mean one-site state $m_i$ tends to $\theta_i$ and
$S(h_i)/b\to S(\theta_i)$. There is no product assumption on
$w_{R^b}$.

Fix a finite informationally complete measurement on each $H_i$.
For every sufficiently large $n$ one can choose states
$w_n,e_{A,n},e_{B,n}$ in the same domains at length $n$, with
log dimensions $O(n)$, such that
\begin{align}
 \|T_i(w_n)-L_i(e_{i,n})\|_1&=o(1),\nonumber\\
 D(h_{i,n}\|\theta_i^{\otimes n})&=o(n).\label{eq:cov-panels}
\end{align}
Here $h_{i,n}$ is supported on $H_i^{\otimes n}$. The limsup
entropy per letter of each of $w_n$, $T_i(w_n)$ and $(w_n)_{P_i}$
is at most that of the corresponding input sequence.
On either arm, write $p$ for the outcome distribution at $\theta_i$
and $Z$ for the count vector on $h_{i,n}$. Then
\[
 \frac{Z-np}{\sqrt n}\ \Longrightarrow\
 \mathcal N\bigl(0,\operatorname{diag}(p)-pp^{\mathsf T}\bigr).
\]
\end{lemma}

\begin{IEEEproof}
\emph{Exact means.}
By panel consistency $N_i(m_i)$ is the same state for both $i$.
Choose $\delta\rightarrow0$ with
$\max_i\|m_i-\theta_i\|_1=o(\delta)$. Put
\[
 t_i=\theta_i+\frac{1-\delta}{\delta}(\theta_i-m_i),
 \qquad t_R=N_i(t_i).
\]
These states are eventually faithful on $H_i$ and $R$, respectively,
and $t_R$ is common to both choices. Mix the tuple with weight
$\delta$ of a second tuple consisting of $t_R^{\otimes b}$ for
the reference in $w$, $t_i^{\otimes b}$ for the word in $e_i$,
and independent maximally mixed auxiliary registers in each state.
The resulting packet states are faithful, agree on both panels and
have means exactly $\theta_i$. Continuity changes each entropy by
$o(b)$. We use the same symbols for the modified data.

\emph{Conditions for matching.}
Fix $b$. For a faithful state $y$ let $V_y$ be the real space of
centered Hermitian observables and $M_y(B,D)=\operatorname{Tr}yBD$.
Write
\[
 U(D)=b^{-1/2}\sum_{\ell=1}^b D_\ell,\qquad
 A_i(H)=b^{-1/2}\sum_{\ell=1}^b H_\ell
\]
for the sums on the reference and on the $i$th support word,
respectively. They are centered for $D\in V_r$, $H\in V_{\theta_i}$.
An identity on the other registers is implicit.

We will apply Lemma~\ref{lem:fock} to $y=w,e_A,e_B$. We need real
symmetric changes $D_y$ with $M_y+D_y$ positive definite on the
complexification of $V_y$. To match the panel fluctuations impose
\begin{equation}\label{eq:cov-panel-change}
 D_{e_i}(L_i^*B,L_i^*B')=D_w(T_i^*B,T_i^*B')
\end{equation}
for $B,B'\in V_{x_i}$. The channel formula in that lemma adds
these changes to the same base form $M_{x_i}$. To match the
fluctuations of the requested letters impose
\begin{equation}\label{eq:cov-word-change}
 (M_{e_i}+D_{e_i})(A_i(H),A_i(K))=M_{\theta_i}(H,K)
\end{equation}
for $H,K\in V_{\theta_i}$.

\emph{One choice on the common state.}
On $U(V_r)$ set
\[
 D_w(U(D),U(F))=M_r(D,F)-M_w(U(D),U(F)).
\]
This difference is real symmetric. Indeed, the commutator of the
two normalized sums averages the one-site commutators, whose
expectation is fixed by the exact mean. The sum map is injective,
as averaging all but one site against $r$ recovers $D/\sqrt b$.
Complete a basis of $U(V_r)$ to one of $V_w$. Set the cross
changes to zero and take $D_w=\lambda I$ on the added coordinates.
On the first block $M_w+D_w$ equals the positive definite $M_r$.
The Schur complement then gives strict positivity for sufficiently
large $\lambda$.

\emph{Compatibility on the two extensions.}
Surjectivity persists under tensor products, so $L_i^*$ is
injective. Thus \eqref{eq:cov-panel-change} prescribes a form
on $\mathcal B_i=L_i^* V_{x_i}$. The coefficient of $\lambda$
in this form is positive semidefinite. Its kernel is exactly
$A_i(N_i^*V_r)$ because $T_i^*$ is inclusion of observables and
its range contains all $U(D)$. Moreover,
\[
 \mathcal B_i\cap A_i(V_{\theta_i})=A_i(N_i^*V_r).
\]
Indeed $L_i^*U(D)=A_i(N_i^*D)$ on the panel. Conversely, for
$A_i(H)\in\mathcal B_i$, take expectation against $\theta_i$
at all but one site and any state on $GP_j$. This leaves
$H/\sqrt b$ in the range of $N_i^*$ by the tensor form of
$L_i^*$. Centering gives a representative in $V_r$.

On this intersection take $H=N_i^*D$ and $K=N_i^*F$. The
same-site terms of the two sums below are fixed by the means.
The distinct-site products pass through the tensor adjoint, giving
\[
\begin{aligned}
 &M_{e_i}(A_i(H),A_i(K))-M_{\theta_i}(H,K)\\
 &\quad=b^{-1}\sum_{\ell\ne k}\operatorname{Tr}wD_\ell F_k\\
 &\quad=M_w(U(D),U(F))-M_r(D,F).
\end{aligned}
\]
Thus the two prescriptions for $D_{e_i}$ agree. The change
prescribed by \eqref{eq:cov-word-change} on the entire aggregate
space is real by the same commutator argument as for $U$.

Choose a basis of the intersection, extend it first to the aggregate
space, then append a complement of the intersection in $\mathcal B_i$,
and finally complete the basis. Set unspecified cross changes to
zero and put $\lambda I$ on the last group. The corrected aggregate
block is positive definite since $A_i$ is injective by one-site
averaging. The coefficient of $\lambda$ is positive definite on
the appended groups and vanishes in cross blocks with the aggregate
space. A Schur complement gives strict positivity for both extensions
and $w$ at a common sufficiently large $\lambda$. This number may
depend on the fixed packet.

\emph{Repeating a packet.}
Apply Lemma~\ref{lem:fock} to the three states with these changes
and $N$ repetitions. Equation~\eqref{eq:cov-panel-change} and the
faithful bases $x_i$ give trace matching on both entire panels
against a single new common state. Equation~\eqref{eq:fock-rate} preserves the
limiting entropies per packet and gives convergence of each
one-packet marginal. In particular the word of $m=bN$ letters has
mean tending to $\theta_i$ and entropy per packet tending to
$S(h_i)$. Its relative entropy per letter to $\theta_i^{\otimes m}$
therefore tends to $S(\theta_i)-S(h_i)/b$, since
$\log\theta_i$ is bounded on $H_i$.

For the counts, apply the channel formula~\eqref{eq:fock-cf}
directly to the product measurement on one packet. For a real
score $f$ centered at $p$, let $H=\sum_z f(z)E_z$ for the
measurement effects $E_z$. The packet score
$b^{-1/2}\sum_\ell f(z_\ell)$ is centered and pulls back to $A_i(H)$.
Its variance at the base output is
\[
 M_{e_i}(A_i(H),A_i(H))+
 \sum_z p_z f(z)^2-M_{\theta_i}(H,H).
\]
Indeed distinct-site terms pull back as products, whereas the
diagonal terms average the classical second moment. The covariance
change in \eqref{eq:cov-word-change} leaves exactly
$\sum_z p_z f(z)^2$ as the limiting Gaussian variance. Applying
this to every centered score gives the asserted count law.

\emph{All lengths.}
At fixed $b$, pad $b\lfloor n/b\rfloor$ letters to $n$ with
$a=n-b\lfloor n/b\rfloor$ independent copies of $r$ and $\theta_i$
on the corresponding states. This preserves the panel errors
and adds $O(b)$ to the entropies. The padding counts $Z'$ satisfy
$\mathbb E\|Z'-ap\|_2^2/n=a(1-\|p\|_2^2)/n\le b/n$.
For the $k$th packet
length $b_k$ in an increasing subsequence, choose increasing
thresholds $n_k$ so that $b_k/n_k\le1/k$ and all fixed-packet
limits hold to within $1/k$ for every $n\ge n_k$, using a metric
for weak convergence of the two count laws. Use $b_k$ on
$[n_k,n_{k+1})$. The relative entropy limit now vanishes, all
entropy bounds follow, and the log dimensions remain $O(n)$.
\end{IEEEproof}

\section{From count fluctuations to recovery of a word}
\label{app:smooth}

The two readers need the same list of permutations. We first show
how convergence to a product law after measurement implies trace norm
convergence of the quantum word after local replacement.
We then use the count limits of Lemma~\ref{lem:cov} to obtain the
required measurement laws. The relative entropy bounds enter only
when we shorten the list.

\begin{lemma}[Noisy inversion of an informationally complete measurement]
\label{lem:noisy-inversion}
Fix a state $x$ with finite-dimensional support $H$, a finite
informationally complete measurement $\mathcal M$ on $H$, and
$p=\mathcal M(x)$. Put $Q_v(Y)=vY+(1-v)x\operatorname{Tr}Y$.
Suppose $\rho_n$ is a permutation-invariant state on $H^{\otimes n}$
and the measured word satisfies
\[
 \delta_n=\|\mathcal M^{\otimes n}(\rho_n)-p^{\otimes n}\|_1
 \longrightarrow0 .
\]
Then for every fixed $0<v<1$,
\begin{equation}\label{eq:inverse-observation}
 \|Q_v^{\otimes n}(\rho_n)-x^{\otimes n}\|_1\longrightarrow0 .
\end{equation}
\end{lemma}

\begin{IEEEproof}
Tensoring a linear inverse can amplify $\delta_n$ exponentially.
For small $v$, composing the inverse with $Q_v$ gives a channel.
To extend the estimate to $0<v<1$, we first keep a fixed fraction
of the sites and test a disjoint sample. Acceptance will give a
bound uniform in the dimension of the retained word, allowing
analytic continuation.

\emph{Domination of marginals.}
Write $h=\dim H$, $D_j=\binom{j+h^2-1}{h^2-1}$ and
$x_j=x^{\otimes j}$. For $\ell\le n$ there is a probability
measure $\mu_n$ on states on $H$ such that
\begin{equation}\label{eq:sm-dom}
 (\rho_n)_{[\ell]}\le \frac{D_n}{D_{n-\ell}}
             \int \tau^{\otimes\ell}\,d\mu_n(\tau).
\end{equation}
Indeed, vectorizing $\sqrt{\rho_n}$ gives a unit vector $w$
symmetric under permutations of $n$ pairs $H\otimes\overline H$.
For Haar probability $da$ on unit vectors of one pair, the average
projector onto $a^{\otimes j}$ is the symmetric projector divided
by $D_j$. Insert this identity at $j=n$ in
$\langle y\otimes z,w\rangle$, where $y$ is on $\ell$ pairs and
$z$ is a unit vector on the rest. Cauchy--Schwarz and the identity
at $j=n-\ell$ give
\begin{align*}
 |\langle y\otimes z,w\rangle|^2
 &\le \frac{D_n}{D_{n-\ell}}
    \int |\langle y,a^{\otimes\ell}\rangle|^2\,d\nu_n(a),\\
 d\nu_n(a)&=D_n|\langle a^{\otimes n},w\rangle|^2\,da .
\end{align*}
Maximizing over $z$ gives the quadratic form of the reduced state
on the first $\ell$ pairs. Trace out their conjugate factors to get
\eqref{eq:sm-dom}, with $\mu_n$ the law of the one-cell reduction
of $a$ under $\nu_n$.

\emph{Conditioning on a sample.}
Fix $0<\beta<1$ and $K>1$. Keep $k=\lfloor\beta n\rfloor$ sites
and measure $m=\lfloor(1-\beta)n/2\rfloor$ further sites with
$\mathcal M$. Accept if the frequency vector lies within Euclidean
distance $K/\sqrt m$ of $p$. Let $B_n=(\rho_n)_{[k]}$ and let
$A_n$ be the unnormalized accepted state on these sites. Write
$a_n=\operatorname{Tr} A_n$ and let $a_n^0$ be the acceptance
probability under $p^{\otimes m}$. Then $0\le A_n\le B_n$ and
\begin{align*}
 1-a_n^0&\le K^{-2},\qquad |a_n-a_n^0|\le\delta_n,\\
 \|\mathcal M^{\otimes k}(A_n)-a_n^0 p^{\otimes k}\|_1
 &\le\delta_n .
\end{align*}
Indeed the i.i.d.\ mean squared deviation is
$(1-\|p\|_2^2)/m$. Restricting the two measured word laws to the
acceptance event and summing out all but the kept sites contracts
their $\ell^1$ difference. In particular $a_n$ stays bounded away
from zero for fixed $K$, and the conditional error is at most
$2\delta_n/a_n$. We work with $A_n$ itself.

Informational completeness in fixed dimension gives $\kappa>0$
such that, for every state $\tau$ on $H$,
\[
 d_\tau=\|\mathcal M(\tau)-p\|_\infty
 \ge\kappa\|\tau-x\|_2 ,
\]
where the last norm is Hilbert--Schmidt. If $d_\tau>2K/\sqrt m$,
acceptance under $\tau^{\otimes m}$ requires a deviation of at
least $d_\tau/2$ in one specified outcome frequency. Hoeffding's
inequality bounds its probability by $2e^{-m d_\tau^2/2}$.
For smaller $d_\tau$ the bound $e^{2K^2-m d_\tau^2/2}$ is
at least one, so it applies in both cases.

Take $\ell=k+m$ in \eqref{eq:sm-dom}. Each of the $h^2-1$
factors $(n+j)/(n-\ell+j)$ in the dimension ratio is at most
$2/(1-\beta)$, and eventually $m\ge(1-\beta)n/4$. Applying the
positive map for acceptance and tracing out the sample gives
\begin{align*}
 A_n &\le C_{K,\beta}\int e^{-c_\beta n\|\tau-x\|_2^2}
                 \tau^{\otimes k}\,d\mu_n(\tau),\\
 C_{K,\beta}&=e^{2K^2}\bigl(2/(1-\beta)\bigr)^{h^2-1},\\
 c_\beta&=(1-\beta)\kappa^2/8 .
\end{align*}

\emph{A uniform norm bound.}
Write $\lambda=\lambda_{\min}(x|_H)>0$ for the smallest occupied
eigenvalue. For a faithful density $\xi$ and $1\le q\le2$ put
\[
 a=1-1/q,\qquad
 \|Y\|_{q,\xi}=\|\xi^{-a/2}Y\xi^{-a/2}\|_q .
\]
H\"older's inequality gives $\|Y\|_1\le\|Y\|_{q,\xi}$.
Interpolating $x^{-w/4}\tau x^{-w/4}$ on $0\le\Re w\le1$
between Schatten norms $1$ and $2$ at $w=2a$ gives
\[
 \|\tau\|_{q,x}\le\|\tau\|_{2,x}^{2a}
 \le\exp\bigl(a\|\tau-x\|_2^2/\lambda\bigr).
\]
For the last step, the weighted inner product at $q=2$ satisfies
$\langle x,Y\rangle_{2,x}=\operatorname{Tr}Y$. Hence
\[
 \|\tau\|_{2,x}^2=1+\|\tau-x\|_{2,x}^2
 \le1+\|\tau-x\|_2^2/\lambda .
\]
Choose $1<q<2$ so that $a<c_\beta\lambda$. Positive order,
the triangle inequality and multiplicativity now give
\begin{align*}
 \|A_n\|_{q,x_k}
 &\le C_{K,\beta}\int
   e^{-(c_\beta n-ak/\lambda)\|\tau-x\|_2^2}\,d\mu_n(\tau)\\
 &\le C_{K,\beta}.
\end{align*}
Thus the normalized accepted state has weighted norm at most
$C_{K,\beta}/a_n$. We can choose $q$ using only $\beta$, $\kappa$
and the one-site eigenvalue $\lambda$, independently of $n$.

\emph{Contraction in a complex sector.}
Write $T_k(v)=Q_v^{\otimes k}$ by polynomial continuation.
For real $0\le v\le1$, $T_k(v)$ contracts the trace norm by
duality with its unital completely positive adjoint. For $|v|\le1$
it contracts $\|\cdot\|_{2,x_k}$. Indeed $Y\mapsto x\operatorname{Tr}Y$
is an orthogonal projection for the one-site weighted inner product,
and $Q_v$ acts by $v$ on its orthogonal complement. The weighted
inner product on $k$ sites is the tensor product of these inner
products.

For $t>0$ and $|\phi|<\pi/2$ consider on $0\le\Re w\le1$ the
analytic family
\[
 J_w T_k\bigl(\exp(-t e^{\mathrm i\phi w})\bigr)J_{-w},
 \qquad J_w Y=x_k^{-w/4}Yx_k^{-w/4}.
\]
It is bounded for each $k$ since $\Re(e^{\mathrm i\phi w})>0$
and the imaginary powers act isometrically. On $\Re w=0$ the
argument of $T_k$ is real in $(0,1)$, giving Schatten $1$ operator norm
at most one. On $\Re w=1$ the argument has modulus at most one,
and $J_1$ implements the weighted $2$-norm, giving Schatten $2$
operator norm at most one. Interpolation at $w=2a$ gives, for
$z=t e^{2\mathrm i a\phi}$,
\[
 \|T_k(e^{-z})Y\|_{q,x_k}\le\|Y\|_{q,x_k}
 \quad (z\ne0,\ |\arg z|<a\pi).
\]
Both this bound and the sector are independent of $k$.

For clarity, both interpolations follow from the scalar three-lines
theorem in the bilinear trace pairing. For a unit Schatten $q$
input and a unit Schatten $q'$ dual test, $q'=q/(q-1)$, continue
their positive singular values $r$ as $r^{q(1-w/2)}$ and
$r^{q'w/2}$, respectively. Fix the singular vectors and leave
zeros zero. At $w=2a$ these are the original matrices, and on
the two boundaries their norms in the pairs $(1,\infty)$ and
$(2,2)$ are one. For the one-site estimate only the dual test
needs continuation.

\emph{From small to arbitrary retention.}
Extend the inverse of $\mathcal M$ on its real range by sending
each vector in a linear complement to the sum of its coordinates
times $x$. Extend complex linearly. The images $F_j$ of the
coordinate vectors are Hermitian of trace one. For all sufficiently
small $v>0$, every $(1-v)x+vF_j$ is positive since $x\ge\lambda I_H$
and there are finitely many $j$. Preparing these states on observing
$j$ thus defines a channel whose composition with $\mathcal M$
is $Q_v$. Applying its tensor power to the accepted law gives
\[
 \|T_k(v)(A_n-a_nx_k)\|_1\le2\delta_n
\]
on this fixed interval of $v$.

For any sequence of operator norm contractions $Z_n$, put
\[
 f_n(z)=\operatorname{Tr}\big[Z_n T_k(e^{-z})(A_n-a_nx_k)\big].
\]
On the sector above these analytic functions satisfy
\[
 |f_n(z)|\le\|A_n-a_nx_k\|_{q,x_k}\le C_{K,\beta}+1 .
\]
For fixed $K,\beta$ this bound is uniform over the growing word
spaces and all tests. The functions tend to zero on a real interval
by the small-$v$ estimate. Montel's theorem gives locally uniformly
convergent subsequences of every subsequence, and the identity
theorem forces each limit to vanish. Thus $f_n(z)\to0$ throughout
the sector. At any fixed $z>0$ take $Z_n$ attaining the trace norm.
Adding back the rejected part costs at most $2(1-a_n)$, so
\[
 \limsup_n\|T_k(v)B_n-x_k\|_1\le 2/K^2
 \qquad(0<v<1).
\]
Sending $K\to\infty$ proves convergence for the retained marginal.

Finally fix $v<\beta'<\beta<1$ and factor
$Q_v=Q_{v/\beta'}Q_{\beta'}$. The channel $Q_{\beta'}^{\otimes n}$
retains at most $k$ sites with probability tending
to one by the law of large numbers. For each such set the retained
state after the second channel is a marginal of
$T_k(v/\beta')B_n$ up to permutation, by symmetry. The other sites
are independent copies of $x$. Contractivity under partial trace
and convexity now give \eqref{eq:inverse-observation}.
\end{IEEEproof}

\begin{lemma}[Simultaneous smoothing]\label{lem:smooth}
For $i=A,B$ let $\theta_i$ be a state with finite-dimensional
support $H_i$. Let $b_{i,n}$ be a state on $H_i^{\otimes n}$
with $D(b_{i,n}\Vert\theta_i^{\otimes n})=o(n)$. On each site
apply the same finite informationally complete measurement on $H_i$.
Write $\pi_i$ for its law on $\theta_i$ and $L_i$ for the outcome
counts on $b_{i,n}$. Suppose, for each $i$, that
\[
 \frac{L_i-n\pi_i}{\sqrt n}\ \Rightarrow\
 \mathcal N(0,\operatorname{diag}\pi_i-\pi_i \pi_i^{\mathsf T}).
\]
Define $Q_{i,s}(Z)=sZ+(1-s)\theta_i\operatorname{Tr}Z$.
There is a single list of $m_n=2^{o(n)}$ permutations, acting on
either word by the corresponding permutation unitaries $U_\ell$,
such that for both $i$ and every fixed $0<s<1$,
\[
 \Big\|Q_{i,s}^{\otimes n}\Big(
 \frac{1}{m_n}\sum_{\ell=1}^{m_n} U_\ell b_{i,n}U_\ell^\dagger
 \Big)-\theta_i^{\otimes n}\Big\|_1\to0 .
\]
\end{lemma}

\begin{IEEEproof}
Suppress $i$, writing $x=\theta_i$ and $Q_u=Q_{i,u}$. Let
$\mathcal M$ denote the measurement channel and discard zero effects. Each entry of
$p=\mathcal M(x)$ is positive. Let $\bar b$ be the uniform average
of $b=b_{i,n}$ over all permutations.

\emph{Smoothing the counts.}
The measured law on $\bar b$ is uniform within each count class and
has the original count distribution. For $s<u<1$, applying $Q_u$
before measurement independently replaces each outcome by a draw
from $p$ with probability $1-u$. We claim
\begin{equation}\label{eq:observed-product}
 \big\|\mathcal M^{\otimes n}Q_u^{\otimes n}(\bar b)
              -p^{\otimes n}\big\|_1=o(1).
\end{equation}
Condition on the original outcome word with counts $L$ and
frequencies $f=L/n$. A site with outcome $j$ now has law
$q_j=u e_j+(1-u)p$, where $e_j$ is the $j$th unit vector.
The new counts centered at $np$ and divided by $\sqrt n$ have
conditional mean $u(L-np)/\sqrt n$ and conditional covariance
\[
 \sum_j f_j(\operatorname{diag}q_j-q_jq_j^{\mathsf T})
 \ \xrightarrow{\Pr}\ (1-u^2)(\operatorname{diag}p-pp^{\mathsf T}).
\]
Here $f\to p$ in probability by the assumed count limit.
Center the steps at their conditional means. At each fixed Fourier
argument, sum the natural logarithms of their characteristic functions
using the branch near one with $\ln 1=0$. By bounded third moments,
this sum equals minus half the conditional covariance quadratic form
up to a uniform $O(n^{-1/2})$.
Averaging, the factor from the mean supplies the remaining $u^2$
fraction of the Gaussian covariance.

To pass from weak convergence to the claim, omit the last outcome
coordinate, leaving $d$ coordinates. If $d=0$ the claim is immediate.
Each step, supported on zero and the unit vectors, assigns each
point probability at least $\epsilon=(1-u)\min_j p_j$.
On $[-\pi,\pi]^d$ its squared characteristic modulus is bounded by
$1-2\epsilon^2\sum_j(1-\cos t_j)$, retaining only pairs with zero
in the deficit from one. The scaled count characteristic functions
are therefore bounded by $\exp(-c\|v\|^2)$ on
$[-\pi\sqrt n,\pi\sqrt n]^d$ for some $c>0$, also after averaging.
The i.i.d. law satisfies the same bound. Fourier inversion with
$t=v/\sqrt n$ and dominated convergence show that the two point
masses differ by $o(n^{-d/2})$ uniformly over counts. A bounded
box in the scaled coordinates contains $O(n^{d/2})$ points, and
tightness controls the tails. This proves $\ell^1$ convergence for
counts, hence for the symmetric word laws.

For fixed $s$, apply Lemma~\ref{lem:noisy-inversion} to
$\rho_n=Q_u^{\otimes n}(\bar b)$, which is permutation invariant
and satisfies \eqref{eq:observed-product}. Taking $v=s/u$ gives
$\|Q_s^{\otimes n}(\bar b)-x^{\otimes n}\|_1\to0$ since $Q_v Q_u=Q_s$.

\emph{Reducing the list.}
For a uniform permutation of $b$ write $Y$ for the conjugated
state and $\sigma=\mathbb E Y=\bar b$. Invariance gives
\[
 D(Y\Vert\sigma)=S(\sigma)-S(b)
 \le D(b\Vert x^{\otimes n})=o(n).
\]
For $J>1$, put $\Delta=(Y-J\sigma)_+$ and
$\delta=\mathbb E\operatorname{Tr}\Delta$. The positive spectral
test gives probabilities $r,t$ under $Y,\sigma$ with
$t\le r/J$. Binary data processing gives
$D(Y\Vert\sigma)\ge r\log J-1$, so
$\delta\le(1+S(\sigma)-S(b))/\log J$.

Take all inverses on the support of $\sigma$. For
$G=J\sigma+\Delta$ set $T=(J\sigma)^{1/2}G^{-1/2}$ and
$Y'=TYT^\dagger$. Then $T$ is contractive and $Y\le G$ implies
$Y'\le J\sigma$. Furthermore,
\[
 \|(I-T)\sqrt Y\|_2^2
 \le\|\sqrt G-\sqrt{J\sigma}\|_2^2
 \le\operatorname{Tr}\Delta ,
\]
where the last inequality follows from $\sqrt G\ge\sqrt{J\sigma}$
by expanding the square under the trace. Factoring the difference
of the outer products gives $\mathbb E\|Y-Y'\|_1\le2\sqrt\delta$.
For the centered empirical mean $Z$ of $m_n$ independent draws of
$Y'$, Cauchy--Schwarz and independence give
\[
 \mathbb E\|Z\|_1^2\le\mathbb E\operatorname{Tr}Z\sigma^{-1}Z
 \le\frac{\mathbb E\operatorname{Tr}Y'\sigma^{-1}Y'}{m_n}
 \le\frac{J}{m_n},
\]
using $Y'\sigma^{-1}Y'\le JY'$.
Thus the expected trace error of the original empirical average
relative to $\sigma$ is at most $4\sqrt\delta+\sqrt{J/m_n}$.
Set
\[
 \log J=\sqrt{n\big(1+\max_i D(b_{i,n}\Vert\theta_i^{\otimes n})\big)},
 \qquad m_n=\lceil J^2\rceil .
\]
Using the same draws on both words, the expected sum of errors
vanishes. Fix a list with error sum no greater than its expectation.
This choice is independent of $s$. Contractivity
under each $Q_{i,s}^{\otimes n}$ completes the proof.
\end{IEEEproof}

\section{Sufficient conditions for repairing omissions}\label{app:repairs}
The stationary characterization for omissions leaves open
whether these rates also suffice for complete words. We give
two sufficient criteria and locate the obstruction to a
direct use of state merging.

\subsection{Combining Two Separate Corrections}
\label{sec:two-repairs}
The outside systems of the two readers overlap on $R^nG$. The following sufficient condition for full words also covers noncommuting corrections on $G$.

At every sufficiently large length $n$, take a pure preparation as in~\eqref{eq:packet-price} with log dimensions $O(n)$ and the exact reference. For example, one may start from a code with omissions. Trace out $C$ to obtain $w$ and put $x_i=w_{R^nGP_j}$ for $j\ne i$.

\begin{proposition}[Two binary corrections]\label{prop:binary}
Suppose for each $i$ separately a mixture of the identity on $GP_j$ and conjugation by a product unitary $V_i\otimes W_j$ on $G\otimes P_j$ brings $x_i$ within $o(1)$ in trace norm of
\[
  (\operatorname{id}_{R^n}\otimes\mathcal E_j)
        (\psi_{RX_j}^{\otimes n})
\]
for some channel $\mathcal E_j:X_j^n\to GP_j$. The channels, probabilities and unitaries may depend on $n$. Then $q\in\mathcal D$.
\end{proposition}
\begin{IEEEproof}
Dilating $\mathcal E_j$ on $X_j^n$ gives a purification of the displayed marginal containing the desired $R^nX_i^n$ word. By Uhlmann's theorem a reader holding a purifier of the corrected outside marginal can recover this word with vanishing error.

Apply Alice's mixture and then Bob's to $w$. For $x_A$ the second mixture reduces to a random rotation on $G$ after tracing out $P_A$, so it can be appended to $\mathcal E_B$. For $x_B$ the reverse order would give the same argument. To accommodate both orders let
\[
 V=V_B V_A V_B^\dagger V_A^\dagger,\qquad
 \mathcal Q(Z)=\frac1n\sum_{h=0}^{n-1}V^h Z (V^\dagger)^h .
\]
Apply $\mathcal Q$ on $G$ after both mixtures. Only the branch using both rotations depends on their order. Since $V_BV_A=VV_AV_B$, its two averages differ by their endpoints, with trace norm difference at most $2/n$ on the entire state. Thus both outside approximations hold after appending the appropriate channels on $G$.

The mixture of at most $4n$ unitary images of $w$ has rank at most $4n\operatorname{rank}w$ and entropy at most $S(w)+\log(4n)$. Each private marginal sees just one binary mixture, costing at most one bit of entropy. The reference is unchanged. A minimal purifier $C$ of the mixture has log dimension $O(n)$, and each $CP_i$ purifies its outside marginal. Lemma~\ref{lem:slow} gives the claim.
\end{IEEEproof}

The rotations act on the comparison state. Neither reader needs access to the sender's discard. Whether optimal omission codes always admit these separate corrections remains open.

\subsection{It Suffices to Repair One Reader}\label{sec:one-read}
The possible gap between the last two rows of Table~\ref{tab:rates-compact} can be tested with one reader already reliable. Write $\mathcal D_\psi(s,t)$ for the full-word region with respective i.i.d. blank probabilities $s,t$ for Alice and Bob. The inputs and the three charged links are unchanged.

\begin{proposition}\label{prop:one-read}
Equality $\mathcal D=\mathcal L$ for every finite pure source is equivalent to the universal assertion
\[
 \mathcal D_\psi(0,0)=\bigcap_{0<s<1}\mathcal D_\psi(s,0).
\]
\end{proposition}
\begin{IEEEproof}
The forward direction follows by adding blanks to Bob's output. For the converse take $q=(c,p_A,p_B)\in\mathcal L$ and fix $0<s<1$. Form a new pure source
\[
 |\phi_s\rangle=\sqrt{1-s}\,|\psi\rangle+
               \sqrt{s}\,|\perp\rangle_A|\omega\rangle_{RB_*},
\]
where $|\omega\rangle$ purifies $r=\psi_R$ and both new physical sectors are orthogonal to the old ones. The sender can convert between these purifications of $r$ by a local isometry on the occupied inputs. Alice's new demand is exactly $\theta_A(s)$. Bob's is a flagged mixture of his old demand and the entire purification.

Start from~\eqref{eq:main-d} at $\min(s,t)$ and add erasures to the reader with larger target probability. Thus $q\in\mathcal D_\psi(s,t)$ for every $0<t<1$. We claim that for all such $t$,
\[
 (1-s)q+(h_2(s)+sS(r),0,0)\in\mathcal D_{\phi_s}(0,t).
\]
Choose fresh positions independently with probability $s$. Send their compressed schedule and the Schumacher-compressed purifying halves of $r$ in common. On the remaining positions use the old code. For a fresh count $m$ with $|m-ns|\le n^{2/3}$, both block lengths diverge uniformly. Pad to the largest such widths and allow failure outside this range, an event of vanishing probability. On fresh positions Alice uses a channel on the purifying half to make $\theta_A(s)$, and Bob keeps the purification with probability $1-t$, producing his extra blank otherwise. The alternatives give the required i.i.d. words after averaging. The schedule is chosen before the request. The sender keeps a copy in the environment.

Apply the proposed one-reader identity with names reversed to $\phi_s$. The displayed rates now work without the extra erasures on Bob. He can project onto the original and $B_*$ sectors and map each $B_*$ purification to his original marginal without knowing the schedule. Thus these rates lie in $\mathcal D_\psi(s,0)$. Letting $s$ decrease to zero gives $q$ in every $\mathcal D_\psi(u,0)$ for fixed $0<u<1$, by adding erasures with probability $(u-s)/(1-s)$ for $s<u$ and taking closure. Use the identity once more, now on $\psi$.
\end{IEEEproof}

\subsection{Why Measuring the Erasures Can Be Expensive}\label{sec:helper}
The erased positions need not be a classical record at the encoder. Consider an auxiliary experiment in which a helper actually holds the erasure environment $Z$. Write $T=RB$, $a=S(A)$ and apply
\[
 |x\rangle_A \longmapsto
 \sqrt{1-t}\,|x\rangle_E|\perp\rangle_Z+
 \sqrt{t}\,|\perp\rangle_E|x\rangle_Z .
\]
The receiver holds $E$. Neither party may touch $T$. Their goal is to recover the original pure state with $T$ over the whole word. They have no preshared resources and communicate only from helper to receiver. If $h_2(t)>ta$, the helper can do this using only $2ta$ classical bits per copy. If the mask is first measured and its coherence lost, the helper must send $ta$ qubits per copy even with unlimited classical communication.

Indeed $S(E)=h_2(t)+(1-t)a$, $S(Z)=h_2(t)+ta$ and $S(EZ)=a$. Thus
\[
 S(Z|E)=ta-h_2(t),\qquad I(Z:T)=2ta .
\]
At strictly negative conditional entropy, state merging~\cite{merging} transfers $Z$ to the holder of $E$ at the stated classical rate without initial entanglement. The receiver then inverts the isometry. The classical cost is tight. The mutual information must rise from $I(T:E)=2(1-t)a$ to $2a$ per copy, and a classical message $L$ adds only $I(T^n:L|E^n)\le H(L)$ bits.

To see the effect of measuring the mask $N$, let $L,Q$ be any subsequent classical and quantum messages. Reliable recovery and data processing give
\begin{align*}
 na-o(n)&\le -S(T^n|E^nNLQ)\\
 &\le S(E^nQ|NL)\le n(1-t)a+\log|Q|.
\end{align*}
The second line uses classicality of $N,L$ and $S(E^n|NL)\le S(E^n|N)=n(1-t)a$. Both parties know the mask from their orthogonal flags. For $k$ missing positions with $|k-nt|\le n^{2/3}$, Schumacher compression of the missing systems and padding to the largest such width cost $nta+o(n)$ qubits. Other counts have vanishing probability. For example, at $a=1$ and $t=0.1$ the coherent experiment costs $0.2$ classical bits per copy. With a measured mask the helper must send at least $0.1$ qubits per copy.

\emph{Where the helper would have to sit.} In Alice's erasure experiment, the purifier of $R^n E^n$ consists of her decoder's scratch $J_A$, the unused private message $P_B$ and the encoder's discard $F$. By Uhlmann's theorem a joint isometry on those systems, with local padding, can identify the ideal $B^n Z^n$ to vanishing error. Here $B^n$ is a factor of a mathematical purification. Merging therefore specifies one measurement on $J_A P_B F$ and a subsequent correction on $E^n$. No party is given those three registers together at the time of decoding.

Since $h_2(t)/t\to\infty$ as $t\rightarrow0$, merging applies for every sufficiently small fixed $t$. This gives a sufficient test for Proposition~\ref{prop:one-read}. Fix any source and $q\in\bigcap_{0<t<1}\mathcal D_\psi(t,0)$. Suppose that for arbitrarily small $t$ there are codes at $q$ for these one-sided erasures with the following property. A measurement on $F$ with at most $2^{n b(t)+o(n)}$ outcomes, followed by a measurement on $J_A$ chosen using that outcome, reproduces the merging outcome jointly with $R^n E^n$ up to vanishing trace error, where $b(t)\to0$. Before the request the sender measures $F$ and appends the outcome to $P_A$. If selected, Alice measures $J_A$ and applies the correction. The unconditioned operation on $F$ leaves Bob's full input with the reference unchanged, so his decoding remains reliable. Thus $q+(0,b(t),0)\in\mathcal D_\psi(0,0)$, and closure gives $q\in\mathcal D_\psi(0,0)$. We do not know whether such codes always exist. The helper calculation explains why keeping coherence may matter even if the eventual correction message is classical.

\section*{Acknowledgment}
OpenAI Codex assisted in developing and checking mathematical arguments, preparing numerical checks, generating diagrams and writing the main text.

\IEEEtriggeratref{42}

\end{document}